\documentclass{article}

\usepackage{dilab_arxiv}

\DeclareFontShape{T1}{cmr}{m}{n}{<->ssub * lmr/m/n}{}
\DeclareFontShape{T1}{cmr}{m}{it}{<->ssub * lmr/m/it}{}
\DeclareFontShape{T1}{cmr}{m}{sl}{<->ssub * lmr/m/sl}{}
\DeclareFontShape{T1}{cmr}{m}{sc}{<->ssub * lmr/m/sc}{}
\DeclareFontShape{T1}{cmr}{b}{n}{<->ssub * lmr/b/n}{}
\DeclareFontShape{T1}{cmr}{b}{it}{<->ssub * lmr/b/it}{}
\DeclareFontShape{T1}{cmr}{b}{sl}{<->ssub * lmr/b/sl}{}
\DeclareFontShape{T1}{cmr}{bx}{n}{<->ssub * lmr/bx/n}{}
\DeclareFontShape{T1}{cmr}{bx}{it}{<->ssub * lmr/bx/it}{}
\DeclareFontShape{T1}{cmr}{bx}{sl}{<->ssub * lmr/bx/sl}{}
\DeclareFontFamily{T1}{cmss}{}
\DeclareFontShape{T1}{cmss}{m}{n}{<->ssub * lmss/m/n}{}
\DeclareFontShape{T1}{cmss}{m}{it}{<->ssub * lmss/m/it}{}
\DeclareFontShape{T1}{cmss}{m}{sl}{<->ssub * lmss/m/sl}{}
\DeclareFontShape{T1}{cmss}{b}{n}{<->ssub * lmss/b/n}{}
\DeclareFontShape{T1}{cmss}{bx}{n}{<->ssub * lmss/bx/n}{}
\DeclareFontShape{T1}{cmss}{bx}{it}{<->ssub * lmss/bx/it}{}
\DeclareFontShape{T1}{cmss}{bx}{sl}{<->ssub * lmss/bx/sl}{}

\usepackage{amsfonts}
\usepackage{mathtools}
\usepackage{multirow}
\usepackage{subcaption}
\usepackage{algorithm}
\usepackage{algorithmic}

\usepackage{etoolbox}
\makeatletter
\AtBeginEnvironment{table}{\def\@floatboxreset{\reset@font\footnotesize\@setminipage}}
\AtBeginEnvironment{table*}{\def\@floatboxreset{\reset@font\footnotesize\@setminipage}}
\makeatother

\newtheorem{theorem}{Theorem}[section]
\newtheorem{proposition}[theorem]{Proposition}
\newtheorem{lemma}[theorem]{Lemma}
\newtheorem{corollary}[theorem]{Corollary}

\theoremstyle{definition}
\newtheorem{definition}[theorem]{Definition}
\theoremstyle{remark}
\newtheorem{remark}[theorem]{Remark}

\newcommand{\eps}{\varepsilon}
\newcommand{\R}{\mathbb{R}}
\newcommand{\E}{\mathbb{E}}
\newcommand{\ind}{\mathbb{I}}
\newcommand{\simplex}{\Delta}
\newcommand{\KL}{\mathrm{KL}}
\newcommand{\BR}{\mathrm{BR}}
\newcommand{\NC}{\mathrm{NashConv}}
\newcommand{\gap}{\mathrm{gap}}
\newcommand{\supp}{\mathrm{supp}}
\newcommand{\unif}{\mathrm{unif}}
\newcommand{\QRE}{\mathrm{QRE}}

\title{Interior Meta-Solvers Break an Exponential Double Oracle Barrier}
\runningtitle{Interior Meta-Solvers Break an Exponential Double Oracle Barrier}
\date{\today}

\paperlogo{\includegraphics[height=1.5cm]{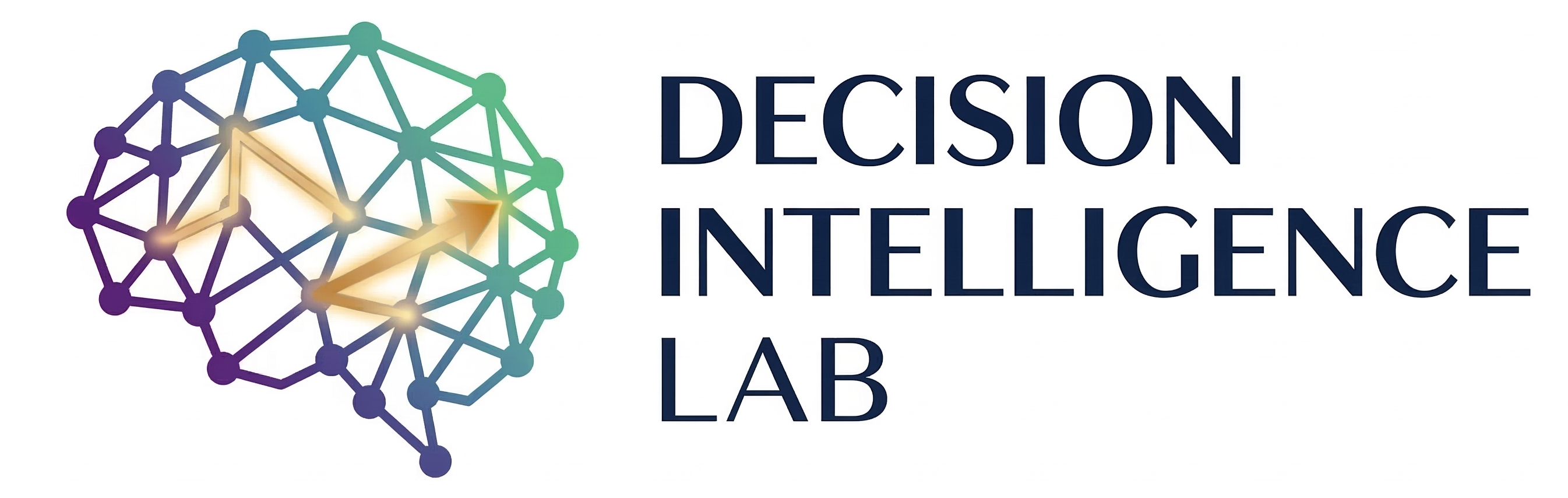}}

\author{
  Boning Li$^{1}$ and Longbo Huang$^{1\,\text{\faEnvelope}}$
  \\[0.3em]\normalfont
  $^1$Institute for Interdisciplinary Information Sciences, Tsinghua University
  \\
  \text{\faEnvelope}\ Correspondence: longbohuang@tsinghua.edu.cn
}

\begin{document}

\maketitle
\thispagestyle{fancy}

\begin{abstract}
Double oracle and policy-space response oracles solve large zero-sum games by growing a strategy population, and the round count sets the number of oracle calls, often the dominant cost. On a known family of depth-two games with $k$ chance states, double oracle started from one pure strategy per player, all-ones for player 1 and all-zeros for player 2, needs at least $2^{k-1}$ rounds with exact best responses under adversarial meta-game equilibria and best-response ties to drive every player's gap below a target value, here $2/k$. While earlier modifications alter the population update or oracle, we show that changing only the meta-solver suffices whenever it assigns positive probability to every population strategy and keeps the deviation incentive inside the populations small, with restricted gaps at most half the target. This condition reduces the round count on the family to at most $4k$ for every target. At the $2/k$ target it drops from at least $2^{k-1}$ to at most $4k$, tight up to a constant. By contrast, the $\alpha$-double oracle alters the population update to reach the $2/k$ target in three rounds whenever its threshold is at most $2/k$, yet needs at least $2k$ rounds at targets up to $2/(3k)$ under adversarial ties. Two meta-solvers satisfy our condition: a Nash equilibrium mixed with a small uniform weight, and a quantal-response equilibrium anchored to a mixture of the previous meta-solution and the uniform distribution, with a capped temperature. The first is discontinuous in the meta-game payoffs. At a fixed anchor and temperature $\tau$, the second is Lipschitz, shifting its meta-solution by at most $2/\tau$ times a meta-game payoff error. On bigger-number games with $n$ pure strategies per player, every meta-solver needs at least $n-1-M_0$ rounds from largest initial number $M_0$, under smallest-best-response tie-breaking on the weak variant, leaving open which structured families admit round bounds polynomial in the logarithm of $n$.
 Code is available at \url{https://github.com/lbn187/PerturbPSRO}.
\end{abstract}

\section{Introduction}
\label{sec:intro}

Double oracle (DO) \citep{mcmahan2003planning,bosansky2014exact} and its reinforcement-learning form, policy-space response oracles (PSRO) \citep{LanctotZGLTPSG17}, solve zero-sum games whose strategy sets are too large to enumerate. Both methods maintain a population of strategies per player. In every round, a \emph{meta-solver} maps the inter-population \emph{meta-game} payoff matrix to a \emph{meta-solution} distribution over each population. A \emph{best-response oracle} then appends a full-game best response to the opponent's meta-solution. Because each PSRO oracle call requires a reinforcement-learning run, the round count sets the number of oracle calls and is often the dominant cost. Yet the generic guarantee bounds this round count only by the summed strategy-set sizes.

\begin{table*}[t]
\centering
\caption{Double oracle with exact Nash and four modifications: what is proved for each on the two kinds of exponential lower bound of \citet{zhang2024exponential}. $^{a}$Proved by \citet{zhang2024exponential}. $^{b}$\citet{zhang2024exponential} observe that their proof on $G_k$ fails for every $\alpha > 0$ and that their other lower bounds are unaffected; the three-round bound at $h=2/k$ is proved here (Proposition~\ref{prop:alphado}). $^{c}$In expectation, in the number of pure strategies. $^{d}$At least $n-1-M_0$ rounds for every meta-solver; on the weak variant under smallest-best-response ties (Proposition~\ref{prop:response}). $^{\dagger}$The $\Theta(k)$ entry: $\le4k$ for every restricted-Nash selection, $\ge\lfloor(k+1)/2\rfloor$ for an adversarial one (Proposition~\ref{prop:classlb}). $^{\ddagger}$The $\Theta(k)$ entry: $\le4k$ for every schedule satisfying \eqref{eq:tempcond}, with the lower bounds of Propositions~\ref{prop:aqrelb} and~\ref{prop:aqrelb2}. $^{e}$At a fixed anchor and temperature. The first three methods keep the exact-Nash meta-solver, which is discontinuous in the payoffs. Rounds are to the first profile with $\max_i\gap_i<h$ on $G_k$ from the given initialization, $h=2/k$. Bigger-number entries hold under the initialization and tie rules of the cited result; $h$ and the initialization stated here apply to the $G_k$ column. QRE denotes quantal-response equilibrium.}
\label{tab:compare}
\setlength{\tabcolsep}{3pt}
\newcommand{\hd}[2]{\begin{tabular}[b]{@{}c@{}}#1\\#2\end{tabular}}
\begin{tabular*}{\textwidth}{@{\extracolsep{\fill}}lcccc@{}}
\toprule
method & \hd{component}{changed} & \hd{rounds on $G_k$}{(selection-driven)} & \hd{rounds on bigger-number}{games (response-driven)} & \hd{meta-solution}{Lipschitz} \\
\midrule
exact Nash \citep{mcmahan2003planning} & none & $\ge 2^{k-1}$\,$^{a}$ & $\Theta(2^k)$\,$^{a}$ & no \\
$\alpha$-double oracle \citep{zhang2024exponential} & population update & $3$ (Prop.~\ref{prop:alphado}, $\alpha\le 2/k$)\,$^{b}$ & $\Theta(2^k)$\,$^{b}$ & no \\
perturbed oracle \citep{dziwoki2026perturbing} & oracle & not analyzed & logarithmic\,$^{c}$ & no \\
$\eps$-mixed Nash (this paper) & meta-solver & $\Theta(k)^{\dagger}$ & $\ge n-1-M_0$\,$^{d}$ & no \\
anchored QRE (this paper) & meta-solver & $\Theta(k)^{\ddagger}$ & $\ge n-1-M_0$\,$^{d}$ & yes$^{e}$, $2/\tau$ \\
\bottomrule
\end{tabular*}
\end{table*}

This generic bound has an exponential worst case on the depth-two family $G_k$ \citep{zhang2024exponential}, where nature draws one of $k$ states and both players choose a bit in it. With exact Nash and adversarial selection of the equilibrium and ties, double oracle needs at least $2^{k-1}$ rounds while the largest unilateral gain stays at $2/k$. This slowdown occurs because the equilibrium assigns zero mass to the strategies that would force the opponent's reply.

To escape exponential round counts, prior work alters either the population update or the oracle; Table~\ref{tab:compare} summarizes the options. Changing the population update, \citet{zhang2024exponential} propose the $\alpha$-double oracle, which adds a best response only if it improves the value by at least a positive threshold $\alpha$. On $G_k$, this method reaches the $2/k$ target in three rounds for every positive threshold at most $2/k$ and stalls when the threshold exceeds $2/k$ (Proposition~\ref{prop:alphado}). At targets up to $2/(3k)$, adversarial ties require at least $2k$ rounds for every threshold (Proposition~\ref{prop:alphado-lb}), whereas clean tie-breaking with a small enough threshold reaches any target in at most four rounds (Proposition~\ref{prop:alphado-clean}). Changing the oracle, \citet{dziwoki2026perturbing} perturb best-response oracle utilities while keeping exact Nash as the meta-solver. They prove a logarithmic expected round count on the bigger-number games of \citet{zhang2024exponential}, while leaving $G_k$ unanalyzed. Can changing the meta-solver alone, while keeping the original population update and oracle, guarantee a polynomial round bound on $G_k$?

We answer yes, leaving the oracle and adversarial tie-breaking untouched. Consider $G_k$ from the lower-bound initialization with exact best responses and adversarial ties: player 1 starts with the single all-ones pure strategy and player 2 with the single all-zeros pure strategy. A meta-solver is \emph{interior} if it assigns every population strategy positive mass, and its \emph{restricted gaps} are its in-population gaps. Any interior meta-solver with restricted gaps at most $1/k$ reduces the full-game gap below $2/k$ within $4k$ rounds. This bound is tight up to a constant over this class. Two meta-solvers qualify: \emph{$\eps$-mixed Nash} and \emph{anchored quantal-response equilibrium} (QRE) \citep{mckelvey1995quantal,mckelvey1998quantal,sokotaunified}, stated as Algorithm~\ref{alg:ppsro}. The $\eps$-mixed Nash solver mixes a meta-game Nash equilibrium with positive uniform mass $\eps \le 1/(4k)$ and tolerates pure approximate oracles with error below $1/(8k^3)$ at $\eps = 1/(4k)$. Anchored QRE is the unique saddle point of the meta-game payoff minus a capped temperature $\tau$ times the Kullback-Leibler (KL) divergence from an anchor mixing the prior meta-solution and the uniform distribution. This result isolates one component: with update and oracle untouched, interiority plus small restricted gaps suffices on $G_k$, though we do not claim to solve $G_k$ best given its explicit equilibrium.

Beyond round counts, anchored QRE adds per-round stability under estimated meta-games. For a fixed anchor, it is Lipschitz in meta-game payoffs with Lipschitz constant $2/\tau$, whereas exact Nash and $\eps$-mixed Nash are discontinuous. Anchoring only to the prior meta-solution freezes support on initial strategies because later strategies receive zero anchor mass. Mixing in positive uniform weight avoids this freeze, yielding a mass floor and bounded terminal exploitability. Our round bound on $G_k$ assumes exact best responses and exact meta-games. On bigger-number games with $n$ pure strategies per player, every meta-solver needs at least $n-1-M_0$ rounds from largest initial number $M_0$ by Proposition~\ref{prop:response}, under smallest-best-response tie-breaking on the weak variant. Thus, from that initialization, no meta-solver change yields rounds polynomial in the logarithm of $n$ there, although bounds polynomial in the number of pure strategies hold in general by Proposition~\ref{prop:progress} and Corollary~\ref{cor:anneal}.

\paragraph{Contributions.}
\begin{enumerate}
\item We prove that on $G_k$ under exact best responses, adversarial ties, and the original population update and oracle, any interior meta-solver with restricted gaps at most $1/k$ reduces rounds from at least $2^{k-1}$ to at most $4k$. This guarantee, proved in Section~\ref{sec:escape}, covers $\eps$-mixed Nash and anchored QRE and matches a tight linear-in-$k$ class bound.
\item In Section~\ref{sec:anchor} we prove that anchoring without uniform mixing freezes initial support, whereas positive uniform mixing guarantees a mass floor and bounded terminal exploitability. In Section~\ref{sec:stability} we prove that exact and $\eps$-mixed Nash are discontinuous in meta-game payoffs, whereas at a fixed anchor, anchored QRE is Lipschitz, shifting its meta-solution by at most $2/\tau$ times the payoff estimation error.
\item We show that, under the initialization and tie-breaking of Proposition~\ref{prop:response}, no meta-solver reduces bigger-number game rounds below linear in the number of pure strategies, whereas on $G_k$ our tested interior meta-solvers take a small number of rounds that does not grow with $k$, versus at least $2^{k-1}$ for adversarial exact Nash. Across 21 common-budget noisy meta-game cells, anchored QRE achieves cellwise-significantly lower area under the exploitability curve than regularized replicator dynamics \citep{wang2023regularization} and $\eps$-mixed Nash in 16 cells each, with 3 losses on dark hex. Section~\ref{sec:exp} reports both studies.
\end{enumerate}

\section{Preliminaries}
\label{sec:prelim}

A finite two-player zero-sum normal-form game has payoff matrix
$A \in \R^{S_1 \times S_2}$ over finite pure-strategy sets $S_1, S_2$.
Player~1 receives $u(x,y) = A_{xy}$ and player~2 receives $-A_{xy}$.
Mixed strategies $\mu \in \simplex(S_1)$ and $\nu \in \simplex(S_2)$
yield expected payoff $u(\mu,\nu) = \mu^\top A \nu$. Extensive-form
games reduce to this normal form by taking $S_i$ as player~$i$'s deterministic behavioral strategies.
A profile $(\mu,\nu)$ has per-player gaps
\begin{equation}
\label{eq:gapdef}
\gap_1(\mu,\nu) = \max_{x \in S_1} u(x,\nu) - u(\mu,\nu),
\qquad
\gap_2(\mu,\nu) = u(\mu,\nu) - \min_{y \in S_2} u(\mu,y),
\end{equation}
and \emph{exploitability} $\NC(\mu,\nu) = \gap_1 + \gap_2 \ge 0$, which
equals $0$ if and only if $(\mu,\nu)$ is a Nash equilibrium. We denote
the game value by $v^\star$ and pure exact best responses by $\BR_i(\cdot)$.
A pure \emph{$\eta$-approximate} best response is any $x \in S_1$ with
$u(x,\nu) \ge \max_{x'} u(x',\nu) - \eta$, or any $y \in S_2$ with
$u(\mu,y) \le \min_{y'} u(\mu,y') + \eta$.

Double oracle \citep{bosansky2014exact,mcmahan2003planning} and its population form PSRO \citep{LanctotZGLTPSG17} maintain growing populations $\Pi_1^t \subseteq S_1$ and $\Pi_2^t \subseteq S_2$. At each round $t$, the algorithm forms the \emph{restricted game} $A^t = A|_{\Pi_1^t \times \Pi_2^t}$ and computes a round-$t$ \emph{meta-solution} $z^t = (\mu^t,\nu^t) \in \simplex(\Pi_1^t) \times \simplex(\Pi_2^t)$ via a \emph{meta-strategy solver}. We use \emph{restricted game} and \emph{meta-game} for the same object. It then queries a best-response oracle against the full game for $x^{t} \in \BR_1(\nu^t)$ and $y^{t} \in \BR_2(\mu^t)$, appending any new strategy to the corresponding population. When the meta-solver returns an exact Nash equilibrium, the loop terminates at an exact equilibrium once neither best response improves, within the generic round bound $|S_1| + |S_2|$.

Fixing the oracle and the outer loop leaves the meta-solver as our sole design choice, from which we require three guarantees. First, under adversarial tie-breaking on the lower-bound family $G_k$, it achieves a polynomial round bound, whereas exact Nash requires at least $2^{k-1}$ rounds. Second, every appended strategy receives mass and the loop terminates with bounded exploitability. Third, an error $\kappa$ in the estimated restricted game $\hat A^t$ moves the Lipschitz meta-solution by at most $2\kappa/\tau$, and finite simulations bound terminal exploitability with high probability. The next three sections establish these guarantees in turn. Tighter general-game round bounds remain outside our scope.

\paragraph{Quantal response equilibria and anchored perturbations.}
For temperature $\tau > 0$ and interior \emph{anchors} $\rho_1 \in \simplex(S_1)$, $\rho_2 \in \simplex(S_2)$, the \emph{anchored quantal-response equilibrium} $\QRE_{\tau,\rho}(A)$ is the unique $\max_{\mu} \min_{\nu}$ saddle point of the objective
\begin{equation}
\label{eq:qre}
f_{A}(\mu,\nu) \;=\; \mu^\top A \nu \;-\; \tau\,\KL(\mu \,\|\, \rho_1)
\;+\; \tau\,\KL(\nu \,\|\, \rho_2),
\end{equation}
where strong concavity in $\mu$ and strong convexity in $\nu$ guarantee existence and uniqueness for every $\tau > 0$ \citep{sokotaunified}.\footnote{Uniform anchors recover the classical logit quantal-response equilibrium \citep{mckelvey1995quantal}.} This saddle point satisfies the logit fixed-point conditions
\begin{equation}
\label{eq:logitfp}
\mu_x \;\propto\; \rho_{1,x}\, e^{(A\nu)_x / \tau},
\qquad
\nu_y \;\propto\; \rho_{2,y}\, e^{-(A^\top\mu)_y / \tau}.
\end{equation}
Interior anchors assign strictly positive mass to every pure strategy, driving our escape and stability results. By contrast, zero anchor mass incurs an infinite Kullback-Leibler term off the anchor support, which forces zero solution mass and produces the deadlock of Theorem~\ref{thm:deadlock}.

\section{A Sufficient Condition for Escaping the Lower Bound}
\label{sec:escape}

We define the lower-bound family and explain why double oracle runs slowly on it. Two meta-solver properties, satisfied by two meta-solvers, reduce the round count from at least $2^{k-1}$ to at most $4k$. Proofs and supporting constructions for this section are in Appendix~\ref{app:escape}.

\begin{definition}[The family $G_k$ \citep{zhang2024exponential}]
\label{def:gk}
For $k \ge 2$, chance uniformly draws a state $j \in \{1,\dots,k\}$. Both players observe $j$ and simultaneously choose a bit, yielding pure strategies $x \in \{0,1\}^k$ for player~1 and $y \in \{0,1\}^k$ for player~2, where bit $j$ is the action in state $j$; the $2k$ bits across both players match the $2k$ extensive-form information sets. Player~1 receives payoff
\begin{equation}
u(x,y) \;=\; \frac1k\Big[\, m(x_1,y_1) \;+\; \sum_{j=2}^{k} g(x_j,y_j) \Big],
\end{equation}
with matching-pennies bit $m(a,b) = +1$ if $a = b$ and $-1$ otherwise, and attack state $g(a,b) = -1$ if $(a,b) = (0,1)$ and $+1$ otherwise. The value is $v^\star = 1 - 1/k$. Player~1 has unique equilibrium marginals $(\tfrac12, 1, \dots, 1)$, whereas player~2's equilibria are all strategies with first-bit marginal $\tfrac12$ and \emph{arbitrary} remaining marginals (Lemma~\ref{lem:gapid}).
\end{definition}

Every quantity we need depends only on the per-bit marginals $p_j = \Pr_{x \sim \mu}[x_j = 1]$ and $q_j = \Pr_{y \sim \nu}[y_j = 1]$, because the payoff sums per-state terms and the players randomize independently.

\begin{lemma}[Marginal form and gap identity]
\label{lem:gapid}
For any mixed profile $(\mu, \nu)$ with marginals $(p, q)$,
\begin{equation}
u(\mu,\nu) = \frac1k\Big[(2p_1-1)(2q_1-1) + \sum_{j\ge2}\big(1 - 2q_j(1-p_j)\big)\Big],
\end{equation}
and the per-player gaps of \eqref{eq:gapdef} take explicit marginal forms,
derived in the proof, whose cross terms cancel in the sum:
\begin{equation}
\label{eq:ncid}
\NC(\mu,\nu) \;=\; \frac1k\Big[\,|2p_1-1| \;+\; |2q_1-1| \;+\; 2\sum_{j\ge2} (1-p_j)\Big].
\end{equation}
\end{lemma}

By \eqref{eq:ncid}, exploitability equals the matching-pennies imbalance plus player~1's mass on ``$0$'' in attack states. Because player~2's attack-state marginals do not appear, player~2 has many equilibria. \citet{zhang2024exponential} use this freedom for their lower bound by putting zero mass on population strategies that attack a state. No attack-bit best response is forced, and the gap stays at $2/k$ for $2^{k-1}-1$ rounds. Two meta-solver properties remove this obstacle.

\begin{definition}[Interior meta-solver and restricted gaps]
\label{def:interior}
A meta-solver is \emph{interior} if it always returns $(\mu^t,\nu^t)$ with full
support on the current populations. The \emph{restricted gaps} of
$(\mu^t,\nu^t)$ are the gaps of \eqref{eq:gapdef} with the maximum and
the minimum taken over the populations $\Pi_1^t$ and $\Pi_2^t$ only.
\end{definition}

\begin{theorem}[Sufficient condition for a $4k$-round escape]
\label{thm:sufficient}
Let $h>0$. Run DO on $G_k$ from $\Pi_1^0 = \{1^k\}$, $\Pi_2^0 = \{0^k\}$ with exact
best responses under arbitrary, adversarial tie-breaking, and stop at the
first round at which $\max_i \gap_i(\mu^t,\nu^t) < h$. If the meta-solver is interior and both
restricted gaps of every meta-solution are at most $h/2$, then DO stops
within at most $4k$ rounds.
\end{theorem}

Under the same initialization and stopping rule, the lower bound sustains a gap of $2/k$ for $2^{k-1}-1$ rounds. Changing only the meta-solver makes the round count linear for every target $h$. At $h=2/k$, a linear round count is worst-case tight for the class (Proposition~\ref{prop:classlb}), and Corollary~\ref{cor:anyh} gives explicit parameters for any $h$. Remark~\ref{rem:stricth} shows that restricted gaps strictly below $h$ already suffice, because the proof uses the bound only to exclude an in-population best response at a blocked round.

\begin{proposition}[The $4k$ bound is tight up to a constant]
\label{prop:classlb}
Let $k\ge 3$ and $0<\eps\le 1/(4k)$. For the $\eps$-mixed Nash of Corollary~\ref{cor:mixed-escape},
which is interior with restricted gaps at most $1/(2k)$, some selection of restricted Nash equilibria
and of best-response ties makes DO on $G_k$, from $\Pi_1^0=\{1^k\}$, $\Pi_2^0=\{0^k\}$ with exact
best responses, have $\max_i\gap_i\ge 2/k$ at each of the first $\lfloor (k-1)/2\rfloor$ rounds.
Hence Theorem~\ref{thm:sufficient} admits no round bound below $\lfloor (k+1)/2\rfloor$ at $h=2/k$,
nor at any smaller $h$ when $\eps\le h/4$, and the worst case over its class is $\Theta(k)$.
\end{proposition}

The proof of Theorem~\ref{thm:sufficient} is a charging argument. At round $t$, a bit $j \ge 2$ is \emph{dirty} if some $x \in \Pi_1^t$ has $x_j = 0$, \emph{attacked} if some $y \in \Pi_2^t$ has $y_j = 1$, and \emph{virgin} if neither holds. Under an interior meta-solver, by Lemma~\ref{lem:forcing}, attacked bits force $x_j = 1$ in player-1 best responses, and dirty bits force $y_j = 1$ in player-2 best responses. Both properties are absorbing, so the adversary's tie choice depends only on the current populations. In \emph{blocked} rounds, those with $\max_i \gap_i \ge 2/k$, the restricted-gap bound forces a new best response. In one case the response zeroes a virgin bit. In a second it is charged to the previous such round. In a third it equals $(0,1,\dots,1)$. In a fourth it certifies a new pair of player-2 first bit and dirty set. These events occur at most $4k-1$ times.

With exact meta-games, the anchored QRE in Algorithm~\ref{alg:ppsro} is a meta-solver with both properties. Its anchor mixes the previous meta-solution with uniform weight $\eps$. This mixture stays interior as the population grows, yielding full support by \eqref{eq:logitfp}, whereas $\eps = 0$ fails by Theorem~\ref{thm:deadlock}. Capping $\tau_t$ ensures the second property because the restricted gaps are at most $\tau_t \log(1/\rho^t_{\min})$, where $\rho^t_{\min}$ is the smallest anchor mass. Estimated meta-games add $2\kappa$ to this bound, as Section~\ref{sec:stability} shows.

\begin{algorithm}[t]
\caption{Anchored QRE meta-solver}
\label{alg:ppsro}
\begin{algorithmic}[1]
\STATE \textbf{Input:} initial populations $\Pi_1^0, \Pi_2^0$; temperatures $(\tau_t)$;
anchor weight $\eps \in [0,1]$; simulations per entry $m$; improvement
threshold $\theta > 0$
\STATE $(\mu^0,\nu^0) \leftarrow$ uniform; $\Pi_i^1 \leftarrow \Pi_i^0$
\FOR{$t = 1, 2, \dots$}
  \STATE estimate the restricted payoff matrix $\hat A^t$ with $m$ simulations
  per entry
  \STATE $\rho_i^t \leftarrow (1-\eps)\,\overline{z}_i^{\,t-1} + \eps\,
  \unif(\Pi_i^t)$, where $\overline{z}^{\,t-1}$ is $(\mu^{t-1},\nu^{t-1})$
  extended by zeros to the current populations
  \STATE $(\mu^t,\nu^t) \leftarrow \QRE_{\tau_t,\rho^t}(\hat A^t)$
  \STATE $x^t \leftarrow \BR_1(\nu^t)$, $y^t \leftarrow \BR_2(\mu^t)$
  \IF{neither best response improves by at least $\theta$}
    \STATE \textbf{return} $(\mu^t,\nu^t)$
  \ENDIF
  \STATE append $x^t$, $y^t$ if new
\ENDFOR
\end{algorithmic}
\end{algorithm}

\begin{theorem}[Polynomial escape under adversarial tie-breaking]
\label{thm:escape}
Run DO on $G_k$ from $\Pi_1^0 = \{1^k\}$, $\Pi_2^0 = \{0^k\}$ using the meta-solver $= \QRE_{\tau_t,\rho^t}$ with any interior anchors $\rho^t$ and positive temperatures $\tau_t > 0$ satisfying
\begin{equation}
\label{eq:tempcond}
\tau_t \,\log(1/\rho^t_{\min}) \;\le\; \tfrac{1}{k},
\qquad
\rho^t_{\min} := \min_{i,\,s \in \Pi_i^t} \rho^t_{i,s}.
\end{equation}
Then, with exact best responses under adversarial ties, DO reaches $\max_i\gap_i<2/k$ within $4k$ rounds, by Theorem~\ref{thm:sufficient} with $h=2/k$. Here the stopping rule is the first round with $\max_i\gap_i<2/k$; equality $2/k$ does not stop, and initially $\gap_1 = 2/k$ and $\gap_2 = 0$ by Lemma~\ref{lem:gapid}.
\end{theorem}

A simpler alternative is the $\eps$-mixed Nash, which mixes any Nash equilibrium of the restricted game with a small uniform mass.

\begin{corollary}[$\eps$-mixed Nash]
\label{cor:mixed-escape}
Run DO on $G_k$ from $\Pi_1^0 = \{1^k\}$, $\Pi_2^0 = \{0^k\}$ with the
meta-solver
\begin{equation}
\label{eq:mixednash}
\mu^t = (1-\eps)\,\mu^\star_t + \eps\,\unif(\Pi_1^t),
\qquad
\nu^t = (1-\eps)\,\nu^\star_t + \eps\,\unif(\Pi_2^t),
\end{equation}
where $(\mu^\star_t,\nu^\star_t)$ is \emph{any} Nash equilibrium of the
restricted game $A^t$, adversarially selected if desired, and
$0 < \eps \le 1/(4k)$. (i)~With exact best responses under arbitrary
adversarial tie-breaking, DO reaches $\max_i \gap_i(\mu^t,\nu^t) < 2/k$
within at most $4k$ rounds. (ii)~The same holds under any pure
$\eta$-approximate oracle whenever $\eta < \eps/(2k^2)$; for
$\eps = 1/(4k)$ this reads $\eta < 1/(8k^3)$.
\end{corollary}

The two meta-solvers tolerate different oracle errors. Theorem~\ref{thm:escape-eta} shows that an oracle error below $\min\{1/k, 2m/k\}$ suffices, where $m$ is the smallest meta-solution mass, without requiring the oracle to return a strategy outside the current populations. The $\eps$-mixed Nash guarantees mass at least $\eps$ divided by the population size, giving the inverse-polynomial tolerance in part~(ii). The anchored QRE has an exponentially small mass floor, so the tolerance that Theorem~\ref{thm:escape-eta} yields for it is far from necessary. In the experiments of Appendix~\ref{app:extra}, the returned responses obey the forcing conclusions up to $\eta = 0.3$.

A second modification changes the population update: the $\alpha$-double oracle \citep{zhang2024exponential} appends a best response only if it improves the value by at least $\alpha$. On $G_k$, it reaches the $2/k$ target in three rounds for every $\alpha\le 2/k$ (Proposition~\ref{prop:alphado}). It reaches any target within four rounds if $0<\alpha\le\min\{h,2/k\}$ and player~1 breaks attack-bit ties toward $1$ from round~3 on (Proposition~\ref{prop:alphado-clean}). Under adversarial ties, however, every threshold requires at least $2k$ rounds for targets $h\le 2/(3k)$ (Proposition~\ref{prop:alphado-lb}), compared with at most $4k$ rounds for interior meta-solvers at every $h$. We do not claim that either modification dominates.

\begin{proposition}[$\alpha$-double oracle reaches the $2/k$ target in three rounds]
\label{prop:alphado}
Run double oracle on $G_k$ from $\Pi_1^0=\{1^k\}$, $\Pi_2^0=\{0^k\}$ with any exact-Nash
meta-solver, exact best responses under arbitrary tie-breaking, and the update rule that
appends player $i$'s best response if and only if $\gap_i(\mu^t,\nu^t)\ge\alpha$. If $0<\alpha\le 2/k$,
the third meta-solution has $\max_i\gap_i = 2s/(k(s+2)) < 2/k$, where $s\le k-1$ is the number
of zeros the first appended strategy places on attack states. If $\alpha>2/k$, no strategy is
ever appended and the gap stays at $2/k$.
\end{proposition}

\citet{zhang2024exponential} build two further constructions on the \emph{$n$-bigger-number game} with $n = 2^k$, in which both players pick from $\{0,\dots,n-1\}$. Equal numbers score $0$. For distinct numbers, the bigger number wins $1$ from the other, or $2$ if they differ by one. The \emph{weak} variant always pays $1$ to the bigger number. Here, $M_t$ denotes the largest number in either population at round $t$.

\begin{proposition}[Response-driven runs need $\Omega(n)$ rounds for every meta-solver]
\label{prop:response}
Run DO on the $n$-bigger-number game with any meta-solver and any best-response tie-breaking, or on
the weak variant with any meta-solver and the tie-breaking that returns the smallest best response.
Then $M_{t+1}\le M_t+1$ at every round, and every profile supported on $\{0,\dots,M\}$ with
$M<n-1$ has $\max_i\gap_i\ge 1$. Consequently DO needs at least $n-1-M_0$ rounds to reach
$\max_i\gap_i<1$.
\end{proposition}

With independent uniform initial numbers, the expected round count is at least linear in $n = 2^k$ for every meta-solver because $\E[n-1-M_0]=(n-1)(2n-1)/(6n)$. On the weak variant, this bound depends on tie-breaking. Specifically, $n-1$ is a best response from $\{0\}$, and exact Nash with the largest-best-response tie-breaking stops in two rounds. The proposition is only a lower bound, and an interior meta-solver can also stall. These lower bounds motivate oracle modifications such as the perturbed best responses of \citet{dziwoki2026perturbing}.

\section{The Anchoring Deadlock and Its Repair}
\label{sec:anchor}

Perturbed follow-the-regularized-leader (FTRL) methods
\citep{mcmahan2011follow,syrgkanis2015fast}
anchor the current iterate to a slowly moving reference strategy
\citep{sokotaunified,perolat2022mastering,masaka2025power}.
The literal meta-level analogue anchors the meta-solution of round $t$ to
that of round $t-1$. Although this direct translation is provably broken, an
$\eps$-uniform mixture repairs it. Proofs for this section are in Appendix~\ref{app:anchor}.

\begin{theorem}[Anchoring deadlock at $\eps = 0$]
\label{thm:deadlock}
Run Algorithm~\ref{alg:ppsro} with $\eps = 0$, any temperatures
$\tau_t > 0$, and the stopping rule disabled, with $\rho^t := z^{t-1}$
for every $t \ge 1$, so that $\rho^1 = z^0$ is the uniform profile of
Algorithm~\ref{alg:ppsro}. Then for every round $t \ge 1$,
$\supp(\mu^t) \subseteq \supp(\mu^0)$ and
$\supp(\nu^t) \subseteq \supp(\nu^0)$: the meta-solution never places mass
on any strategy added after initialization, and exploitability can never
fall below the best value achievable on the initial supports:
$\NC(\mu^t,\nu^t) \ge \min\{\NC(\mu,\nu) :
\supp(\mu) \subseteq \supp(\mu^0),\ \supp(\nu) \subseteq \supp(\nu^0)\}$.
If the initial populations are singletons, the meta-solution is the same
at every round, and PSRO's exploitability is frozen at its initial level
forever.
\end{theorem}

At the lower-bound initialization on $G_k$, the populations are singletons. The frozen profile therefore keeps the $2/k$ gap that the adversarial schedule sustains for $2^{k-1}-1$ rounds, by Corollary~\ref{cor:coincide}. Zero mass on existing strategies drives the lower bound, whereas zero mass on newly added strategies causes deadlock. Positive mass removes both zero-mass mechanisms.

\begin{lemma}[Mass floor]
\label{lem:floor}
Let $(\mu^t,\nu^t) = \QRE_{\tau,\rho^t}(\hat A^t)$ in Algorithm~\ref{alg:ppsro}
with $\eps \in (0,1]$, and let the entries of $\hat A^t$ lie in $[-B,B]$. Then for every
$s \in \Pi_i^t$ with $|\Pi_i^t| = n_i$,
\begin{equation}
z^t_{i,s} \;\ge\; \frac{\eps}{n_i}\; e^{-2B/\tau}.
\end{equation}
For fixed $n_i$, $B$, $\tau$, the displayed lower bound
is nondecreasing in $\eps$.
\end{lemma}

This lower bound ensures that the meta-solver assigns at least this probability to every strategy, including each best response appended at an earlier round. The meta-solver is therefore interior, and the support deadlock of Theorem~\ref{thm:deadlock} cannot occur. Two guarantees follow.

\begin{proposition}[Progress and termination]
\label{prop:progress}
In Algorithm~\ref{alg:ppsro} with $\eps \in (0,1]$ and exact meta-games on any finite zero-sum game, each round $t$ either appends a new strategy or attains both exact best-response values inside the populations, satisfying \eqref{eq:stallgap}.
\begin{equation}
\label{eq:stallgap}
\NC(\mu^t,\nu^t) \le \tau_t
\Big(\log \tfrac{n_1}{\eps} + \log \tfrac{n_2}{\eps}\Big),
\quad n_i = |\Pi_i^t|.
\end{equation}
Thus the parameter-free \emph{no-new rule}, which halts when no new strategy is appended, terminates within $|S_1|+|S_2|$ rounds with terminal exploitability satisfying \eqref{eq:stallgap}.
\end{proposition}

The guarantee of Proposition~\ref{prop:progress} does not use the Lipschitz property of the meta-solver. That property matters only for the sensitivity of the meta-solution to payoff estimation error in Theorem~\ref{thm:lipschitz} and Corollary~\ref{cor:endtoend}.

Under the \emph{target rule}, Algorithm~\ref{alg:ppsro} stops when no best response improves the current profile by at least $\theta$. Whenever it stops, $\NC < 2\theta$ holds. With exact meta-games and $\tau_t \log(n_i/\eps) < \theta$ at every round, the target rule stops no later than the no-new rule by Proposition~\ref{prop:target}. On $G_k$ with exact meta-games, the anchored QRE with $\eps \in (0,1]$, $\theta \le 2/k$, and $\tau_t \le [k \log(e\, n_1 n_2/\eps)]^{-1}$ reaches $\max_i\gap_i<2/k$ within $4k$ rounds (Corollary~\ref{cor:anchored-escape}). On the other hand, some tie-breaking forces more than $\sqrt{\eps(k-1)/3}$ rounds (Proposition~\ref{prop:aqrelb}). At the temperatures $k\tau_j\le\eps/(j\log(j/\eps))$, some tie-breaking requires $\lfloor(k+1)/2\rfloor$ rounds (Proposition~\ref{prop:aqrelb2}), so the worst case over admissible schedules is $\Theta(k)$; for an arbitrary schedule satisfying \eqref{eq:tempcond}, only the bound of Proposition~\ref{prop:aqrelb} is known.

\section{Stability under Empirical Meta-Games}
\label{sec:stability}

Practical PSRO implementations estimate the meta-game from simulations \citep{wellman2006methods,LanctotZGLTPSG17,li2026correlated,li2026av}. The meta-solver therefore acts on $\hat A = A + E$ with estimation error $E$, where exact Nash admits no continuous single-valued selection. By contrast, the anchored QRE is Lipschitz in the payoff matrix because the KL-regularized saddle operator is $(\tau/2)$-strongly monotone in the summed $\ell_1$ norm \citep{sokotaunified,geist2019theory}. Proofs for this section are in Appendix~\ref{app:stability}.

\begin{theorem}[Lipschitz stability of the anchored QRE]
\label{thm:lipschitz}
Fix $\tau > 0$ and interior anchors $\rho$, and let
$z^\star(A) = (\mu^\star(A), \nu^\star(A))$ denote the unique solution of
\eqref{eq:qre}. For any two payoff matrices $A, \hat A$ of the same shape, with $\|\cdot\|_\infty$ the largest absolute entry,
\begin{equation}
\label{eq:lip}
\big\|\mu^\star(\hat A) - \mu^\star(A)\big\|_1
+ \big\|\nu^\star(\hat A) - \nu^\star(A)\big\|_1
\;\le\; \frac{2}{\tau}\, \big\|\hat A - A\big\|_\infty .
\end{equation}
\end{theorem}

The two Nash-based meta-solvers have no such bound. Exact Nash jumps by $\ell_1$-distance $2$ on a $1 \times 2$ meta-game, and mixing with uniform mass shrinks the jump without removing it.

\begin{proposition}[The $\eps$-mixed Nash is not continuous]
\label{prop:mixedjump}
Fix $\eps \in [0,1)$ and consider the $1 \times 2$ meta-games
$A_\gamma = [0, \gamma]$, in which player~2 chooses the column and
minimizes. For every $\gamma > 0$, the $\eps$-mixed Nash solutions
\eqref{eq:mixednash} of $A_\gamma$ and $A_{-\gamma}$ satisfy
\[
\big\|\nu(A_\gamma) - \nu(A_{-\gamma})\big\|_1 = 2(1-\eps),
\qquad
\|A_\gamma - A_{-\gamma}\|_\infty = 2\gamma .
\]
Hence no Lipschitz bound holds for the $\eps$-mixed Nash, while by
Theorem~\ref{thm:lipschitz} the anchored QRE with any fixed interior
anchor moves by at most $4\gamma/\tau$ between the same two games.
\end{proposition}

Across the $330$ configurations of Appendix~\ref{app:e4}, the Lipschitz bound of Theorem~\ref{thm:lipschitz} holds with zero violations, whereas exact Nash jumps by the full distance $2$ at the same noise scale.

We model each entry of $\hat A$ as an average of $m$ independent simulations in $[-B,B]$ with mean $A$ \citep{konicki2022exploiting}. Hoeffding's inequality \citep{hoeffding1963probability} then yields, with probability at least $1-\delta$,
\begin{equation}
\label{eq:hoeff}
\|\hat A - A\|_\infty \le B \sqrt{\tfrac{2}{m} \log \tfrac{2 n_1 n_2}{\delta}}
\;=:\; \kappa_m,
\quad\text{hence}\quad
\|z^\star(\hat A) - z^\star(A)\|_1 \le \tfrac{2\kappa_m}{\tau},
\end{equation}
degrading the computed profile's exploitability additively, as Corollary~\ref{cor:finite} shows.

\begin{corollary}[Terminal guarantee under noisy restricted payoffs]
\label{cor:endtoend}
Run Algorithm~\ref{alg:ppsro} with $\eps \in (0,1]$, $m$ fresh simulations per entry each round (independent given the round-$t$ history, each in $[-B,B]$ and with conditional mean equal to the true entry), an exact best-response oracle, all full-game payoffs in $[-B,B]$, and the Proposition~\ref{prop:progress} no-new rule, so at most $R = |S_1|+|S_2|$ rounds. Assume exact QRE computation. With probability at least $1-\delta$ ($\kappa_m$ at confidence $\delta/R$ and round-$t$ population sizes), at every reached round, comparing $\hat A^t$ with $A^t$ under the same realized populations, anchors and temperature:
(i) each appended strategy is an exact best response to a target within $\ell_1$-distance $2\kappa_m/\tau_t$ of the true meta-solution, hence a $4B\kappa_m/\tau_t$-approximate best response to it;
(ii) stopping at round $t$ yields
\begin{equation}
\label{eq:endtoend}
\NC(\mu^t,\nu^t)
\;\le\;
\underbrace{\tau_t\Big(\log\tfrac{n_1}{\eps} + \log\tfrac{n_2}{\eps}\Big)}_{\text{perturbation bias}}
\;+\;
\underbrace{4\,\kappa_m}_{\text{estimation noise}} .
\end{equation}
\end{corollary}

On the lower-bound family, our escape guarantee survives estimation noise at the same rate. Suppose the hypotheses of Theorem~\ref{thm:escape} hold: interior anchors, temperatures satisfying \eqref{eq:tempcond}, and exact best responses. Then averaging $m \ge 32\,B^2 k^2\, \log\!\big(2(4k)^3/\delta\big)$ fresh simulations per restricted-game entry reaches $\max_i \gap_i < 2/k$ within $4k$ rounds with probability at least $1-\delta$ (Corollary~\ref{cor:noisy-escape}).

Increasing the temperature $\tau$ enlarges the terminal bias in \eqref{eq:endtoend} while shrinking the per-round sensitivity $2\kappa_m/\tau$ of Theorem~\ref{thm:lipschitz}. Let $L = \log(n_1/\eps) + \log(n_2/\eps)$. For a target precision $\varepsilon'>0$, choosing $\tau_t \le \varepsilon'/(2L)$ and running $m \ge 128 B^2 \varepsilon'^{-2} \log(2R^3/\delta)$ simulations per entry bounds both terms of \eqref{eq:endtoend} by $\varepsilon'/2$ (Remark~\ref{rem:biasvar}).

\section{Experiments}
\label{sec:exp}

\begin{figure}[t]
\centering
\begin{subfigure}[t]{0.42\linewidth}
\centering
\includegraphics[width=\linewidth]{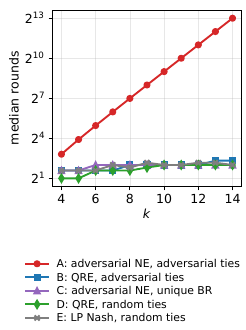}
\caption{Five selection regimes.}
\label{fig:escape}
\end{subfigure}\hspace{0.02\linewidth}
\begin{subfigure}[t]{0.42\linewidth}
\centering
\includegraphics[width=\linewidth]{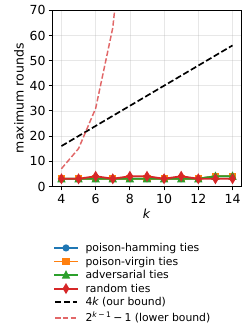}
\caption{Delaying adversaries.}
\label{fig:poison}
\end{subfigure}
\caption{Rounds until the gap falls below $2/k$ on $G_k$; lower is better. (a)~For the adversarial schedule (A) we plot the $2^{k-1}-1$ rounds in which the replay holds the gap at $2/k$, a lower bound on its stopping round; groups B to E need at most $9$ rounds. (b)~Against four tie-breaking schedules the anchored QRE needs at most $4$ rounds.}
\label{fig:escape-poison}
\end{figure}

We evaluate tabular PSRO with exact best responses and exploitability on OpenSpiel games \citep{lanctot2019openspiel}, where noise enters only through the estimated meta-game \citep{wellman2006methods}. We compare exact linear-programming Nash (\textsc{ne}), $\eps$-mixed Nash (\textsc{ne+u}), the projected replicator dynamics \textsc{prd} \citep{LanctotZGLTPSG17} and the time-averaged replicator dynamics \textsc{rrd} \citep{wang2023regularization}, $\alpha$-Rank \citep{omidshafiei2019alpha}, maximum-entropy Nash \citep{balduzzi2018re}, uniform-anchor QRE (\textsc{qre-u}), and Algorithm~\ref{alg:ppsro}'s anchored QRE (\textsc{aqre}, initial temperature $\tau_0 = 0.5$, decay $0.8$). The anchor weight $\eps$ is $0.3$ in the noisy controlled studies, tuned on separate seeds, $10^{-2}$ on $G_k$, and $0.1$ in the terminal-bound study. The deadlock and ablation studies sweep $\eps$. In controlled-noise comparisons, paired bootstrap intervals \citep{efron1992bootstrap} ($2{,}000$ resamples over $10$ cell seeds) capture seed-to-seed variation. Cellwise differences are significant when their intervals exclude zero.

\label{sec:exp-escape}\label{sec:exp-poison}\label{sec:exp-gk-baselines}%
Does our sufficient condition reduce round counts on the lower-bound family $G_k$, and how loose is the $4k$ bound? Figure~\ref{fig:escape-poison} and Table~\ref{tab:escape} cover $k = 4,\dots,14$ from the lower-bound initialization. There, the adversarial schedule of \citet{zhang2024exponential} holds the gap at $2/k$ for $2^{k-1}-1$ rounds, with fitted $\log_2$ slope $1.014$. Substituting \textsc{qre-u} finishes in $\le 5$ rounds under adversarial ties. Under temperature cap \eqref{eq:tempcond}, \textsc{aqre} takes $\le 4$ rounds against four tie-breaking schedules, while \textsc{ne+u} stops in $3$ rounds at $k = 6, 10, 14$. Across $368$ pre-termination \textsc{aqre} rounds, the forcing gain of Lemma~\ref{lem:forcing}, its forcing payoff gap, is strictly positive in all $170$ forced-bit rounds, with no bit forced in any first round. Varying solver tolerances changes no round count. Under the tested tie rules, every interior meta-solver stops in a few rounds. The constructive adversaries of Table~\ref{tab:constructive} force at least $\lfloor(k+1)/2\rfloor$ rounds.

How does changing the meta-solver compare with $\alpha$-double oracle on $G_k$? Proposition~\ref{prop:alphado} settles this case on $G_k$: the $\alpha$-double oracle reaches the $2/k$ target in three rounds for $\alpha \le 2/k$ and stalls for $\alpha > 2/k$. The probe in Table~\ref{tab:gkprobes} at $k = 6, 10, 14$ agrees. Every run finishes in three rounds for $\alpha = 0.01$ and $\alpha = 0.1$, whereas no best response is added at $\alpha = 0.5$.

\begin{table}[t]
\centering
\setlength{\tabcolsep}{2pt}
\caption{Rounds until the gap falls below $2/k$ on $G_k$ for the $\eps$-mixed Nash (P1) and $\alpha$-double oracle (P2). Median over $3$ seeds, with the number of seeds reaching the target in parentheses.}
\label{tab:gkprobes}
\begin{tabular}{llccc}
\toprule
probe & method & $k{=}6$ & $k{=}10$ & $k{=}14$ \\
\midrule
P1 & \textsc{ne+u} & 3 (3/3) & 3 (3/3) & 3 (3/3) \\
P2, $\alpha = 0.01$ & $\alpha$-double oracle & 3 (3/3) & 3 (3/3) & 3 (3/3) \\
P2, $\alpha = 0.1$ & $\alpha$-double oracle & 3 (3/3) & 3 (3/3) & 3 (3/3) \\
P2, $\alpha = 0.5$ & $\alpha$-double oracle & stall (0/3) & stall (0/3) & stall (0/3) \\
\bottomrule
\end{tabular}
\end{table}

Is the boundary of our sufficient condition real? We test the bigger-number games behind the response-driven lower bounds across $100$ combinations of game, $k \in \{3,\dots,7\}$, and seed. On every combination, \textsc{ne}, \textsc{ne+u}, \textsc{qre-u}, and \textsc{aqre} produce the same round count. Table~\ref{tab:response} reports mean counts of $2.3$, $4.0$, $7.4$, $14.4$, and $28.3$ for $k = 3,\dots,7$, roughly doubling with each increment of $k$, consistent with Proposition~\ref{prop:response}. Changing the meta-solver does not help on these games.

\begin{table}[t]
\centering
\setlength{\tabcolsep}{1.5pt}
\caption{Paired difference in the trajectory-own area under the exact-exploitability curve (AUC) of the anchored QRE against the strongest baseline of each cell. Mean $\pm$ the larger half-width of the paired bootstrap interval, $10$ seeds per cell. Negative values favor the anchored QRE. Cells marked $*$, $\dagger$, $\ddagger$ compare against the uniform-anchor QRE, maximum-entropy Nash and $\alpha$-Rank. Unmarked cells compare against RRD.}
\label{tab:multigame}
\begin{tabular}{@{}lccc@{}}
\toprule
domain & $m{=}10$ & $m{=}100$ & $m{=}1000$ \\
\midrule
matrix ($30{\times}30$) & $-0.07 \pm 0.13$ & $-0.09 \pm 0.06^{*}$ & $-0.04 \pm 0.06^{*}$ \\
Goofspiel-4 & $-0.25 \pm 0.03^{\dagger}$ & $-0.31 \pm 0.04^{\dagger}$ & $-0.30 \pm 0.03^{\dagger}$ \\
Goofspiel-5 & $-0.03 \pm 0.02^{*}$ & $-0.04 \pm 0.01^{*}$ & $-0.04 \pm 0.01^{*}$ \\
Leduc poker & $+0.22 \pm 0.09^{\ddagger}$ & $-0.03 \pm 0.11^{\ddagger}$ & $-0.02 \pm 0.04^{*}$ \\
liar's dice (1d4) & $+0.00 \pm 0.03^{\ddagger}$ & $+0.01 \pm 0.03^{\ddagger}$ & $+0.01 \pm 0.02^{\ddagger}$ \\
Kuhn poker & $-0.03 \pm 0.07^{*}$ & $-0.00 \pm 0.03^{*}$ & $-0.02 \pm 0.02^{*}$ \\
dark hex ($2{\times}2$) & $+0.06 \pm 0.05^{*}$ & $+0.07 \pm 0.04^{*}$ & $+0.06 \pm 0.03^{*}$ \\
\bottomrule
\end{tabular}
\end{table}

\begin{figure}[t]
\centering
\includegraphics[width=0.75\linewidth]{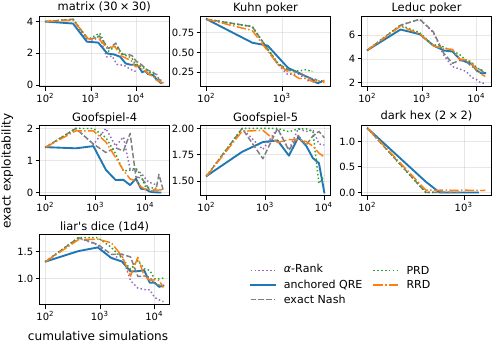}
\caption{Exact exploitability against cumulative simulations ($m = 100$ episodes per entry, mean over seeds, lower is better) for five meta-solvers on seven domains.}
\label{fig:multigame}
\end{figure}

\begin{table}[t]
\centering
\setlength{\tabcolsep}{3pt}
\caption{Rounds until $\max_i \gap_i \le 0.5$ on the $n$-bigger-number games ($n=2^k$, $10$ seeds). The four meta-solvers give the same count in every run; best-response ties are resolved by returning the smallest best response. All runs start from one uniformly random number per player, the same pair for both variants. The proposition bounds rounds for target $1$; target $0.5$ is stricter, so the bound applies.}
\label{tab:response}
\begin{tabular}{lccccc}
\toprule
 & $k=3$ & $k=4$ & $k=5$ & $k=6$ & $k=7$ \\
\midrule
mean rounds & $2.3$ & $4.0$ & $7.4$ & $14.4$ & $28.3$ \\
maximum rounds & $4$ & $8$ & $16$ & $32$ & $63$ \\
\bottomrule
\end{tabular}
\end{table}

\label{sec:exp-deadlock}%
Does uniform mixing repair the support deadlock? On a $60 \times 60$ Gaussian matrix game with the previous meta-solution as the anchor, setting $\eps = 0$ gives new strategies zero weight. Exploitability stalls and all $10$ seeds deadlock, whereas Table~\ref{tab:epsgrid} shows no deadlock at any tested $\eps > 0$. On the exact meta-game, $\eps = 0.5$ beats the pure uniform anchor ($\eps = 1$), reaching final exploitability $0.253$ versus $0.406$ (paired difference $-0.154 \pm 0.037$). Under fresh noise ($m \in \{50, 200\}$ simulations per entry), the comparison yields no significant difference. Thus, uniform mixing is sufficient, and the previous meta-solution helps on the exact meta-game.

\begin{table}[t]
\centering
\setlength{\tabcolsep}{3pt}
\caption{Anchor weight $\eps$ on the $60\times60$ matrix game ($10$ seeds). A deadlock is a run with stalled exploitability and maximum new-strategy weight below $10^{-6}$ after round $5$. Weight is the median over seeds, final exploitability the mean. The row ``raw'' uses the unmodified previous meta-solution as the anchor ($\eps=0$).}
\label{tab:deadlock}
\label{tab:epsgrid}
\begin{tabular}{lcccc}
\toprule
$\eps$ & deadlocks & new-strategy weight & final expl. & std \\
\midrule
$0$ (raw) & $10/10$ & $0$ & $4.46$ & n/a \\
$10^{-3}$ & $0/10$ & $5.4\times 10^{-2}$ & $1.637$ & $0.333$ \\
$10^{-2}$ & $0/10$ & $1.4\times 10^{-1}$ & $1.106$ & $0.160$ \\
$10^{-1}$ & $0/10$ & $2.4\times 10^{-1}$ & $0.672$ & $0.133$ \\
$0.3$ & $0/10$ & $4.2\times 10^{-1}$ & $0.298$ & $0.055$ \\
$0.5$ & $0/10$ & $5.4\times 10^{-1}$ & $0.253$ & $0.029$ \\
$1.0$ & $0/10$ & $6.3\times 10^{-1}$ & $0.406$ & $0.066$ \\
\bottomrule
\end{tabular}
\end{table}

\label{sec:exp-pareto}\label{sec:exp-degradation}\label{sec:exp-ablation}%
What does \textsc{aqre} gain over \textsc{ne+u} in noisy meta-games? We evaluate seven domains across $m \in \{10, 100, 1000\}$ episodes per entry, $21$ cells in total: a $30\times 30$ Gaussian matrix, Kuhn and Leduc poker, Goofspiel-4, Goofspiel-5, dark hex, and liar's dice with one 4-sided die. We measure the normalized area under the exact-exploitability curve (AUC) against $\log_{10}$ cumulative simulations, divided by each trajectory's own log-range, where lower is better; Table~\ref{tab:multigame} and Figure~\ref{fig:multigame} report the results. Under the common simulation budget of Table~\ref{tab:commonauc}, \textsc{aqre} beats and loses to \textsc{rrd} in $16$ and $3$ cells, and to \textsc{ne+u} in $16$ and $3$ cells. On the pairwise common budget of Table~\ref{tab:commonqreu}, \textsc{aqre} beats and loses to \textsc{qre-u} in $10$ and $3$ cells. In all three comparisons, every loss is on dark hex. On the trajectory-own axis, \textsc{aqre} beats \textsc{ne+u} in $19$ cells with $0$ losses and \textsc{rrd} in $13$ cells with $1$ loss. On the common-budget axis, the three dark-hex cells against \textsc{ne+u} reverse sign: their differences move from $-0.216$, $-0.217$, and $-0.233$ in Table~\ref{tab:fixedcomp} to $+0.130$, $+0.102$, and $+0.107$. At $m=100$, the final budgets span a factor of $4.53$ across the eight solvers.

To examine estimation stability, the fixed-population probe of Table~\ref{tab:variance} re-estimates the meta-game at the final temperature $\tau_T = 0.02$ with the anchor frozen at the last meta-solution. Here \textsc{aqre} yields output standard deviation $1.07$ to $2.48$ times smaller than \textsc{ne} and noiseless-solution displacement $1.14$ to $1.97$ times smaller, where ratios are means of per-seed ratios and the paired bootstrap interval excludes 1 in every cell. At first-round temperature $0.4$, uniform-anchor QRE cuts spread $2.6$ to $3.8$ times in Table~\ref{tab:variancefull}, while matrix $\alpha$-Rank is lower, at $0.026$, $0.009$, $0.003$ versus $0.045$, $0.015$, $0.005$. Because this probe fixes the population and the anchor, it does not establish an end-to-end cause. The cost, shown in Table~\ref{tab:adoption}, is slower adoption. On Kuhn poker and dark hex, an appended best response receives $0.23$ to $0.31$ \textsc{aqre} mass versus $0.44$ to $0.53$ under \textsc{qre-u}. Although \textsc{aqre} reaches zero exploitability on dark hex, \textsc{qre-u}'s significant AUC advantage sits in those three dark-hex cells.

\begin{table}[t]
\centering
\setlength{\tabcolsep}{1.5pt}
\caption{Standard deviation of the output exploitability when the meta-game of a fixed population is re-estimated at $m$ episodes per entry (mean over $10$ seeds, $50$ re-estimates per seed). \textsc{aqre-frozen} anchors at the last meta-solution at the realized temperature $\tau_T = 0.02$; \textsc{qre-u}@$\tau_T$ is the uniform-anchor QRE at $\tau_T$; \textsc{qre-u}@$0.4$ is the uniform-anchor QRE at the first-round temperature $\tau_1 = 0.8\,\tau_0 = 0.4$. Lower is more stable.}
\label{tab:variance}
\begin{tabular}{lcccccc}
\toprule
domain & $m$ & \textsc{ne} & $\alpha$-Rank & \textsc{aqre-frozen} & \textsc{qre-u}$\tau_T$ & \textsc{qre-u}$0.4$ \\
\midrule
matrix ($30{\times}30$) & 10 & $0.110$ & $0.026$ & $0.089$ & $0.091$ & $0.045$ \\
matrix ($30{\times}30$) & 100 & $0.043$ & $0.009$ & $0.027$ & $0.028$ & $0.015$ \\
matrix ($30{\times}30$) & 1000 & $0.019$ & $0.003$ & $0.008$ & $0.009$ & $0.005$ \\
Kuhn poker & 10 & $0.116$ & $0.060$ & $0.109$ & $0.110$ & $0.045$ \\
Kuhn poker & 100 & $0.060$ & $0.034$ & $0.050$ & $0.050$ & $0.016$ \\
\bottomrule
\end{tabular}
\end{table}

\label{sec:exp-scaling}\label{sec:exp-endtoend}%
Do the stability bounds hold in computation? The Lipschitz bound \eqref{eq:lip} holds on all $330$ tested configurations, and the terminal bound \eqref{eq:endtoend} holds on all $80$ runs, loose by a factor of $6$ to $33$. $40$ runs use the no-new rule that Corollary~\ref{cor:endtoend} covers. The other $40$ use the target rule of Algorithm~\ref{alg:ppsro}, for which the terminal bound is an empirical check and the applicable guarantee is $\NC < 2\theta$ (Proposition~\ref{prop:target}). Appendix~\ref{app:impl} lists every criterion fixed before the runs, including those that failed, and Appendix~\ref{app:e5} reports a learned-oracle study that does not separate the meta-solvers.

\section{Related Work}
\label{sec:related}

Prior variants of double oracle and PSRO \citep{mcmahan2003planning,bosansky2014exact,LanctotZGLTPSG17}, surveyed by \citet{bighashdel2024policy}, alter the loop's response side. Extensive-form \citep{mcaleer2021xdo}, pipeline \citep{mcaleer2020pipeline}, and efficient designs \citep{zhou2022efficient}, alongside online \citep{dinh2021online,DBLP:journals/corr/abs-2411-00954} and regret-minimizing oracles \citep{tang2023regret}, change strategy generation. \citet{dziwoki2026perturbing} perturb oracle payoffs, proving logarithmic expected rounds on bigger-number constructions while keeping exact Nash meta-solvers. Their oracle perturbation addresses best-response lower bounds. Our meta-solver change addresses meta-solution selection lower bounds.

On the meta-solver side, perturbed and regularized fixed-game learning starts with stochastic fictitious play \citep{hofbauer2002global} and quantal-response equilibrium \citep{mckelvey1995quantal}, unified under follow-the-regularized-leader \citep{mcmahan2011follow} with fast rates \citep{syrgkanis2015fast}. Subsequent fixed-game methods include magnetic mirror descent \citep{sokotaunified}, Regularized Nash Dynamics (R-NaD) at Stratego scale \citep{perolat2022mastering}, and abstraction guarantees \citep{sokota2023abstracting}. Further fixed-game developments cover sampled perturbed follow-the-regularized-leader \citep{masaka2025power}, last-iterate perturbed mirror descent \citep{abe2022mutation,abe2024adaptively,abe2026asymmetric}, and KL-regularized Markov decision processes and search \citep{geist2019theory,jacob2022modeling}. In PSRO practice, \citet{wang2023regularization} regularize replicator dynamics as the meta-solver. By contrast, for the anchored QRE we prove a polynomial round bound on $G_k$ and payoff Lipschitz stability.

For round-complexity lower bounds, \citet{zhang2024exponential} construct bigger-number games with unique equilibria or responses and analyze the depth-two family $G_k$. On $G_k$, adversarial Nash equilibria and best-response ties force $2^{k-1}$ rounds. Their $G_k$ proof fails for $\alpha$-double oracle, which hits the $2/k$ target in three rounds if $\alpha \le 2/k$ and stalls if $\alpha > 2/k$ (Proposition~\ref{prop:alphado}). Exponential lower bounds also hold for fictitious play and follow-the-regularized-leader \citep{panageas2023exponential,anagnostides2026doubly}. Appendix~\ref{app:rel} surveys further related work on meta-strategy solvers and empirical game-theoretic analysis. Here, we prove a $4k$-round bound on $G_k$ via interior meta-solvers.

\section{Conclusion}
\label{sec:conclusion}

The $2^{k-1}$ lower bound on $G_k$ relies on meta-solutions that place zero mass on strategies needed to force a reply. On $G_k$ from the lower-bound initialization, under exact best responses and adversarial ties, any interior meta-solver with restricted gaps at most $h/2$ reaches $\max_i\gap_i<h$ within $4k$ rounds. For the anchored QRE, the escape also holds under estimated meta-games at the simulation budget of Corollary~\ref{cor:noisy-escape}. At $h=2/k$, the class bound is $\Theta(k)$: under adversarial selections and ties, both meta-solvers can require $\lfloor(k+1)/2\rfloor$ rounds by Propositions~\ref{prop:classlb} and~\ref{prop:aqrelb2}, whereas $4k$ rounds suffice. On $G_k$ up to $k=14$, the anchored QRE stops within four rounds against four tie-breaking schedules, while the adversarial schedule holds the gap at $2/k$ for $2^{k-1}-1$ rounds, which is $8{,}191$ rounds at $k=14$.

Open problems include finding a checkable condition for such bounds on general games, sharpening the rate of the anchored QRE under \eqref{eq:tempcond}, and proving an upper bound for the $\alpha$-double oracle at $h\le 2/(3k)$. It also remains open to characterize which structured families admit round bounds polynomial in $\log n$.

\bibliography{references}

@inproceedings{zhang2024exponential,
  title={Exponential lower bounds on the double oracle algorithm in zero-sum games},
  author={Zhang, Brian Hu and Sandholm, Tuomas},
  booktitle={Proceedings of the Thirty-Third International Joint Conference on Artificial Intelligence},
  pages={3032--3039},
  year={2024}
}

@article{masaka2025power,
  title={On the Power of Perturbation under Sampling in Solving Extensive-Form Games},
  author={Masaka, Wataru and Sakamoto, Mitsuki and Abe, Kenshi and Ariu, Kaito and Sandholm, Tuomas and Iwasaki, Atsushi},
  journal={arXiv preprint arXiv:2501.16600},
  year={2025}
}

@inproceedings{sokotaunified,
  title={A Unified Approach to Reinforcement Learning, Quantal Response Equilibria, and Two-Player Zero-Sum Games},
  author={Sokota, Samuel and D'Orazio, Ryan and Kolter, J Zico and Loizou, Nicolas and Lanctot, Marc and Mitliagkas, Ioannis and Brown, Noam and Kroer, Christian},
  booktitle={The Eleventh International Conference on Learning Representations},
  year={2023}
}

@inproceedings{sokota2023abstracting,
  title={Abstracting imperfect information away from two-player zero-sum games},
  author={Sokota, Samuel and D'Orazio, Ryan and Ling, Chun Kai and Wu, David J and Kolter, J Zico and Brown, Noam},
  booktitle={International Conference on Machine Learning},
  pages={32169--32193},
  year={2023},
  organization={PMLR}
}

@article{perolat2022mastering,
  title={Mastering the game of Stratego with model-free multiagent reinforcement learning},
  author={Perolat, Julien and De Vylder, Bart and Hennes, Daniel and Tarassov, Eugene and Strub, Florian and de Boer, Vincent and Muller, Paul and Connor, Jerome T. and Burch, Neil and Anthony, Thomas and McAleer, Stephen and Elie, Romuald and Cen, Sarah H. and Wang, Zhe and Gruslys, Audrunas and Malysheva, Aleksandra and Khan, Mina and Ozair, Sherjil and Timbers, Finbarr and Pohlen, Toby and Eccles, Tom and Rowland, Mark and Lanctot, Marc and Lespiau, Jean-Baptiste and Piot, Bilal and Omidshafiei, Shayegan and Lockhart, Edward and Sifre, Laurent and Beauguerlange, Nathalie and Munos, Remi and Silver, David and Singh, Satinder and Hassabis, Demis and Tuyls, Karl},
  journal={Science},
  volume={378},
  number={6623},
  pages={990--996},
  year={2022},
  doi={10.1126/science.add4679},
  url={https://www.science.org/doi/abs/10.1126/science.add4679},
  publisher={American Association for the Advancement of Science}
}

@article{mcaleer2021xdo,
  title={XDO: A double oracle algorithm for extensive-form games},
  author={McAleer, Stephen and Lanier, John B and Wang, Kevin A and Baldi, Pierre and Fox, Roy},
  journal={Advances in Neural Information Processing Systems},
  volume={34},
  pages={23128--23139},
  year={2021}
}

@article{bosansky2014exact,
  title={An exact double-oracle algorithm for zero-sum extensive-form games with imperfect information},
  author={Bosansky, Branislav and Kiekintveld, Christopher and Lisy, Viliam and Pechoucek, Michal},
  journal={Journal of Artificial Intelligence Research},
  volume={51},
  pages={829--866},
  year={2014}
}

@inproceedings{tang2023regret,
  title={Regret-minimizing double oracle for extensive-form games},
  author={Tang, Xiaohang and Dinh, Le Cong and McAleer, Stephen Marcus and Yang, Yaodong},
  booktitle={International Conference on Machine Learning},
  pages={33599--33615},
  year={2023},
  organization={PMLR}
}

@inproceedings{konicki2022exploiting,
  title={Exploiting extensive-form structure in empirical game-theoretic analysis},
  author={Konicki, Christine and Chakraborty, Mithun and Wellman, Michael P},
  booktitle={International Conference on Web and Internet Economics},
  pages={132--149},
  year={2022},
  organization={Springer}
}

@inproceedings{LanctotZGLTPSG17,
  title={A Unified Game-Theoretic Approach to Multiagent Reinforcement Learning},
  author={Lanctot, Marc and Zambaldi, Vin{\'{\i}}cius Flores and Gruslys, Audrunas and Lazaridou, Angeliki and Tuyls, Karl and P{\'e}rolat, Julien and Silver, David and Graepel, Thore},
  booktitle={NIPS},
  pages={4190--4203},
  year={2017}
}

@article{mckelvey1995quantal,
  title={Quantal response equilibria for normal form games},
  author={McKelvey, Richard D and Palfrey, Thomas R},
  journal={Games and economic behavior},
  volume={10},
  number={1},
  pages={6--38},
  year={1995},
  publisher={Elsevier}
}

@inproceedings{muller2020generalized,
  title={A Generalized Training Approach for Multiagent Learning},
  author={Muller, Paul and Omidshafiei, Shayegan and Rowland, Mark and Tuyls, Karl and P{\'e}rolat, Julien and Liu, Siqi and Hennes, Daniel and Marris, Luke and Lanctot, Marc and Hughes, Edward and Wang, Zhe and Lever, Guy and Heess, Nicolas and Graepel, Thore and Munos, Remi},
  booktitle={International Conference on Learning Representations},
  year={2020},
  url={https://openreview.net/forum?id=Bkl5kxrKDr}
}

@article{mcaleer2020pipeline,
  title={Pipeline psro: A scalable approach for finding approximate nash equilibria in large games},
  author={McAleer, Stephen and Lanier, John B and Fox, Roy and Baldi, Pierre},
  journal={Advances in neural information processing systems},
  volume={33},
  pages={20238--20248},
  year={2020}
}

@inproceedings{wang2023regularization,
  title={Regularization for Strategy Exploration in Empirical Game-Theoretic Analysis},
  author={Wang, Yongzhao and Wellman, Michael P},
  booktitle={Proceedings of the 2023 International Conference on Autonomous Agents and Multiagent Systems},
  pages={2484--2486},
  year={2023}
}

@inproceedings{gemp2022sample,
  title={Sample-based Approximation of Nash in Large Many-Player Games via Gradient Descent},
  author={Gemp, Ian and Savani, Rahul and Lanctot, Marc and Bachrach, Yoram and Anthony, Thomas and Everett, Richard and Tacchetti, Andrea and Eccles, Tom and Kram{\'a}r, J{\'a}nos},
  booktitle={Proceedings of the 21st International Conference on Autonomous Agents and Multiagent Systems},
  pages={507--515},
  year={2022}
}

@inproceedings{mcmahan2003planning,
  title={Planning in the presence of cost functions controlled by an adversary},
  author={McMahan, H Brendan and Gordon, Geoffrey J and Blum, Avrim},
  booktitle={Proceedings of the 20th international conference on machine learning (ICML-03)},
  pages={536--543},
  year={2003}
}

@article{hofbauer2002global,
  title={On the global convergence of stochastic fictitious play},
  author={Hofbauer, Josef and Sandholm, William H},
  journal={Econometrica},
  volume={70},
  number={6},
  pages={2265--2294},
  year={2002},
  publisher={Wiley Online Library}
}

@article{omidshafiei2019alpha,
  title={$\alpha$-rank: Multi-agent evaluation by evolution},
  author={Omidshafiei, Shayegan and Papadimitriou, Christos and Piliouras, Georgios and Tuyls, Karl and Rowland, Mark and Lespiau, Jean-Baptiste and Czarnecki, Wojciech M and Lanctot, Marc and Perolat, Julien and Munos, Remi},
  journal={Scientific reports},
  volume={9},
  number={1},
  pages={9937},
  year={2019},
  publisher={Nature Publishing Group UK London}
}

@inproceedings{wellman2006methods,
  title={Methods for empirical game-theoretic analysis},
  author={Wellman, Michael P},
  booktitle={AAAI},
  pages={1552--1556},
  year={2006}
}

@article{zhou2022efficient,
  title={Efficient policy space response oracles},
  author={Zhou, Ming and Chen, Jingxiao and Wen, Ying and Zhang, Weinan and Yang, Yaodong and Yu, Yong and Wang, Jun},
  journal={arXiv preprint arXiv:2202.00633},
  year={2022}
}

@inproceedings{bighashdel2024policy,
  title={Policy space response oracles: a survey},
  author={Bighashdel, Ariyan and Wang, Yongzhao and McAleer, Stephen and Savani, Rahul and Oliehoek, Frans A},
  booktitle={Proceedings of the Thirty-Third International Joint Conference on Artificial Intelligence},
  pages={7951--7961},
  year={2024}
}

@article{dinh2021online,
  title={Online double oracle},
  author={Dinh, Le Cong and Yang, Yaodong and McAleer, Stephen and Tian, Zheng and Nieves, Nicolas Perez and Slumbers, Oliver and Mguni, David Henry and Ammar, Haitham Bou and Wang, Jun},
  journal={arXiv preprint arXiv:2103.07780},
  year={2021}
}

@article{DBLP:journals/corr/abs-2411-00954,
  title={Sample-Efficient Regret-Minimizing Double Oracle in Extensive-Form Games},
  author={Tang, Xiaohang and Wang, Chiyuan and Ma, Chengdong and Bogunovic, Ilija and McAleer, Stephen and Yang, Yaodong},
  journal={CoRR},
  volume={abs/2411.00954},
  year={2024}
}

@article{mckelvey1998quantal,
  title={Quantal response equilibria for extensive form games},
  author={McKelvey, Richard D and Palfrey, Thomas R},
  journal={Experimental economics},
  volume={1},
  number={1},
  pages={9--41},
  year={1998},
  publisher={Kluwer Academic Publishers}
}

@inproceedings{abe2024adaptively,
  title={Adaptively perturbed mirror descent for learning in games},
  author={Abe, Kenshi and Ariu, Kaito and Sakamoto, Mitsuki and Iwasaki, Atsushi},
  booktitle={Proceedings of the 41st International Conference on Machine Learning},
  pages={31--80},
  year={2024}
}

@inproceedings{abe2022mutation,
  title={Mutation-driven follow the regularized leader for last-iterate convergence in zero-sum games},
  author={Abe, Kenshi and Sakamoto, Mitsuki and Iwasaki, Atsushi},
  booktitle={Uncertainty in Artificial Intelligence},
  pages={1--10},
  year={2022},
  organization={PMLR}
}

@inproceedings{mcmahan2011follow,
  title={Follow-the-regularized-leader and mirror descent: Equivalence theorems and l1 regularization},
  author={McMahan, Brendan},
  editor={Gordon, Geoffrey and Dunson, David and Dud{\'i}k, Miroslav},
  booktitle={Proceedings of the Fourteenth International Conference on Artificial Intelligence and Statistics},
  pages={525--533},
  volume={15},
  series={Proceedings of Machine Learning Research},
  address={Fort Lauderdale, FL, USA},
  month={11--13 Apr},
  publisher={PMLR},
  year={2011}
}

@inproceedings{jacob2022modeling,
  title={Modeling strong and human-like gameplay with KL-regularized search},
  author={Jacob, Athul Paul and Wu, David J and Farina, Gabriele and Lerer, Adam and Hu, Hengyuan and Bakhtin, Anton and Andreas, Jacob and Brown, Noam},
  booktitle={International Conference on Machine Learning},
  pages={9695--9728},
  year={2022},
  organization={PMLR}
}

@inproceedings{geist2019theory,
  title={A theory of regularized markov decision processes},
  author={Geist, Matthieu and Scherrer, Bruno and Pietquin, Olivier},
  booktitle={International Conference on Machine Learning},
  pages={2160--2169},
  year={2019},
  organization={PMLR}
}

@inproceedings{abe2026asymmetric,
  title={Asymmetric Perturbation in Solving Bilinear Saddle-Point Optimization},
  author={Abe, Kenshi and Sakamoto, Mitsuki and Ariu, Kaito and Iwasaki, Atsushi},
  booktitle={Forty-third International Conference on Machine Learning},
  year={2026},
  url={https://openreview.net/forum?id=fyae4jQ9Lw}
}

@article{syrgkanis2015fast,
  title={Fast convergence of regularized learning in games},
  author={Syrgkanis, Vasilis and Agarwal, Alekh and Luo, Haipeng and Schapire, Robert E},
  journal={Advances in Neural Information Processing Systems},
  volume={28},
  year={2015}
}

@article{smith2023co,
  title={Co-learning empirical games and world models},
  author={Smith, Max Olan and Wellman, Michael P},
  journal={arXiv preprint arXiv:2305.14223},
  year={2023}
}

@article{panageas2023exponential,
  title={Exponential lower bounds for fictitious play in potential games},
  author={Panageas, Ioannis and Patris, Nikolas and Skoulakis, Stratis and Cevher, Volkan},
  journal={Advances in Neural Information Processing Systems},
  volume={36},
  pages={32401--32423},
  year={2023}
}

@inproceedings{anagnostides2026doubly,
  title={(Doubly) Exponential Lower Bounds for Follow the Regularized Leader in Potential Games},
  author={Anagnostides, Ioannis and Panageas, Ioannis and Patris, Nikolas and Sandholm, Tuomas},
  booktitle={Forty-third International Conference on Machine Learning},
  year={2026},
  url={https://openreview.net/forum?id=l6KZJO7w48}
}

@article{li2026correlated,
  title={Correlated Chance Sampling for Monte Carlo Counterfactual Regret Minimization},
  author={Li, Boning and Chen, Yu and Huang, Longbo},
  journal={arXiv preprint arXiv:2607.27035},
  year={2026}
}

@article{li2026av,
  title={AV-AIVAT: 74x Cheaper Agent Evaluation with Certified Anytime-Valid Stopping in Imperfect-Information Games},
  author={Li, Boning and Chen, Yu and Huang, Longbo},
  journal={arXiv preprint arXiv:2608.06362},
  year={2026}
}

@article{li2026real,
  title={Real-Time Parallel Counterfactual Regret Minimization},
  author={Li, Boning and Huang, Longbo},
  journal={arXiv preprint arXiv:2605.19928},
  year={2026}
}

@incollection{kuhn1950simplified,
  title={A simplified two-person poker},
  author={Kuhn, Harold W.},
  editor={Kuhn, Harold W. and Tucker, Albert W.},
  booktitle={Contributions to the Theory of Games, Volume {I}},
  series={Annals of Mathematics Studies},
  volume={24},
  pages={97--103},
  publisher={Princeton University Press},
  year={1950}
}

@article{ross1971goofspiel,
  title={Goofspiel---the game of pure strategy},
  author={Ross, Sheldon M},
  journal={Journal of Applied Probability},
  volume={8},
  number={3},
  pages={621--625},
  year={1971},
  publisher={Cambridge University Press}
}

@inproceedings{southey2005bayes,
  title={Bayes' bluff: opponent modelling in poker},
  author={Southey, Finnegan and Bowling, Michael and Larson, Bryce and Piccione, Carmelo and Burch, Neil and Billings, Darse and Rayner, Chris},
  booktitle={Proceedings of the Twenty-First Conference on Uncertainty in Artificial Intelligence},
  pages={550--558},
  year={2005}
}

@article{rakhlin2013optimization,
  title={Optimization, learning, and games with predictable sequences},
  author={Rakhlin, Sasha and Sridharan, Karthik},
  journal={Advances in Neural Information Processing Systems},
  volume={26},
  year={2013}
}

@article{mnih2015human,
  title={Human-level control through deep reinforcement learning},
  author={Mnih, Volodymyr and Kavukcuoglu, Koray and Silver, David and Rusu, Andrei A. and Veness, Joel and Bellemare, Marc G. and Graves, Alex and Riedmiller, Martin and Fidjeland, Andreas K. and Ostrovski, Georg and Petersen, Stig and Beattie, Charles and Sadik, Amir and Antonoglou, Ioannis and King, Helen and Kumaran, Dharshan and Wierstra, Daan and Legg, Shane and Hassabis, Demis},
  journal={Nature},
  volume={518},
  number={7540},
  pages={529--533},
  year={2015},
  url={https://EconPapers.repec.org/RePEc:nat:nature:v:518:y:2015:i:7540:d:10.1038_nature14236},
  publisher={Nature Publishing Group}
}

@article{balduzzi2018re,
  title={Re-evaluating evaluation},
  author={Balduzzi, David and Tuyls, Karl and Perolat, Julien and Graepel, Thore},
  journal={Advances in Neural Information Processing Systems},
  volume={31},
  year={2018}
}

@article{lanctot2019openspiel,
  title={OpenSpiel: A framework for reinforcement learning in games},
  author={Lanctot, Marc and Lockhart, Edward and Lespiau, Jean-Baptiste and Zambaldi, Vinicius and Upadhyay, Satyaki and P{\'e}rolat, Julien and Srinivasan, Sriram and Timbers, Finbarr and Tuyls, Karl and Omidshafiei, Shayegan and Hennes, Daniel and Morrill, Dustin and Muller, Paul and Ewalds, Timo and Faulkner, Ryan and Kram{\'a}r, J{\'a}nos and De Vylder, Bart and Saeta, Brennan and Bradbury, James and Ding, David and Borgeaud, Sebastian and Lai, Matthew and Schrittwieser, Julian and Anthony, Thomas and Hughes, Edward and Danihelka, Ivo and Ryan-Davis, Jonah},
  journal={arXiv preprint arXiv:1908.09453},
  year={2019}
}

@article{li2026agents, title={Agents That Certify Their Own Exploits: Confidence-Scheduled Restricted Responses for Safe Opponent Exploitation}, author={Li, Boning and Huang, Longbo}, journal={arXiv preprint arXiv:2607.28520}, year={2026}}

@inproceedings{zhang2026global,
  title={Global Policy-Space Response Oracles for Two-Player Zero-Sum Games},
  author={Junyu Zhang and Feihong Yang and Jian Wang and Chao Wang and Xudong Zhang},
  booktitle={Forty-third International Conference on Machine Learning},
  year={2026},
  url={https://openreview.net/forum?id=DIytYt7tdI}
}

@inproceedings{wright2019iterated,
  title={Iterated deep reinforcement learning in games: History-aware training for improved stability},
  author={Wright, Mason and Wang, Yongzhao and Wellman, Michael P},
  booktitle={Proceedings of the 2019 ACM Conference on Economics and Computation},
  pages={617--636},
  year={2019}
}

@inproceedings{kiekintveld2008selecting,
  title={Selecting strategies using empirical game models: an experimental analysis of meta-strategies},
  author={Kiekintveld, Christopher and Wellman, Michael P},
  booktitle={Proceedings of the 7th international joint conference on Autonomous agents and multiagent systems-Volume 2},
  pages={1095--1101},
  year={2008}
}

@inproceedings{dziwoki2026perturbing,
  title={Perturbing best responses in zero-sum games},
  author={Dziwoki, Adam and Horcik, Rostislav},
  booktitle={Proceedings of the AAAI Conference on Artificial Intelligence},
  volume={40},
  number={20},
  pages={16863--16870},
  year={2026}
}

@article{hoeffding1963probability,   title={Probability inequalities for sums of bounded random variables},   author={Hoeffding, Wassily},   journal={Journal of the American statistical association},   volume={58},   number={301},   pages={13--30},   year={1963},   publisher={Taylor \& Francis} }

@incollection{efron1992bootstrap,
  title={Bootstrap methods: another look at the jackknife},
  author={Efron, Bradley},
  booktitle={Breakthroughs in statistics: Methodology and distribution},
  pages={569--593},
  year={1992},
  publisher={Springer}
}

@inproceedings{li2024rl,   title={RL-CFR: improving action abstraction for imperfect information extensive-form games with reinforcement learning},   author={Li, Boning and Fang, Zhixuan and Huang, Longbo},   booktitle={Proceedings of the 41st International Conference on Machine Learning},   pages={27752--27770},   year={2024} }

@inproceedings{li2025efficient,   title={Efficient online pruning and abstraction for imperfect information extensive-form games},   author={Li, Boning and Huang, Longbo},   booktitle={The Thirteenth International Conference on Learning Representations},   year={2025} }

@article{li2026effective,   title={Effective, Efficient, and General Information Abstraction for Imperfect-Information Extensive-Form Games},   author={Li, Boning and Huang, Longbo},   journal={arXiv preprint arXiv:2605.10900},   year={2026} }

@inproceedings{li2026abstraction,
  title={Abstraction agent: Llm-guided abstraction for imperfect-information games},
  author={Li, Boning and Huang, Longbo},
  booktitle={Findings of the Association for Computational Linguistics: EMNLP 2026},
  pages={26368--26387},
  year={2026}
}

@article{li2026gpu, title={GPU-CFR: 80x Faster Counterfactual Regret Minimization by Compiling the Game to Static Dataflow and CUDA Graph Replay}, author={Li, Boning and Huang, Longbo}, journal={arXiv preprint arXiv:2609.11923}, year={2026}}

@article{li2026we,
  title={When Are We Near Nash? Certifying Solutions in General-Sum Games},
  author={Li, Boning and Huang, Longbo},
  journal={arXiv preprint arXiv:2610.29300},
  year={2026}
}

@article{li2026last,
  title={Why Last-Iterate Scale-Invariant Regret Matching Converges Linearly?},
  author={Li, Boning and Huang, Longbo},
  journal={arXiv preprint arXiv:2609.38162},
  year={2026}
}

@article{li2026linear,
  title={Linear Last-Iterate Convergence of Single-Call Scale-Invariant Regret Matching},
  author={Li, Boning and Huang, Longbo},
  journal={arXiv preprint arXiv:2611.36410},
  year={2026}
}

@article{li2026alternation,
  title={Why Alternation Speeds Up Counterfactual Regret Minimization?},
  author={Li, Boning and Huang, Longbo},
  journal={arXiv preprint arXiv:2610.21970},
  year={2026}
}

@inproceedings{gilpin2006texas,   title={A Texas Hold'em poker player based on automated abstraction and real-time equilibrium computation},   author={Gilpin, Andrew and Sandholm, Tuomas},   booktitle={Proceedings of the fifth international joint conference on Autonomous agents and multiagent systems},   pages={1453--1454},   year={2006} }

@inproceedings{ganzfried2014potential,   title={Potential-aware imperfect-recall abstraction with earth mover's distance in imperfect-information games},   author={Ganzfried, Sam and Sandholm, Tuomas},   booktitle={Proceedings of the AAAI Conference on Artificial Intelligence},   volume={28},   number={1},   year={2014} }

@article{brown2020combining,   title={Combining deep reinforcement learning and search for imperfect-information games},   author={Brown, Noam and Bakhtin, Anton and Lerer, Adam and Gong, Qucheng},   journal={Advances in neural information processing systems},   volume={33},   pages={17057--17069},   year={2020} }

@article{zinkevich2007regret,   title={Regret minimization in games with incomplete information},   author={Zinkevich, Martin and Johanson, Michael and Bowling, Michael and Piccione, Carmelo},   journal={Advances in neural information processing systems},   volume={20},   year={2007} }

@article{li2026pokerskill,   title={PokerSkill: LLMs Can Play Expert-Level Poker without Training or Solvers},   author={Li, Boning and Wang, Baoxiang and Huang, Longbo},   journal={arXiv preprint arXiv:2605.30094},   year={2026} }

@article{li2026icm, title={ICM Out! Better Tournament Strategy from Computed Continuations, vs. Solvers and LLMs}, author={Li, Boning and Huang, Longbo}, journal={arXiv preprint arXiv:2608.09586}, year={2026}}

@article{li2026safe,
  title={Safe Subgame Resolving in Multiplayer Games},
  author={Li, Boning and Huang, Longbo},
  journal={arXiv preprint arXiv:2611.25981},
  year={2026}
}
\bibliographystyle{dilab_ref}
\makeappendixtoc

\appendix
\section{Proofs for Section~\ref{sec:escape}}
\label{app:escape}

\begin{lemma}[Forcing]
\label{lem:forcing}
Under any interior meta-solver, at every round, for every attack-state bit
$j \in \{2,\dots,k\}$: (i) if bit $j$ is attacked, every exact best
response of player~1 has $x_j = 1$; (ii) if bit $j$ is dirty, every
exact best response of player~2 has $y_j = 1$, so $j$ is attacked from
the next round on; (iii) dirty and attacked are absorbing. Player~1 is tied exactly on the
unattacked attack bits and player~2 exactly on the non-dirty attack
bits; both players are tied simultaneously exactly on the virgin bits
(neither dirty nor attacked). Bit-1 ties occur only at exact marginal
balance.
\end{lemma}

\begin{lemma}[QRE mass lower bound]
\label{lem:qremass}
For a zero-sum matrix game $A$ with $|A_{ij}| \le B$, the anchored QRE
$\QRE_{\tau,\rho}$ assigns, to every pure strategy $s$ with $\rho_s > 0$
(so, for an interior anchor, to every current-population strategy), mass
at least
\begin{equation}
\label{eq:qremass}
\rho_s \, e^{-2B/\tau}.
\end{equation}
\end{lemma}

\begin{proof}
The logit fixed point reads $\mu_i = \rho_i\, e^{(A\nu)_i/\tau} / Z$ with
$Z = \sum_{i'} \rho_{i'}\, e^{(A\nu)_{i'}/\tau}$. Since $(A\nu)_i \in
[-B, B]$, the numerator is at least $\rho_i e^{-B/\tau}$ and
$Z \le e^{B/\tau}$, which gives $\mu_i \ge \rho_i e^{-2B/\tau}$. The column player
is symmetric on $-A^\top$. \qed
\end{proof}

\paragraph{Proof of Lemma~\ref{lem:gapid} (marginal form and gap identity).}

Since $\mu$ and $\nu$ are independent and $u$ is a sum of per-bit terms,
\[
\begin{gathered}
\E\,[m(x_1,y_1)] = \Pr[x_1{=}y_1] - \Pr[x_1{\neq}y_1]
= (2p_1-1)(2q_1-1),\\[2pt]
\E\,[g(x_j,y_j)] = 1 - 2\Pr[x_j{=}0]\Pr[y_j{=}1],
\end{gathered}
\]
which gives the stated form of $u(\mu,\nu)$. For the best-response values,
\[
\max_{x} u(x,\nu)
= \frac1k\Big[\max\{2q_1-1,\, 1-2q_1\} + \sum_{j\ge2}\max\{1,\,1-2q_j\}\Big]
= \frac1k\Big[|2q_1-1| + (k-1)\Big],
\]
using $q_j \ge 0$, and
\[
\min_{y} u(\mu,y)
= \frac1k\Big[-|2p_1-1| + \sum_{j\ge2}\min\{1,\, 2p_j-1\}\Big]
= \frac1k\Big[-|2p_1-1| + \sum_{j\ge2}(2p_j-1)\Big],
\]
using $p_j \le 1$. Subtracting $u(\mu,\nu)$ from the first display and simplifying gives
\begin{align}
\gap_1(\mu,\nu) &= \frac1k\Big[\,|2q_1-1| - (2p_1-1)(2q_1-1)
  + 2\sum_{j\ge2} q_j(1-p_j)\Big], \label{eq:gap1}\\
\gap_2(\mu,\nu) &= \frac1k\Big[\,|2p_1-1| + (2p_1-1)(2q_1-1)
  + 2\sum_{j\ge2} (1-p_j)(1-q_j)\Big], \label{eq:gap2}
\end{align}
where the second line uses
$1 - 2q_j(1-p_j) - (2p_j-1) = 2(1-p_j)(1-q_j)$. When we add the two equations, the
terms $\mp(2p_1-1)(2q_1-1)$ cancel and
$2q_j(1-p_j) + 2(1-p_j)(1-q_j) = 2(1-p_j)$, giving \eqref{eq:ncid}.

The claims of Definition~\ref{def:gk} follow directly. Setting $\NC = 0$ forces
$p_1 = q_1 = \tfrac12$ and $p_j = 1$ for $j \ge 2$, leaving $q_j$
unconstrained. Plugging the equilibrium marginals into $u$ gives
$v^\star = (k-1)/k$. \hfill$\qed$

\begin{lemma}[Best-response structure]
\label{lem:br}
With $\BR_i$ the pure best-response sets of Section~\ref{sec:prelim},
against $\nu$ with marginals $q$ the set $\BR_1(\nu)$ is the product over
bits of per-bit argmax sets: bit~$1$ is $\ind[q_1 > \tfrac12]$ (both
actions optimal iff $q_1 = \tfrac12$); bit $j \ge 2$ is $1$ if $q_j > 0$
and is a tie iff $q_j = 0$. Symmetrically, for $\BR_2(\mu)$: bit~$1$ is
$\ind[p_1 < \tfrac12]$ (tie iff $p_1 = \tfrac12$); bit $j\ge2$ is $1$ if
$p_j < 1$ and is a tie iff $p_j = 1$.
\end{lemma}

The payoff $u(x,\nu) = \frac1k \sum_j \phi_j(x_j; q)$ is separable across bits, so
$\arg\max_x u(x,\nu)$ is the product of the per-bit argmax sets. For bit~1, the difference is $\phi_1(1) - \phi_1(0) = (2q_1-1) -
(1-2q_1) = 2(2q_1 - 1)$. For bit $j \ge 2$, it is $\phi_j(1) - \phi_j(0) = 1 -
(1-2q_j) = 2q_j$. Player~2 is symmetric with payoff $-u$. The bit~1
difference $-2(2p_1-1)$ favors $y_1 = 1$ if and only if $p_1 < \tfrac12$, while the
bit $j \ge 2$ difference $2(1-p_j)$ favors $y_j = 1$ if and only if $p_j < 1$.
\hfill$\qed$

\paragraph{Proof of Lemma~\ref{lem:forcing} (forcing).}

Fix an attack-state bit $j \ge 2$. If bit $j$ is attacked at round $t$,
some $y \in \Pi_2^t$ has $y_j = 1$. Interiority gives $\nu^t_y > 0$,
so $q_j^t \ge \nu^t_y > 0$. By Lemma~\ref{lem:br}, every exact
best response of player~1 has $x_j = 1$ because the per-bit gain $2 q_j^t / k$
is strictly positive. Claim (ii) is symmetric. Dirtiness gives
$p_j^t \le 1 - \mu^t_x < 1$ for the zero-carrying $x$, forcing $y_j = 1$
in every best response of player~2. This forced response either is
appended at the end of round $t$ or already lies in $\Pi_2^t$, so in
both cases bit $j$ is attacked at round $t+1$. Claim (iii) holds because
populations only grow. The separate bit-1 statement is the exact marginal
condition of Lemma~\ref{lem:br} ($q_1 = \tfrac12$, respectively
$p_1 = \tfrac12$), where attack-state forcing does not apply.
\hfill$\qed$

\paragraph{Proof of Theorem~\ref{thm:sufficient} (sufficient condition).}

We index rounds $t = 0, 1, \dots$ from the initial
populations $(\Pi_1^0,\Pi_2^0)$, whereas Algorithm~\ref{alg:ppsro} numbers the
same rounds from $1$. Here ``round $t$'' refers to the state at the
beginning of the round, consisting of populations $(\Pi_1^t, \Pi_2^t)$ and meta-solution $(\mu^t,\nu^t)$
with marginals $(p^t, q^t)$. We compute best responses against
$(\mu^t,\nu^t)$ and append new ones at the end of the round. Recall that
$e_1 := 1^k \in \Pi_1^t$ for all $t$, and write $e_0 := (0,1,\dots,1)$.

\textbf{Achievers.}
An action $x \in \Pi_1^t$ is a \emph{$1$-achiever} at round $t$ if
$u(x, \nu^t) = \max_{x' \in \{0,1\}^k} u(x', \nu^t)$. By
Lemma~\ref{lem:br}, $x$ is a $1$-achiever if and only if (a) $x_1$ is bit-1 optimal
(automatic when $q_1^t = \tfrac12$), and (b) for every $j \ge 2$, either
$x_j = 1$ or $q_j^t = 0$. By interiority, $q_j^t = 0$ holds if and only if bit $j$ is
unattacked. We define a \emph{$2$-achiever} $y \in \Pi_2^t$
symmetrically. It requires that $y_1$ is bit-1 optimal (automatic when $p_1^t = \tfrac12$)
and, for every $j \ge 2$, either $y_j = 1$ or $p_j^t = 1$. By
interiority, $p_j^t = 1$ holds if and only if bit $j$ is not dirty.

\textbf{Step 1: an achiever caps the gap below the threshold.}
Suppose a $1$-achiever exists at round $t$. Then the full and restricted
best-response values against $\nu^t$ coincide, so $\gap_1(\mu^t,\nu^t)$
equals the restricted gap of player~1. By hypothesis, this restricted gap is at most $h/2 < h$.
The same bound holds for $\gap_2$ when a $2$-achiever exists. Hence, at a
\emph{blocked} round ($\max_i \gap_i \ge h$), at least one of the two
achiever sets is empty. Because a non-blocked round triggers termination,
every round before termination is blocked. It therefore suffices to bound the
number of blocked rounds by $4k - 1$.

\textbf{Step 2: $1$-blocked rounds.}
Call round $t$ \emph{$1$-blocked} if no $1$-achiever exists. Since
$e_1 \in \Pi_1^t$ satisfies (b) trivially, this absence forces $q_1^t < \tfrac12$
strictly. The best response $x^t$ is then forced to $x^t_1 = 0$ and
$x^t_j = 1$ on all attacked bits. Its zero set
$\mathcal{Z}_t := \{j \ge 2 : x^t_j = 0\}$ is contained in the unattacked bits.
We also have $x^t \notin \Pi_1^t$. Any element of $\Pi_1^t$ equal to $x^t$
would satisfy (a) ($x_1 = 0$ is optimal at $q_1^t < \tfrac12$) and (b)
($1$ on attacked bits, arbitrary on unattacked), contradicting
$1$-blockedness. Thus $x^t$ is appended.

\textbf{Subcase (a): $\mathcal{Z}_t = \emptyset$, so $x^t = e_0$.} From the next
round on, $\{e_0, e_1\} \subseteq \Pi_1$. One of these two elements satisfies (a)
at every round while both satisfy (b) (all-ones tails), so no future
round is $1$-blocked. This subcase occurs at most once.

\textbf{Subcase (b): $\mathcal{Z}_t \neq \emptyset$.} Unattacked bits split into
\emph{virgin} bits (neither dirty nor attacked) and dirty-but-unattacked
bits. By Lemma~\ref{lem:forcing}(ii), every bit dirty at round $t-1$ is
attacked at round $t$. Consequently, any dirty-but-unattacked bit at round $t$
became dirty exactly at the end of round $t-1$. Such a bit corresponds to a zero placed by
$x^{t-1}$ on a bit that was virgin at round $t-1$. Indeed, zeros can fall only
on unattacked bits, and any bit dirty earlier would already be
dirty. Therefore, at a $1$-blocked round of subcase (b), one of two cases holds:
\begin{itemize}
\item[(V)] The set $\mathcal{Z}_t$ contains a virgin bit, which becomes dirty. Because
dirtiness is absorbing, this case happens at most $k-1$ times over the
whole run.
\item[(R)] The set $\mathcal{Z}_t$ consists entirely of bits that $x^{t-1}$ zeroed while
virgin at round $t-1$. We charge round $t$ to round $t-1$, which is a
round whose player-1 addition consumed at least one virgin bit. Each
such round is charged at most once (by its successor), and there are at
most $k-1$ virgin-consuming rounds in total.
\end{itemize}
Hence the number of $1$-blocked rounds is at most
$(k-1) + (k-1) + 1 = 2k - 1$.

\textbf{Step 3: $2$-blocked rounds.}
Call round $t$ \emph{$2$-blocked} if no $2$-achiever exists. By
Lemma~\ref{lem:forcing}, the best response $y^t$ must set $y^t_j = 1$ on every
dirty bit, and must set $y^t_1$ to the bit-1 optimal action whenever
$p_1^t \neq \tfrac12$. As in Step~2, we have $y^t \notin \Pi_2^t$ because any copy in the
population would be a $2$-achiever, so $y^t$ is appended. This appended action serves as a
$2$-achiever \emph{certificate} for the configuration
$c(t) := (y^t_1, \mathrm{dirty}(t))$. Indeed, consider any future round $s$ with
$\mathrm{dirty}(s) = \mathrm{dirty}(t)$ and a bit-1 requirement compatible
with $y^t_1$ (i.e., $p_1^s = \tfrac12$ or
$\ind[p_1^s < \tfrac12] = y^t_1$). At round $s$, the action $y^t$ is a $2$-achiever because dirty bits
carry $1$s, non-dirty bits satisfy $p_j^s = 1$, and bit~1 matches. Hence
each configuration is $2$-blocked at most once. The dirty sets form
an increasing chain with at most $k$ distinct values ($\emptyset$ plus at
most $k-1$ strict growths). Together with the two bit-1 requirements, this implies that the
number of $2$-blocked rounds is at most $2k$.
\textbf{Step 4: conclusion.}
Every pre-termination round is $1$-blocked or $2$-blocked, so there are
at most $(2k-1) + 2k = 4k - 1$ of them. The algorithm therefore
terminates with $\max_i \gap_i < h$ by round $4k$. \hfill$\qed$

\begin{remark}[Strict gaps suffice]
\label{rem:stricth}
The proof uses the restricted-gap hypothesis only in Step~1, to exclude an
in-population full-game best response at a blocked round. Restricted gaps
strictly below $h$ therefore suffice for the conclusion of
Theorem~\ref{thm:sufficient}; we keep the factor $1/2$ as a convenient margin.
\end{remark}

\begin{corollary}[Explicit parameters for an arbitrary target]
\label{cor:anyh}
Let $h>0$ and run DO on $G_k$ as in Theorem~\ref{thm:sufficient}. Each of the following
meta-solvers is interior with restricted gaps at most $h/2$, so DO reaches
$\max_i\gap_i<h$ within $4k$ rounds under adversarial exact best-response ties.
\begin{enumerate}
\item[(i)] The $\eps$-mixed Nash \eqref{eq:mixednash} with any restricted equilibria and
$0<\eps\le\min\{1,h/4\}$.
\item[(ii)] $\QRE_{\tau_t,\rho^t}$ on exact meta-games with interior anchors and
$\tau_t\log(1/\rho^t_{\min})\le h/2$. For the anchors of Algorithm~\ref{alg:ppsro} with
$\eps\in(0,1]$ it suffices that $\tau_t\le h/(2\log(t/\eps))$ for all $t\ge 2$; in
particular the constant temperature $\tau=h/(2\log(4k/\eps))$ suffices.
\end{enumerate}
For $h=2/k$, (i) reads $\eps\le 1/(2k)$ and (ii) is \eqref{eq:tempcond}.
\end{corollary}

\begin{proof}
(i) Full support holds directly. Let $v$ be the value of the restricted game, with payoffs in
$[-1,1]$. For $x\in\Pi_1^t$, we have $u(x,\nu^t)\le(1-\eps)v+\eps$. Because
$u(\mu^\star_t,\cdot)\ge v$ on $\Pi_2^t$, we also have
$u(\mu^t,\nu^t)\ge(1-\eps)^2v+\eps(1-\eps)v-\eps(1-\eps)-\eps^2=(1-\eps)v-\eps$.
Hence player~1's restricted gap is at most $2\eps\le h/2$, and player~2 is symmetric.
(ii) Full support follows from \eqref{eq:logitfp}. Since $\mu^t$ maximizes
$q\mapsto u(q,\nu^t)-\tau_t\KL(q\,\|\,\rho^t_1)$ over the simplex on $\Pi_1^t$, comparing with
a point mass at $x$ gives
$u(x,\nu^t)-u(\mu^t,\nu^t)\le\tau_t\log(1/\rho^t_{1,x})\le\tau_t\log(1/\rho^t_{\min})$. The
symmetric bound holds for player~2. At round $t$, each population has at most $t$ strategies, so
$\rho^t_{\min}\ge\eps/t$ for $t\ge2$ and $\rho^1_{\min}=1$. The run has at most $4k$ rounds.
\end{proof}

\paragraph{Proof of Theorem~\ref{thm:escape} (anchored QRE).}
By \eqref{eq:logitfp}, the anchored QRE with interior anchors has full
support, so the meta-solver is interior. Here an anchor is interior if it has full
support on the current populations (the initial point mass lies in the
relative interior of the singleton simplex). For the restricted gaps, write
$\rho = \rho^t_1$ for the player-1 anchor and let $x^\star$ be a best
response to $\nu^t$ inside $\Pi_1^t$. Since $\mu^t$ maximizes
$\mu \mapsto \mu^\top A^t \nu^t - \tau_t \KL(\mu\|\rho)$, comparison with
the vertex at $x^\star$ gives
\[
u(x^\star, \nu^t) - u(\mu^t, \nu^t)
\le \tau_t \big(\KL(\delta_{x^\star}\|\rho) - \KL(\mu^t\|\rho)\big)
\le \tau_t \log\tfrac{1}{\rho_{\min}^t}
\stackrel{\eqref{eq:tempcond}}{\le} \tfrac1k .
\]
The same bound holds for player~2, so both restricted gaps are at most
$1/k$ and Theorem~\ref{thm:sufficient} applies. \hfill$\qed$

\begin{lemma}[Quantitative forcing]
\label{lem:forcing-eta}
Let $m^t > 0$ lower-bound the mass that the meta-solver assigns to each population
strategy at round $t$ (for the anchored QRE, Lemma~\ref{lem:qremass} gives
$m^t := \rho_{\min}^t e^{-2B/\tau_t}$ with $B := \max_{x,y} |u(x,y)|$).
Every \emph{pure} $\eta$-approximate best response, with value loss at
most $\eta$ measured against the true game payoff and with
$\eta < 2 m^t / k$, satisfies: (i) for every attack-state bit $j \ge 2$
that is attacked, $x_j = 1$; (ii) for every attack-state bit $j \ge 2$
that is dirty, $y_j = 1$.
\end{lemma}

\begin{proof}
Fix an attack-state bit $j \ge 2$. If bit~$j$ is attacked, some $y^\star \in \Pi_2^t$ has $y^\star_j = 1$, which implies $q_j^t \ge \nu^t_{y^\star} \ge m^t$. By Lemma~\ref{lem:br}, the per-bit gain of setting $x_j = 1$ is $2 q_j^t / k \ge 2 m^t / k > \eta$. A pure response with $x_j = 0$ loses more than the $\eta$ budget against the true payoff and therefore cannot be an $\eta$-approximate best response. Symmetrically, if bit~$j$ is dirty, some $x^\star \in \Pi_1^t$ has $x^\star_j = 0$, which gives $p_j^t \le 1 - \mu^t_{x^\star} \le 1 - m^t$. The per-bit gain of $y_j = 1$ for player~2 is then $2(1-p_j^t)/k \ge 2 m^t / k > \eta$. \qed
\end{proof}

\begin{theorem}[$\eta$-robust escape]
\label{thm:escape-eta}
Run DO on $G_k$ from $\Pi_1^0 = \{1^k\}$, $\Pi_2^0 = \{0^k\}$ with an interior meta-solver whose
restricted gaps are at most $1/k$, and let $m^t > 0$ lower-bound the mass of every population
strategy at round $t$. At every round the oracle returns, for each player, an arbitrary pure
$\eta$-approximate best response, with error measured against the true payoff; the response
is appended if it is new. If
\begin{equation}
\label{eq:etabound}
\eta \;<\; \min\Big\{\frac1k,\ \frac{2m^t}{k}\Big\}
\end{equation}
at each of the first $4k$ rounds, then DO reaches $\max_i\gap_i(\mu^t,\nu^t)<2/k$ within
$4k$ rounds.
\end{theorem}

For the anchored QRE, Lemma~\ref{lem:qremass} gives $m^t=\rho^t_{\min}e^{-2/\tau_t}$
under \eqref{eq:tempcond}. For the $\eps$-mixed Nash, $m^t\ge\eps/(4k)$ over the first $4k$
rounds, so any $\eta<\eps/(2k^2)$ suffices (Corollary~\ref{cor:mixed-escape}).

\begin{proof}
We run the proof of Theorem~\ref{thm:sufficient} with Lemma~\ref{lem:forcing-eta} in place of
Lemma~\ref{lem:forcing}. The oracle now supplies every best response. Suppose for
contradiction that the first $4k$ rounds, $t=0,\dots,4k-1$, are all blocked. Every statement
below concerns these rounds. Call round $t$
\emph{$i$-hard} if $\gap_i(\mu^t,\nu^t)\ge 2/k$. A blocked round is $1$-hard or $2$-hard.

\emph{Step 0 (a hard round appends a new strategy).} Suppose round $t$ is $i$-hard. The loss of
a pure strategy for player~$i$ is the shortfall of its payoff against the opponent's
meta-solution relative to the exact best-response value. The best strategy in $\Pi_i^t$
attains the restricted best-response value, so the smallest loss over $\Pi_i^t$ equals
$\gap_i-\gap_i^{\mathrm{res}}\ge 2/k-1/k=1/k$, where $\gap_i^{\mathrm{res}}$ is the restricted
gap of player~$i$. Every incumbent therefore loses at least
$1/k>\eta$ and fails to be an $\eta$-approximate best response. The strategy the oracle returns
lies outside $\Pi_i^t$ and is appended. The novelty constraint of the double-oracle append rule
therefore follows as a consequence.

\emph{Step 1 (forcing).} By Lemma~\ref{lem:forcing-eta}, since $\eta<2m^t/k$, the returned
$x^t$ has $x^t_j=1$ on every attacked bit, and the returned $y^t$ has $y^t_j=1$ on every dirty
bit. This holds at every round, hard or non-hard, for both new and incumbent responses. Because
$y^t$ is either appended or already present, every bit dirty at round $t$ is attacked at round
$t+1$, and the dirty and attacked sets remain absorbing.

\emph{Step 2 ($1$-hard rounds: at most $2k-1$).} A $1$-hard round appends some $x^t$ whose
zero set $\mathcal{Z}_t$ lies in the unattacked bits. (a)~If $\mathcal{Z}_t=\emptyset$, then
$x^t$ has an all-ones tail and differs from $e_1$, so $x^t=e_0$. From then on
$\{e_0,e_1\}\subseteq\Pi_1$. One of the two is always an exact best response, since an
all-ones tail is optimal and one of the two first bits is optimal. Hence $\gap_1$ equals the
restricted gap, which is at most $1/k$, and no later round is $1$-hard. This subcase occurs at
most once and does not use optimality of $x^t$ at bit~1. (b)~If $\mathcal{Z}_t\neq\emptyset$,
the accounting follows the proof of Theorem~\ref{thm:sufficient}: an unattacked bit is
either virgin or a bit that $x^{t-1}$ zeroed while it was virgin at round $t-1$. Rounds of
type~(V) add a virgin bit to the dirty set and occur at most $k-1$ times across all
rounds, hard or non-hard. Each round of
type~(R) is charged to round $t-1$, a virgin-consuming round that is charged at most once,
so at most $k-1$ rounds have type~(R). The strategy $x^{t-1}$ may have been appended in a
non-hard round, as the accounting uses only the fact that round $t-1$ consumed a virgin bit.
Hence at most $(k-1)+(k-1)+1=2k-1$ rounds are $1$-hard.

\emph{Step 3 ($2$-hard rounds: at most $2k$).} A $2$-hard round appends some $y^t$ with
$y^t_j=1$ on every dirty bit. Record the certificate $c(t):=(y^t_1,\mathrm{dirty}(t))$.
Suppose rounds $t<s$ are both $2$-hard with $c(t)=c(s)$. Player~2's payoff is a sum of per-bit
terms, each with nonnegative loss against the best response. Since $y^s$ is an
$\eta$-approximate best response, the loss of its bit-1 value at round $s$ is at most $\eta$.
At round $s$, the strategy $y^t$ satisfies $y^t_1=y^s_1$ and carries $1$ on every dirty bit,
matching the dirty set from round $t$. On non-dirty bits, $p_j^s=1$ and both actions tie, so
$y^t$ incurs no loss there. Its bit-1 loss equals that of $y^s$. Hence $y^t\in\Pi_2^s$ is an
$\eta$-approximate best response at round $s$, contradicting Step~0 because round $s$ is
$2$-hard. Each certificate therefore occurs at most once. The dirty sets form an increasing
chain with at most $k$ distinct values ($\emptyset$ plus at most $k-1$ strict growths), and
$y^t_1$ takes two values, so at most $2k$ rounds are $2$-hard.

\emph{Step 4 (conclusion).} Each of the $4k$ rounds is $1$-hard or $2$-hard, while Steps~2
and~3 allow at most $(2k-1)+2k=4k-1$ such rounds, a contradiction. Hence DO reaches
$\max_i\gap_i(\mu^t,\nu^t)<2/k$ within $4k$ rounds. \qed
\end{proof}
\begin{remark}[Unrestricted approximate oracles fail at large error]
\label{rem:novelty}
Under \eqref{eq:etabound}, no novelty constraint is needed. The bound $\eta<1/k$ makes every hard
player's response new, and $\eta<2m^t/k$ gives the forcing. From the second round on, a
population has at least two strategies, so $m^t\le\tfrac12$ and the first condition follows
from the second. For an unrestricted oracle, which can return
a strategy already in the population, the conclusion fails whenever
$\eta \ge 2/k$.
At the initial populations, the
meta-solution is the pure profile $(1^k, 0^k)$ with $\gap_1 = 2/k$ and
$\gap_2 = 0$ (Lemma~\ref{lem:gapid}). Every exact best response of
player~1 plays $x_1 = 0$ and attains value $1$, while $1^k$ attains
$1 - 2/k$, a shortfall of exactly $2/k$. Meanwhile, $0^k$ is exact for player~2.
Under the strict termination rule of Theorem~\ref{thm:escape}, a
round at exactly $2/k$ does not stop the run, so each incumbent strategy
is an $\eta$-approximate best response. An adversarial oracle can return
the incumbents forever. Nothing is ever appended, and the populations and
the meta-solution never change, so the run never reaches
$\max_i \gap_i < 2/k$. The probe of Table~\ref{tab:etagridrepeat}
realizes this exact failure at $\eta \in \{1, 10\}$, where $0/3$ seeds
converge on every $k$.
\end{remark}

\paragraph{Proof of Corollary~\ref{cor:mixed-escape} ($\eps$-mixed Nash).}
Every strategy of $\Pi_i^t$ receives mass at least $\eps/|\Pi_i^t| \ge
m^t := \eps/\max_i|\Pi_i^t| > 0$, so the meta-solver is interior
(Definition~\ref{def:interior}) with per-strategy floor $m^t$. It
remains to bound the restricted gaps. Let $v_t$ be the value of $A^t$, and
write $U_i = \unif(\Pi_i^t)$. Since $\mu^\star_t$ is maximin on
$\Pi_1^t \times \Pi_2^t$, we have $u(\mu^\star_t,\nu^t) \ge v_t$. Similarly,
$u(x,\nu^\star_t) \le v_t$ for every $x \in \Pi_1^t$, which yields
\[
u(\mu^t,\nu^t) \;\ge\; (1-\eps)\,v_t + \eps\,u(U_1,\nu^t),
\qquad
u(x,\nu^t) \;\le\; (1-\eps)\,v_t + \eps\,u(x,U_2).
\]
Subtracting these bounds shows that the restricted gap of player~1 is at most
$\eps\,\big[\max_{x} u(x,U_2) - u(U_1,\nu^t)\big] \le 2\eps \le 1/k$
because $|u| \le 1$. A symmetric bound holds for player~2, so
Theorem~\ref{thm:sufficient} gives part~(i). For part~(ii), consider the
first $4k$ rounds $t=0,\dots,4k-1$. Starting from singleton populations,
each round appends at most one strategy per player, so
$|\Pi_i^t| \le t+1 \le 4k$ and every population strategy has mass at least
$\eps/(4k)$. Then $2m^t/k \ge \eps/(2k^2) > \eta$ and $\eta<\eps/(2k^2)<1/k$, so the premise
\eqref{eq:etabound} of Theorem~\ref{thm:escape-eta} holds at each of these
rounds. The charging argument of Theorem~\ref{thm:escape-eta} uses the
forcing lemma only at the current and earlier rounds. Restricted to the
first $4k$ rounds, at most $4k-1$ of them can be blocked. Hence some round
$t \le 4k-1$ is not blocked, and DO reaches $\max_i\gap_i<2/k$ within $4k$ rounds. \hfill$\qed$

\begin{remark}[Precision and the QRE mass floor]
\label{rem:precision}
Under \eqref{eq:tempcond}, the bound $e^{-2/\tau_t} \le (\rho^t_{\min})^{2k}$ holds. Thus the QRE floor $\rho^t_{\min} e^{-2/\tau_t}$ of Lemma~\ref{lem:qremass} and the tolerance \eqref{eq:etabound} of Theorem~\ref{thm:escape-eta} are exponentially small in $k$. Appendix~\ref{app:extra} evaluates the tolerance along the probe schedule, and we assume exact QRE computation. Corollary~\ref{cor:mixed-escape} locates the exponent in the QRE's mass floor. The charging argument needs only a floor and a restricted gap of at most $1/k$. The $\eps$-mixed Nash meets both conditions with inverse-polynomial constants, and it yields a rational meta-solution given rational $\eps$ (such as $1/(4k)$) and a rational LP solution. Probe~P1 of Section~\ref{sec:exp-gk-baselines} runs this rule with $\eps = 10^{-2} \le 1/(4k)$ for every tested $k \le 14$ and escapes in three rounds. The anchored QRE contributes the last-iterate anchor and the Lipschitz stability of Section~\ref{sec:stability} on top of the escape. By contrast, on a $1 \times 2$ example, the $\eps$-mixed Nash still jumps by $\ell_1$-distance $2(1-\eps)$ (Proposition~\ref{prop:mixedjump}).
\end{remark}

\begin{remark}[Where the $2^{k-1}$ went]
\label{rem:where}
The adversarial schedule of Proposition~\ref{prop:lb} relies on \emph{zero-mass blindness}. Specifically, a tie on an attack bit $j$ survives only while no strategy with positive meta-solution mass attacks $j$. By Lemma~\ref{lem:br}, the player-1 tie at bit $j$ is the condition $q_j = 0$, coordinate by coordinate. An interior meta-solver makes each tie structural. Player~1 stays tied on attack bit $j$ exactly while $q_j = 0$ (no positive-mass strategy attacks $j$), and player~2 stays tied exactly while $p_j = 1$ (no positive-mass strategy zeros $j$). Once added, each certificate is permanent. With the restricted-gap bound, certificates live in a budget linear in $k$, allowing at most $4k-1$ blocked rounds. Thus the run takes $O(k)$ rounds independently of how ties are broken.
\end{remark}

\begin{remark}[Exactness assumption]
\label{rem:exact}
Theorem~\ref{thm:escape} assumes exact best responses and exact QRE
computation. Because the forcing lemma treats any positive mass as decisive,
an approximate oracle that ignores payoff advantages of order $q_j/k$
can break this lemma. Theorem~\ref{thm:escape-eta} quantifies the admissible
error, which is exponentially small for the QRE under \eqref{eq:tempcond} and
inverse-polynomial for the $\eps$-mixed Nash
(Corollary~\ref{cor:mixed-escape}, Remark~\ref{rem:precision}). The
scope of Theorem~\ref{thm:escape} is exact tabular DO, while
Appendix~\ref{app:e5} probes the approximate case empirically and finds
negative results. Estimation noise in the meta-game is a different failure
mode and does not reintroduce the worst case. With an exact oracle and
the sample size of Corollary~\ref{cor:noisy-escape}, the $4k$ escape survives with
probability at least $1 - \delta$.
\end{remark}

\begin{remark}[Tightness and the delaying adversary]
\label{rem:delay}
The adversary's main lever is spending virgin bits. Three implemented
delaying oracles, including one that directly minimizes virgin-bit
consumption (the accounting variable of the proof), never exceed $4$
rounds for $k \le 14$. Across this range, a constant fits the observed
rounds better than $\sqrt{k}$ or linear growth (Section~\ref{sec:exp-poison}).
In the tested range, the delaying tie-breaking rules find few ties to poison.
By contrast, the constructive adversaries of Propositions~\ref{prop:classlb}
and~\ref{prop:aqrelb2} use ties that interior solutions leave open on virgin bits
(Table~\ref{tab:constructive}). The
linear rate is not an artifact of the proof. Proposition~\ref{prop:classlb} shows that the
$\eps$-mixed Nash itself can need $\lfloor(k+1)/2\rfloor$ rounds when the restricted Nash
equilibrium and the ties are selected adversarially, so its worst case is $\Theta(k)$. The
three rounds observed for it in Section~\ref{sec:exp} use the equilibrium returned by a linear
program. For the anchored QRE of Algorithm~\ref{alg:ppsro}, Proposition~\ref{prop:aqrelb}
gives a worst case of at least $\lfloor\sqrt{\eps(k-1)/3}\rfloor+1$ rounds under every
temperature schedule satisfying \eqref{eq:tempcond}. At the temperatures
$k\tau_j\le\eps/(j\log(j/\eps))$, Proposition~\ref{prop:aqrelb2}
gives $\lfloor(k+1)/2\rfloor$ rounds.
Over the admissible schedules and tie-breaking, its worst case is therefore $\Theta(k)$. The
temperatures of Section~\ref{sec:exp-poison} do not satisfy this tighter bound, and the bound
of Proposition~\ref{prop:aqrelb} is at most three rounds for $k\le 14$. Consequently, the constant fit
above describes only the tested range.
\end{remark}

\paragraph{Proof of Proposition~\ref{prop:classlb} (linear lower bound for the class).}
\emph{Notation.} For pure strategies, we write $\mathcal{Z}(x):=\{a\ge 2: x_a=0\}$ and
$T(y):=\{a\ge 2: y_a=1\}$. We define $\tilde u(x,y):=k\,u(x,y)-(k-1)
= m(x_1,y_1)-2\,|\mathcal{Z}(x)\cap T(y)|$ and extend it bilinearly to mixtures. Every gap in
$\tilde u$ is $k$ times the corresponding gap in $u$. In this proof, rounds are numbered
$j=1,2,\dots$, with round $1$ as the initial round. Superscripts in parentheses name
strategies, and $0<\eps\le 1/(4k)$ is fixed.

\emph{Construction.} Let $r=\lfloor (k-1)/2\rfloor$ and choose disjoint pairs
$S_1,\dots,S_r$ of attack-state bits. Write $U_i=S_1\cup\dots\cup S_i$ and $U_0=\emptyset$.
For $1\le l\le r$, let $x^{(l)}$ have first bit $0$ and $\mathcal{Z}(x^{(l)})=S_l$. For
$0\le i\le r$, let $y^{(i)}$ have first bit $0$ and $T(y^{(i)})=U_i$, so $y^{(0)}=0^k$. Write
$e=1^k$. The meta-solver is the $\eps$-mixed Nash \eqref{eq:mixednash}. It is interior, and its
restricted gaps are at most $2\eps\le 1/(2k)$ for every selection of the restricted Nash equilibrium by the proof of
Corollary~\ref{cor:mixed-escape}. We proceed by induction on $j\le r$. At round $j$, the populations are
$X_j=\{e,x^{(1)},\dots,x^{(j-1)}\}$ and $Y_j=\{y^{(0)},\dots,y^{(j-1)}\}$, and
$(e,y^{(j-1)})$ is a Nash equilibrium of the restricted game. When this equilibrium
is selected, $x^{(j)}$ and $y^{(j)}$ are new exact best responses and the round is blocked. The
adversary selects this equilibrium and these responses.

\emph{The selected equilibrium.} We have $\tilde u(e,y^{(i)})=-1$ for every $i$, and
$\tilde u(x^{(l)},y^{(i)})=1-4\cdot\ind[l\le i]$ because $S_l\subseteq U_i$ if $l\le i$ and
$S_l\cap U_i=\emptyset$ otherwise. Hence $e$ earns $-1$ against every column of $Y_j$.
Against $y^{(j-1)}$, every row of $X_j$ earns at most $-1$, as the rows $x^{(l)}$ with $l<j$ earn
$-3$. Thus $(e,y^{(j-1)})$ is a Nash equilibrium of the restricted game with value $-1$. For
$j=1$, it is the only profile. The meta-solution is
\[
\mu = (1-\eps)\,e + \eps\,\unif(X_j),
\qquad
\nu = (1-\eps)\,y^{(j-1)} + \eps\,\unif(Y_j).
\]

\emph{Exact best responses.} Every strategy in $Y_j$ has first bit $0$ and positive mass, and
the attacked bits are exactly $U_{j-1}$. By Lemma~\ref{lem:br}, player~1's best responses have
first bit $0$, carry $1$ on $U_{j-1}$, and are free elsewhere. Since
$S_j\cap U_{j-1}=\emptyset$, the strategy $x^{(j)}$ is one of them. It differs from $e$ in the first bit
and from each $x^{(l)}$ with $l<j$ in its zero set. For player~2, $\mu$ puts mass
$1-\eps+\eps/j>\tfrac12$ on first bit $1$, so first bit $0$ is strictly optimal. The dirty
bits are exactly $U_{j-1}$, where an attack is forced, while the remaining attack bits are ties.
Hence $y^{(j)}$, which attacks $U_j\supseteq U_{j-1}$, is an exact best response. It is
new because $U_j$ strictly contains every $U_i$ with $i<j$.

\emph{The round is blocked.} The best-response value of player~1 is
$\max_x\tilde u(x,\nu)=1$. For $j=1$, we have $\tilde u(\mu,\nu)=-1$ and $k\,\gap_1=2$. For $j\ge 2$,
we have $\tilde u(e,\nu)=-1$ and $\tilde u(x^{(l)},\nu)\le -3(1-\eps)+\eps<-1$ for all $l<j$. Since each
$x^{(l)}$ has positive mass, $\tilde u(\mu,\nu)<-1$ and $k\,\gap_1>2$.

Therefore, $\max_i\gap_i\ge 2/k$ at rounds $1,\dots,r$, and DO cannot stop before round
$r+1=\lfloor(k+1)/2\rfloor$. Pairs are needed in this construction. With single bits in place of the $S_l$, the rows
$x^{(l)}$ earn $-1$ against $y^{(j-1)}$ and the round is no longer blocked. \hfill$\qed$

\begin{proposition}[The anchored QRE needs $\Omega(\sqrt{\eps k})$ rounds]
\label{prop:aqrelb}
Let $\eps\in(0,1]$, $k\ge 2$ and $r=\lfloor\sqrt{\eps(k-1)/3}\rfloor$. Run
Algorithm~\ref{alg:ppsro} on $G_k$ from $\Pi_1^0=\{1^k\}$, $\Pi_2^0=\{0^k\}$ with exact
meta-games, exact best responses, threshold $\theta\le 2/k$, and any temperatures satisfying
\eqref{eq:tempcond}. Then some selection of best-response ties gives $\max_i\gap_i\ge 2/k$ at
each of the first $r$ rounds. Hence the worst-case number of rounds the anchored QRE needs to
reach $\max_i\gap_i<2/k$ on $G_k$ is at least $\lfloor\sqrt{\eps(k-1)/3}\rfloor+1$ and at
most $4k$.
\end{proposition}

\begin{proof}
We use $\tilde u$, $\mathcal{Z}$, $T$, $e=1^k$, and the round numbering of the previous proof.
For $r=0$, the lower bound is one round and there is nothing to prove, so let $r\ge 1$.

\emph{Construction.} Let $L=\lceil 3r/(2\eps)\rceil$. Since $r^2\le\eps(k-1)/3$ and
$r\le r^2/\eps$, we have $rL\le 3r^2/(2\eps)+r\le (k-1)/2+(k-1)/3<k-1$. Thus, there exist disjoint
sets $S_1,\dots,S_r$ of $L$ attack-state bits each. Write $U_i=S_1\cup\dots\cup S_i$ and
$U_0=\emptyset$. For $1\le l\le r$, let $x^{(l)}$ have first bit $0$ and
$\mathcal{Z}(x^{(l)})=S_l$. For $0\le i\le r$, let $y^{(i)}$ have first bit $0$ and
$T(y^{(i)})=U_i$. Then $\tilde u(e,y^{(i)})=-1$ and
$\tilde u(x^{(l)},y^{(i)})=1-2L\cdot\ind[l\le i]$. We proceed by induction on $j\le r$. Round
$j$ starts from $X_j=\{e,x^{(1)},\dots,x^{(j-1)}\}$ and $Y_j=\{y^{(0)},\dots,y^{(j-1)}\}$,
the round is blocked, and the adversary selects the new exact best responses $x^{(j)}$ and $y^{(j)}$. At round $1$, the profile is $(1^k,0^k)$ with $\gap_1=2/k$, and the last two
paragraphs below apply with $\mu_e=1$. Let $j\ge 2$ and let $(\mu,\nu)$ be the meta-solution
of round $j$, with anchors $\rho_1,\rho_2$ and temperature $\tau_j$.

\emph{The newest column keeps its anchor mass.} The column $y^{(j-1)}$ is appended at the end
of round $j-1$, so the previous meta-solution gives it mass zero and
$\rho_{2,y^{(j-1)}}=\eps/j$. Since $U_{j-1}\supseteq U_i$, every row $x$ satisfies
$\tilde u(x,y^{(j-1)})\le\tilde u(x,y^{(i)})$ for all $i<j-1$. Hence $y^{(j-1)}$ minimizes
$u(\mu,y)$ over $Y_j$. Its exponential factor in \eqref{eq:logitfp} is the largest among the
columns, yielding $\nu_{y^{(j-1)}}\ge\rho_{2,y^{(j-1)}}=\eps/j$.

\emph{The round is blocked.} For $l<j$, since $L\eps\ge 3r/2\ge 3j/2$, we have
\[
\tilde u(x^{(l)},\nu)=1-2L\sum_{i\ge l}\nu_{y^{(i)}}\le 1-\frac{2L\eps}{j}\le -2,
\]
whereas $\tilde u(e,\nu)=-1$. Thus $\tilde u(\mu,\nu)\le -1$.
Every column has first bit $0$, so $\max_x\tilde u(x,\nu)=1$ and $k\,\gap_1\ge 2$. The
improvement of player~1's best response is at least $2/k\ge\theta$, so the algorithm does not
stop.

\emph{The row $e$ keeps more than half of the mass.} By the previous display,
$u(e,\nu)-u(x,\nu)\ge 1/k$ for every row $x\in X_j\setminus\{e\}$, and \eqref{eq:tempcond} gives
$e^{-1/(k\tau_j)}\le\rho^j_{\min}\le\rho_{1,e}$. By \eqref{eq:logitfp},
\[
\frac{\mu_x}{\mu_e}=\frac{\rho_{1,x}}{\rho_{1,e}}\,e^{-(u(e,\nu)-u(x,\nu))/\tau_j}
\le\frac{\rho_{1,x}}{\rho_{1,e}}\,\rho^j_{\min}\le\rho_{1,x}.
\]
Summing over $x\in X_j\setminus\{e\}$ gives $1-\mu_e\le\mu_e(1-\rho_{1,e})<\mu_e$, so $\mu_e>\tfrac12$.

\emph{Exact best responses.} Every strategy in $Y_j$ has first bit $0$ and positive mass, and
the attacked bits are exactly $U_{j-1}$. By Lemma~\ref{lem:br}, player~1's best responses have
first bit $0$, carry $1$ on $U_{j-1}$, and are free elsewhere. The strategy $x^{(j)}$ is one of them, and
it is new because its first bit differs from that of $e$ and its zero set differs from that of each
$x^{(l)}$ with $l<j$. For player~2, $\mu$ puts mass $\mu_e>\tfrac12$ on first bit $1$, so first
bit $0$ is strictly optimal. The dirty bits are exactly $U_{j-1}$, where an attack is forced,
while the remaining attack bits are ties. Hence $y^{(j)}$ is an exact best response. It is new
because $U_j$ strictly contains every $U_i$ with $i<j$.

Rounds $1,\dots,r$ are therefore blocked. For the upper bound, the $\eps$-mixed anchors are
interior and the algorithm does not stop while $\max_i\gap_i\ge 2/k$.
Theorem~\ref{thm:escape} then guarantees a round with $\max_i\gap_i<2/k$ among the first $4k$.
\end{proof}

The bound holds for every temperature schedule allowed by Theorem~\ref{thm:escape}. The
adversary only breaks best-response ties. For $k\le 14$, we have $r\le 2$, so the bound is at
most three rounds, consistent with the at most $4$ rounds observed in
Section~\ref{sec:exp-poison}.

\begin{proposition}[The anchored QRE needs $\lfloor(k+1)/2\rfloor$ rounds at low temperature]
\label{prop:aqrelb2}
Let $\eps\in(0,1]$, $k\ge 2$ and $r=\lfloor(k-1)/2\rfloor$. Run
Algorithm~\ref{alg:ppsro} on $G_k$ from $\Pi_1^0=\{1^k\}$, $\Pi_2^0=\{0^k\}$ with exact
meta-games, exact best responses, threshold $\theta\le 2/k$, and temperatures with
$k\tau_j\le\eps/(j\log(j/\eps))$ for every $j\ge 2$ (which implies \eqref{eq:tempcond}).
Then some selection of best-response ties gives $\max_i\gap_i\ge 2/k$ at each of the first
$r$ rounds. Hence, for these schedules, the anchored QRE can require at least
$\lfloor(k+1)/2\rfloor$ rounds to reach $\max_i\gap_i<2/k$; with Theorem~\ref{thm:escape},
its worst case over admissible schedules and best-response ties is $\Theta(k)$. For an
arbitrary schedule satisfying \eqref{eq:tempcond}, only the bound of
Proposition~\ref{prop:aqrelb} is known.
\end{proposition}

\begin{proof}
We use $\tilde u$, $\mathcal{Z}$, $T(\cdot)$, $e=1^k$, and the round numbering of the previous
proofs. For $r=0$ (i.e., $k=2$), the claim is that one round is needed and there is nothing
to prove. Let $r\ge1$.
\emph{Construction.} Unlike Proposition~\ref{prop:aqrelb}, which uses size-$L$ blocks, we use the disjoint-pair construction of
Proposition~\ref{prop:classlb}.
Since $2r\le k-1$, there are disjoint two-element sets $S_1,\dots,S_r$ of attack bits. Write
$U_i=S_1\cup\dots\cup S_i$ and $U_0=\emptyset$. For $1\le l\le r$, let $x^{(l)}$ have first bit
$0$ and $\mathcal Z(x^{(l)})=S_l$. For $0\le i\le r$, let $y^{(i)}$ have first bit $0$ and
$T(y^{(i)})=U_i$, so $y^{(0)}=0^k$. Then these strategies satisfy
\[
\tilde u(e,y^{(i)})=-1,\qquad \tilde u(x^{(l)},y^{(i)})=1-4\,\ind[l\le i].
\]
We show by induction on $1\le j\le r$ that round $j$ starts from
$X_j=\{e,x^{(1)},\dots,x^{(j-1)}\}$ and $Y_j=\{y^{(0)},\dots,y^{(j-1)}\}$ with
$\max_i\gap_i\ge 2/k$, and that the adversary selects $x^{(j)}$ and $y^{(j)}$ as new exact best
responses. At round $j\ge2$, let $(\mu,\nu)$ be the
meta-solution and $\bar A$ be the scaled restricted matrix with rows $X_j$ and columns $Y_j$. Define
$p:=\eps/j$, $w_l=\mu_{x^{(l)}}$, $W=\sum_{l=1}^{j-1}w_l=1-\mu_e$,
$W_i=\sum_{l\le i}w_l$, and $N_l=\sum_{i=l}^{j-1}\nu_{y^{(i)}}$, the mass of the columns
that attack $S_l$. Thus $\tilde u(x^{(l)},\nu)=1-4N_l$ and
$\mu^\top \bar A\,\delta_{y^{(i)}}=-1+2W-4W_i$, which equals $-1-2W$ for $i=j-1$.

\emph{One-round lemma.} Let $j\ge2$ and suppose the anchors satisfy
$\rho_{1,e}\ge p$, $\rho_{1,x^{(j-1)}}\ge p$ and $\rho_{2,y^{(j-1)}}\ge p$. If
$\lambda:=k\tau_j$ satisfies $\lambda\log(1/p)\le\min\{\tfrac12,2p\}$, then
$\mu_e>1-\lambda\log(1/p)\ge\tfrac12$ and $\nu_{y^{(j-1)}}>\tfrac12$.

Let $V=\mu^\top \bar A\nu$. Since $\mu$
maximizes $q\mapsto q^\top \bar A\nu-\lambda\KL(q\|\rho_1)$ and $\bar A(e,\cdot)=-1$, we have
\[
V-\lambda\KL(\mu\|\rho_1)>-1-\lambda\log(1/\rho_{1,e}),\qquad\text{so}\qquad V>-1-\lambda\log(1/\rho_{1,e}).
\]
Every non-$e$ row earns $-3$ against $y^{(j-1)}$, so $\mu^\top \bar A\delta_{y^{(j-1)}}=-1-2W$. Since $\nu$ minimizes $q\mapsto \mu^\top \bar A q+\lambda\KL(q\|\rho_2)$, we obtain
\[
V+\lambda\KL(\nu\|\rho_2)<-1-2W+\lambda\log(1/\rho_{2,y^{(j-1)}}).
\]
Hence $2W<\lambda(\log(1/\rho_{1,e})+\log(1/\rho_{2,y^{(j-1)}}))\le2\lambda\log(1/p)$, so
$W<\lambda\log(1/p)\le\tfrac12$ and $\mu_e>\tfrac12$.

Suppose now that $\nu_{y^{(j-1)}}\le\tfrac12$. Because $N_{j-1}=\nu_{y^{(j-1)}}$, the row logit ratio for $x^{(j-1)}$ gives
\[
\frac{w_{j-1}}{\mu_e}=\frac{\rho_{1,x^{(j-1)}}}{\rho_{1,e}}e^{(2-4\nu_{y^{(j-1)}})/\lambda}\ge\frac{\rho_{1,x^{(j-1)}}}{\rho_{1,e}}\ge p,
\]
so $w:=w_{j-1}\ge p\mu_e>p/2$. For $i<j-1$, we have $W-W_i\ge w$, and the column logit ratios give
\[
\frac{1-\nu_{y^{(j-1)}}}{\nu_{y^{(j-1)}}}
=\sum_{i<j-1}\frac{\rho_{2,y^{(i)}}}{\rho_{2,y^{(j-1)}}}e^{-4(W-W_i)/\lambda}
\le\frac{1-\rho_{2,y^{(j-1)}}}{\rho_{2,y^{(j-1)}}}e^{-4w/\lambda}
\le\frac{1-p}{p}e^{-4w/\lambda}.
\]
Since $4w/\lambda>2p/\lambda\ge\log(1/p)$, the right-hand side is at most $1-p<1$. Thus
$\nu_{y^{(j-1)}}>\tfrac12$, a contradiction. This proves the lemma.

At round $j\ge2$, the anchors satisfy $\rho_{1,x^{(j-1)}}=\rho_{2,y^{(j-1)}}=p$ and
$\rho_{1,e}=(1-\eps)\mu^{j-1}_e+p\ge p$. Because $p\le\tfrac12$, the bound
$k\tau_j\le\eps/(j\log(j/\eps))$ implies $\lambda\log(1/p)\le p\le\min\{\tfrac12,2p\}$. In addition, $\lambda\log(1/\rho_{\min})\le\lambda\log(j/\eps)\le p\le\tfrac12$,
so \eqref{eq:tempcond} holds. The lemma therefore gives $\mu_e>\tfrac12$ and $\nu_{y^{(j-1)}}>\tfrac12$.

\emph{Blocked rounds and best responses.} For $l<j$, we have $N_l\ge\nu_{y^{(j-1)}}>\tfrac12$, so
$\tilde u(x^{(l)},\nu)<-1=\tilde u(e,\nu)$ and $\tilde u(\mu,\nu)<-1$. Every
column has first bit $0$, so $\max_x\tilde u(x,\nu)=1$ and $k\,\gap_1>2$. With $\mu_e>\tfrac12$,
first bit $0$ is strictly optimal for player~2, whose best responses therefore attack
$U_{j-1}$ and are free on $S_j$. As in the proof of Proposition~\ref{prop:aqrelb},
$x^{(j)}$ and $y^{(j)}$ are new exact best responses. Round $1$ is the case
$(1^k,0^k)$ of the previous proof, with $\gap_1=2/k$.

Therefore $\max_i\gap_i\ge 2/k$ at rounds $1,\dots,r$, and the algorithm cannot stop
before round $r+1=\lfloor(k+1)/2\rfloor$. For the upper bound, the $\eps$-mixed anchors are
interior and Theorem~\ref{thm:escape} gives a round with $\max_i\gap_i<2/k$ among the first $4k$.
\end{proof}

\paragraph{Proof of Proposition~\ref{prop:alphado} ($\alpha$-double oracle on $G_k$).}

We index the meta-solutions by $t=1,2,\dots$ and use $\tilde u$, $\mathcal{Z}$, and $T$ from the previous proof.

\emph{Round 1.} The meta-solution is the pure profile $(1^k,0^k)$. By Lemma~\ref{lem:gapid},
$u(1^k,0^k)=(k-2)/k$ and $\max_x u(x,0^k)=1$, so $\gap_1=2/k$. Against $1^k$, player~2 has
$y_1=0$ strictly optimal and is tied on every attack state, so $0^k$ is a best response and
$\gap_2=0$. If $\alpha>2/k$, no strategy is appended, and the population and meta-solution
never change. If $\alpha\le 2/k$, only player~1 appends. Every best response to $0^k$ has
$x_1=0$ and every attack bit tied ($q_j=0$), so the appended strategy is some $x=(0,\text{tail})$
with zero set $Z$ of size $s=|Z|\le k-1$. Since $\gap_2=0<\alpha$, player~2 does not append,
and $\max_i\gap_i=2/k$ does not stop the run.

\emph{Round 2.} The restricted game is $2\times 1$ with
$u(1^k,0^k)=(k-2)/k<u(x,0^k)=1$. Its unique Nash equilibrium is therefore $(x,0^k)$, giving
$\gap_1=0$, so player~1 does not append. Against $x$, player~2 has $y_1=1$ strictly optimal,
$y_j=1$ forced on $Z$ (where $p_j=0$), and a tie elsewhere ($p_j=1$). Hence
$\min_y u(x,y)=(k-2-2s)/k$ and $\gap_2=(2+2s)/k\ge 2/k\ge\alpha$, so a best response $y$ with
$y_1=1$ and $T(y)\supseteq Z$ is appended.
\emph{Round 3.} The restricted game on $\{1^k,x\}\times\{0^k,y\}$ equals
$\begin{pmatrix}-1&1\\1&-1-2s\end{pmatrix}$ in the scaled payoff, since
attacks of $T(y)$ outside $Z$ change no entry. It has no pure saddle, so its Nash
equilibrium is unique and fully mixed: $\Pr[1^k]=\Pr[0^k]=(s+1)/(s+2)$, with value $-s/(s+2)$.
The marginals are $p_1=p_j=(s+1)/(s+2)$ for $j\in Z$, $p_j=1$ elsewhere, and
$q_1=1/(s+2)$. Thus $\max_x\tilde u(x,\nu)=|2q_1-1|=s/(s+2)$ and
$\min_y\tilde u(\mu,y)=-|2p_1-1|-2\sum_{j\in Z}(1-p_j)=-3s/(s+2)$. Both gaps times $k$
therefore equal $2s/(s+2)<2$.

The restricted Nash equilibrium is unique in every round, so adversarial Nash selection has no
effect. \hfill$\qed$

\begin{proposition}[$\alpha$-double oracle with clean ties]
\label{prop:alphado-clean}
In the setting of Proposition~\ref{prop:alphado} let $0<\alpha\le 2/k$, let $x$ be the row
appended at round~$1$, $Z=\mathcal Z(x)$, $s=|Z|$, $d_s=2s/(k(s+2))$ and $e_0=(0,1,\dots,1)$.
\begin{enumerate}
\item[(i)] If $s=0$, the third meta-solution is a Nash equilibrium of $G_k$.
\item[(ii)] If $s\ge 1$, $d_s\ge\alpha$ and player~1's response at round~$3$ is $e_0$, then
every Nash equilibrium of the round-$4$ restricted game is a Nash equilibrium of $G_k$.
\end{enumerate}
Consequently, if player~1 breaks every attack-bit tie towards $1$ from round~$3$ on, then for
every $h>0$ and $0<\alpha\le\min\{h,2/k\}$ the run reaches $\max_i\gap_i<h$ within four rounds,
for every exact-Nash selection and all remaining ties; if the rule is also used at round~$1$,
three rounds suffice.
\end{proposition}

\begin{proof}
Part~(i) follows from Proposition~\ref{prop:alphado} with $s=0$. For part~(ii), the proof of
Proposition~\ref{prop:alphado} shows that round~$2$ appends a column $y$ with first bit $1$
and $T(y)\supseteq Z$. The unique round-$3$ equilibrium has $p_1=(s+1)/(s+2)>\tfrac12$,
puts mass $1/(s+2)$ on $x$, and gives both gaps equal to $d_s\ge\alpha$. Both players therefore append.
Player~2's response $y'$ has first bit $0$ and $T(y')\supseteq Z$ because $p_j<1$ for $j\in Z$.
In the column order $(0^k,y,y')$, the rows of the round-$4$ scaled matrix are
\[
e:\ (-1,\,+1,\,-1),\qquad x:\ (+1,\,-1-2s,\,1-2s),\qquad e_0:\ (+1,\,-1,\,+1).
\]
The row mixture $\tfrac12 e+\tfrac12 e_0$ earns $0$ against every column, while the column mixture
$\tfrac12 y+\tfrac12 y'$ gives $0,-2s,0$ to the three rows. Thus the restricted value is $0$.
Let $\mu=(a,b,c)$ on $(e,x,e_0)$ be optimal. Its payoffs against $0^k$ and $y$ satisfy
$-a+b+c\ge 0$ and $a-(1+2s)b-c\ge 0$. Adding them gives $-2sb\ge 0$, so $b=0$ and
$a=c=\tfrac12$. Thus $\mu$ has marginals $(\tfrac12,1,\dots,1)$, giving $\min_y\tilde u(\mu,y)=0$ and
$\gap_2=0$. Let $\nu$ be optimal with first-bit marginal $q_1$. Its payoffs to $e$ and $e_0$
satisfy $2q_1-1\le 0$ and $1-2q_1\le 0$, so $q_1=\tfrac12$, $\max_x\tilde u(x,\nu)=|2q_1-1|=0$, and
$\gap_1=0$.

We now verify the final claim. If the target is not met at round~$3$, then $s\ge1$ and
$d_s\ge h\ge\alpha$. Because every bit outside $T(y)$ is a tie, the tie rule gives the response $e_0$,
and part~(ii) applies. If $d_s<\alpha$, nothing is appended and $\max_i\gap_i=d_s<\alpha\le h$ already
at round~$3$. Under the rule at round~$1$, we have $s=0$ and part~(i) applies.
\end{proof}

\begin{proposition}[$\alpha$-double oracle needs $2k$ rounds below the $2/k$ scale]
\label{prop:alphado-lb}
Let $k\ge 2$ and $0<h\le 2/(3k)$. Run double oracle on $G_k$ as in
Proposition~\ref{prop:alphado}, with any threshold $\alpha>0$ and any exact-Nash meta-solver.
Then some selection of best-response ties gives $\max_i\gap_i\ge 2/(3k)\ge h$ at each of the
rounds $1,\dots,2k-1$, and at every round if $\alpha>2/(3k)$. Hence no threshold reaches the
target $h$ in fewer than $2k$ rounds in the worst case, whereas every interior meta-solver with
restricted gaps at most $h/2$ reaches it within $4k$ rounds (Theorem~\ref{thm:sufficient}).
\end{proposition}

\begin{proof}
Let $b_1,\dots,b_{k-1}$ enumerate the attack bits, and set $U_i=\{b_1,\dots,b_i\}$ with $U_0=\emptyset$.
Let $x^{(l)}$ have first bit $0$ and $\mathcal Z(x^{(l)})=\{b_l\}$. Let $y^{(i)}$ and
$z^{(i)}$ have first bits $1$ and $0$, respectively, with $T(y^{(i)})=T(z^{(i)})=U_i$, so that $z^{(0)}=0^k$. Then
\[
\tilde u(e,y^{(i)})=1,\quad \tilde u(e,z^{(i)})=-1,\quad
\tilde u(x^{(l)},y^{(i)})=-1-2\,\ind[l\le i],\quad
\tilde u(x^{(l)},z^{(i)})=1-2\,\ind[l\le i].
\]
By the best-response rules of Lemma~\ref{lem:br}, player~1 matches the more likely first
bit of $\nu$, must play $1$ on every attack bit with $q_j>0$, and is free where $q_j=0$.
Player~2 mismatches the more likely first bit of $\mu$, must attack every bit with $p_j<1$, and
is free where $p_j=1$.

\emph{Rounds $1$ and $2$.} At round~$1$, the profile is $(e,z^{(0)})$ with $k\gap_1=2$ and
$\gap_2=0$. If $\alpha>2/k$, nothing is ever appended. Otherwise only player~1 appends. All
attack bits are ties, and the adversary selects $x^{(1)}$. At round~$2$, the unique restricted
equilibrium is $(x^{(1)},z^{(0)})$, with $\gap_1=0$ and $k\gap_2=1-(-3)=4$. Player~2's best
responses have first bit $1$, attack $b_1$, and are free elsewhere. The adversary selects
$y^{(1)}$, reaching state $(A_1)$ below.

\emph{State $(A_m)$, $1\le m\le k-1$, at round $2m+1$.} The populations are
$\{e,x^{(1)},\dots,x^{(m)}\}$ and $\{z^{(0)},\dots,z^{(m-1)},y^{(1)},\dots,y^{(m)}\}$. We claim
that every restricted equilibrium has $\mu=\tfrac23 e+\tfrac13 x^{(m)}$, $\nu(y^{(m)})=\tfrac13$,
and $\nu(y^{(i)})=0$ for $i<m$, with both gaps equal to $2/(3k)$. To verify this, note that $\mu$ earns
$-\tfrac13$ against $y^{(m)}$ and every $z^{(i)}$ with $i\le m-1$, and $+\tfrac13$ against $y^{(i)}$
with $i<m$. Meanwhile, the column mixture $\tfrac13 y^{(m)}+\tfrac23 z^{(m-1)}$ gives $-\tfrac13$ to $e$ and
$x^{(m)}$ and $-\tfrac53$ to $x^{(l)}$ for $l<m$, so the restricted value is $-\tfrac13$. If $(a_e,a_1,\dots,a_m)$
is optimal for the row player, its payoffs against $z^{(0)}$ and $y^{(m)}$ satisfy $1-2a_e\ge-\tfrac13$ and
$4a_e-3\ge-\tfrac13$, forcing $a_e=\tfrac23$. Against $z^{(m-1)}$ (when $m\ge 2$), its payoff is
$-\tfrac23+a_m-\sum_{l<m}a_l\ge-\tfrac13$, which together with $\sum_{l\le m}a_l=\tfrac13$ forces $a_l=0$
for $l<m$. If $\nu$ is optimal for the column player with first-bit marginal $q_1$, the payoffs
to $e$ and $x^{(m)}$ satisfy $2q_1-1\le-\tfrac13$ and $1-2q_1-2\nu(y^{(m)})\le-\tfrac13$. Since
$\nu(y^{(m)})\le q_1\le\tfrac13$, both quantities equal $\tfrac13$. Finally, $\max_x\tilde u(x,\nu)=|2q_1-1|=\tfrac13$
and $\min_y\tilde u(\mu,y)=-|2p_1-1|-2(1-p_{b_m})=-\tfrac13-\tfrac23=-1$, giving
$k\gap_1=k\gap_2=\tfrac23$.

If $\alpha>2/(3k)$, nothing is appended at $(A_1)$ or later, and by the claim every subsequent
meta-solution has $\max_i\gap_i=2/(3k)$. Now suppose $\alpha\le 2/(3k)$, so both players append.
Since $q_1=\tfrac13$, $q_j\ge\tfrac13$ on $U_m$, and $q_j=0$ off $U_m$ (no column attacks outside
$U_m$), player~1's best responses have first bit $0$, carry $1$ on $U_m$, and are free
elsewhere. When $m\le k-2$, the adversary selects $x^{(m+1)}$. Since $p_1=\tfrac23$,
$p_{b_m}=\tfrac23$, and $p_j=1$ on the other attack bits, player~2's best responses have first
bit $0$, attack $b_m$, and are free elsewhere. The adversary selects $z^{(m)}$. Both responses are new,
and for $m\le k-2$ the next round enters state $(B_m)$.

\emph{State $(B_m)$, $1\le m\le k-2$, at round $2m+2$.} The populations are
$\{e,x^{(1)},\dots,x^{(m+1)}\}$ and $\{z^{(0)},\dots,z^{(m)},y^{(1)},\dots,y^{(m)}\}$. The row
mixture $\tfrac12 e+\tfrac12 x^{(m+1)}$ earns $0$ against every column, while the column mixture
$\tfrac12 y^{(m)}+\tfrac12 z^{(m)}$ gives $0$ to $e$ and $x^{(m+1)}$ and $-2$ to $x^{(l)}$ for
$l\le m$. Thus the restricted value is $0$. For an optimal row strategy, the payoffs against $z^{(0)}$
and $y^{(m)}$ satisfy $1-2a_e\ge 0$ and $2a_e-1-2\sum_{l\le m}a_l\ge 0$, making
$\mu=\tfrac12 e+\tfrac12 x^{(m+1)}$ the unique optimal row strategy. For an optimal column
strategy, the payoffs $2q_1-1$ to $e$ and $1-2q_1$ to $x^{(m+1)}$ are both at most $0$, so
$q_1=\tfrac12$ and $\gap_1=0$. For the column player, $\min_y\tilde u(\mu,y)=-2(1-p_{b_{m+1}})=-1$, so
$k\gap_2=1$. Because $1/k\ge 2/(3k)\ge\alpha$, only player~2 appends. Its best responses must
attack $b_{m+1}$ and are free elsewhere, including on the first bit. The adversary selects
the new strategy $y^{(m+1)}$, and the next round enters state $(A_{m+1})$.

\emph{Counting.} Rounds $1$ and $2$ satisfy $\max_i\gap_i\ge 2/k$. Each round $2m+1$ for
$1\le m\le k-1$ is in state $(A_m)$ with both gaps equal to $2/(3k)$, and each round $2m+2$ for
$1\le m\le k-2$ is in state $(B_m)$ with $\gap_2=1/k$. Thus $\max_i\gap_i\ge 2/(3k)$ at
rounds $1,\dots,2k-1$.
\end{proof}

\begin{remark}
At $(A_{k-1})$ every attack bit is attacked with positive probability, so player~1's response
is forced to be $e_0$, and as in Proposition~\ref{prop:alphado-clean}(ii) round $2k$ is an exact
equilibrium; the run in the proof therefore stops at round exactly $2k$. We do not know
whether $O(k)$ rounds always suffice for the $\alpha$-double oracle at targets $h\le 2/(3k)$
under adversarial ties, nor the worst case for $2/(3k)<h<2/k$. With $h\le 2/(3k)$ and
$0<\eps\le h/4$, the run of Proposition~\ref{prop:classlb} is also blocked for the target $h$,
so the interior class has worst case between $\lfloor (k+1)/2\rfloor$ and $4k$ at these
targets: neither modification is shown to dominate the other.
\end{remark}

\begin{proposition}[Exponential lower bound; \citealt{zhang2024exponential}]
\label{prop:lb}
For $k \ge 2$, started from $\Pi_1^0 = \{1^k\}$, $\Pi_2^0 = \{0^k\}$,
there is an adversarial selection of restricted Nash equilibria and of
best-response ties under which DO sustains $\max_i \gap_i = 2/k$ for
$2^{k-1}-1$ consecutive rounds on $G_k$.
\end{proposition}
\paragraph{Response-driven lower bounds.}
\label{app:response}
\begin{proof}[Proof of Proposition~\ref{prop:response}]
Let $\nu$ be the opponent's meta-solution and let $m$ be the largest number
in its support, so $m \le M_t$. If $m = n-1$, then $M_t = n-1$ and the claim is
trivial. Otherwise, any number $a \ge m+2$ differs from every number in the support
by at least $2$ and earns exactly $1$. The number $m+1$ earns $1$ against
every $b < m$ and $2$ against $m$, yielding $1 + \nu_m > 1$. Therefore every
best response in the original game is at most $m+1 \le M_t+1$, whether or not
the meta-solver is interior. In the weak variant, every $a > m$ earns $1$, the largest
payoff of the game, so the best-response set is $\{m+1,\dots,n-1\}$ and its
smallest element is $m+1$. The same argument holds for player~2, so
$M_{t+1} \le M_t + 1$. For the gap, the game is zero-sum, so one player has
value at most $0$ at any profile. If the profile is supported on
$\{0,\dots,M\}$ with $M < n-1$, that player earns at least $1$ by playing
$M+1$, a gain of at least $1$.
\end{proof}

We run the four meta-solvers on both games from uniformly random initial
strategies and report the results in Table~\ref{tab:response}. The round
counts are identical across the four meta-solvers on all $100$
combinations of game, $k$, and seed. Averaged over seeds, these counts are
$2.3$, $4.0$, $7.4$, $14.4$, and $28.3$ for $k=3,\dots,7$.

\begin{remark}[Boundary of the mechanism]
\label{rem:posg}
The sufficient condition of Theorem~\ref{thm:sufficient} removes a lower
bound that Meta-solution selection drives. On the bigger-number games, the
slow growth comes from the best response, which no meta-solver controls.
\end{remark}

\section{Proofs for Section~\ref{sec:anchor}}
\label{app:anchor}

\paragraph{Proof of Theorem~\ref{thm:deadlock} (anchoring deadlock).}

For anchors without full support, $\QRE_{\tau,\rho}$ denotes the saddle point of
\eqref{eq:qre} over the profiles supported on $\supp(\rho_1)\times\supp(\rho_2)$, where
both KL terms are finite.
Because $\KL(\mu \| \rho_1^t) = +\infty$ unless
$\supp(\mu) \subseteq \supp(\rho_1^t)$, the saddle point of
\eqref{eq:qre} coincides with the anchored QRE of the sub-meta-game
restricted to $\supp(\rho^t)$. Newly appended strategies receive zero
anchor mass by construction, so
$\supp(\rho^t) = \supp(z^{t-1})$. By induction,
$\supp(z^t) \subseteq \supp(z^0)$ for all $t$, and the exploitability lower
bound follows. Within the trapped support, the anchor still moves. Setting
$\rho^t = z^{t-1}$ implements an implicit entropic (multiplicative)
proximal update by \eqref{eq:logitfp}, so the profile itself need not be
constant. With singleton initial supports, however, the only distribution
on $\supp(z^0)$ is the point mass. Thus $z^t = z^0$ for every $t$, and the
trajectory is frozen. This argument tracks only the supports of the
anchor recursion and never the payoff matrix the solver faces, so it holds
identically for estimated as well as exact meta-games. \hfill$\qed$

\paragraph{Proof of Lemma~\ref{lem:floor} (mass floor).}

By \eqref{eq:logitfp} applied to the matrix $\hat A^t$ (whose entries lie in
$[-B,B]$ by hypothesis), the
meta-solution satisfies
$\mu_x = \rho_{1,x} e^{(\hat A\nu)_x/\tau} / \sum_{x'} \rho_{1,x'}
e^{(\hat A\nu)_{x'}/\tau}
\ge \rho_{1,x}\, e^{((\hat A\nu)_x - \max_{x'}(\hat A\nu)_{x'})/\tau}
\ge (\eps/n_1)\, e^{-2B/\tau}$,
using $\rho_{1,x} \ge \eps/n_1$. The symmetric bound holds for $\nu$. Because the bound depends
only on the anchor floor and the entry range $[-B,B]$, it holds
identically for exact meta-games. \hfill$\qed$

\paragraph{Proof of Proposition~\ref{prop:progress} (progress and termination).}

If player~1's exact best response $x^\star$ is already in $\Pi_1^t$, then
the restricted and full best-response values against $\nu^t$ coincide.
Since $\mu^t$ maximizes $\mu^\top A^t \nu^t - \tau_t \KL(\mu\|\rho_1^t)$,
comparing with the vertex $\delta_{x^\star}$ gives
\[
\begin{aligned}
\gap_1(\mu^t,\nu^t)
&= u(x^\star,\nu^t) - u(\mu^t,\nu^t)
\;\le\; \tau_t\big(\KL(\delta_{x^\star}\|\rho_1^t)
- \KL(\mu^t\|\rho_1^t)\big) \\
&\le\; \tau_t \log \tfrac{1}{\rho^t_{1,x^\star}}
\;\le\; \tau_t \log \tfrac{n_1}{\eps},
\end{aligned}
\]
and symmetrically for player~2. If both best responses are already
present, both gaps obey \eqref{eq:stallgap} and the stated stopping rule
fires. Otherwise, a new strategy is appended. The populations start nonempty, so at most
$|S_1|+|S_2|-2$ rounds append, and the run has at most $|S_1|+|S_2|-1$ rounds including the
stopping round. This count holds for every meta-solver and for estimated meta-games. \hfill$\qed$

\begin{corollary}[Annealing reaches any prescribed precision]
\label{cor:anneal}
Under the hypotheses of Proposition~\ref{prop:progress} (exact
meta-games, $\eps \in (0,1]$), fix a target $\varepsilon' > 0$. If the
no-new rule is run with temperatures bounded by
\[
\tau_t \;\le\; \frac{\varepsilon'}{\log(n_1^t/\eps) + \log(n_2^t/\eps)}
\qquad (n_i^t = |\Pi_i^t|,
\ \log(n_1^t/\eps)+\log(n_2^t/\eps) > 0),
\]
then at the stopping round $\NC(\mu^t,\nu^t) \le \varepsilon'$, after at
most $|S_1| + |S_2|$ rounds. The anchored QRE is therefore not confined
to a fixed-approximation guarantee as a DO meta-solver: a temperature cap
chosen from the requested precision yields that precision at the stopping round.
\end{corollary}

\begin{proof}
By \eqref{eq:stallgap}, the no-new terminal exploitability is at most
$\tau_t(\log(n_1^t/\eps) + \log(n_2^t/\eps)) \le \varepsilon'$, and Proposition~\ref{prop:progress} gives the
stopping-time bound. When the
denominator vanishes ($\eps = 1$ and $n_1^t = n_2^t = 1$), that
bound already yields $\NC = 0$. \qed
\end{proof}

\begin{proposition}[The target rule]
\label{prop:target}
Run Algorithm~\ref{alg:ppsro} with $\eps \in (0,1]$, an exact
best-response oracle, and the \emph{target} rule with threshold
$\theta > 0$: stop at the first round $t$ with
$\max_i \gap_i(\mu^t,\nu^t) < \theta$, the gaps measured in the true
game, and otherwise append every best response not already in its
population.
(i) Whenever the rule stops, $\NC(\mu^t,\nu^t) < 2\theta$, for exact
and for estimated meta-games alike.
(ii) With exact meta-games, at any round at which both exact best
responses already lie in the populations,
$\gap_i(\mu^t,\nu^t) \le \tau_t \log(n_i^t/\eps)$ for each $i$. If the
schedule satisfies $\tau_t \log(n_i^t/\eps) < \theta$ for both players
at every round, then every non-stopping round appends a new strategy,
the rule stops after at most $|S_1|+|S_2|$ rounds, and it stops no later
than the no-new rule run from the same start with the same schedule and
the same best-response selections along the common history.
(iii) With estimated meta-games, under the sampling hypotheses of
Corollary~\ref{cor:endtoend}, let $R=|S_1|+|S_2|$. With probability at least $1-\delta$, at
every reached round among the first $R$ at which both exact best responses lie in the
populations, $\gap_i(\mu^t,\nu^t) \le \tau_t \log(n_i^t/\eps) + 2\kappa_m$ for each $i$. On
the same event, if $\tau_t \log(n_i^t/\eps) + 2\kappa_m < \theta$ for both players at every
reached round, then every non-stopping round appends a new strategy and the rule stops within
$R$ rounds; it stops no later than the no-new rule run with the same estimated meta-games and
the same best-response selections along the common history.
When the schedule condition fails the rule may pass rounds at which both
best responses are present yet a gap is still at least $\theta$. At such
a round nothing is appended and the populations stay fixed, so termination is
not covered by the argument below.
\end{proposition}

\begin{proof}
(i) At a stopping round, $\NC = \gap_1 + \gap_2 < 2\theta$ holds by the
stopping test. We evaluate this test in the true game regardless of the matrix the
meta-solver receives. (ii) The per-player bound is the display in the proof
of Proposition~\ref{prop:progress}. This bound uses only that the best response
lies in $\Pi_i^t$ and the anchor floor $\rho^t_{i,s} \ge \eps/n_i^t$.
Under the schedule condition, a round with both best responses
present satisfies $\max_i \gap_i < \theta$ and is a stopping round. Every
other round appends at least one new strategy, which happens at most
$|S_1|+|S_2|-2$ times. Before stopping, both rules append every new
best response. With the same selections along the common history, the
two trajectories coincide up to the earlier stopping time. The no-new rule stops at the first round with both best
responses present, which is also a stopping round of the target rule.
(iii) Replace the per-player bound by
$\tau_t \log(n_i^t/\eps) + 2\kappa_m$, established in part (ii) of the
proof of Corollary~\ref{cor:endtoend} using only that the best response
lies in $\Pi_i^t$. We construct the probability event as in that proof, using conditional Hoeffding bounds
at confidence $\delta/R$ on the first $R = |S_1|+|S_2|$ rounds of the target-rule run.
On this event, under the schedule condition, every non-stopping round among the first $R$ appends a
strategy. Because at most $R-2$ rounds can append, the run stops within $R$ rounds. With the
same estimated meta-games and selections, the populations, anchors, and computed profiles of the
two rules coincide up to the earlier stopping time, and the comparison in (ii) applies. \qed
\end{proof}
\begin{remark}[Stopping rules]
\label{rem:stoprules}
Algorithm~\ref{alg:ppsro} states the target rule used in the
experiments. Proposition~\ref{prop:progress} and
Corollary~\ref{cor:endtoend} state their guarantees for the
parameter-free no-new rule, which stops as soon as no new strategy is
appended. The two rules differ in two regimes. In the first regime, both gaps are below the target and
a returned best response is new, so the target rule stops while the no-new
rule appends this strategy. In the second regime, both returned best responses are already in the
populations yet one still improves by at least the target, so the target
rule continues while the no-new rule stops. Proposition~\ref{prop:target}
rules out the second regime once the schedule condition holds. On the game $G_k$ under the temperature cap, restricted gaps are at most $1/k$ with exact best responses and the target is at most $2/k$. Whenever $\max_i \gap_i \ge 2/k$, both rules append at least one new strategy. This condition holds every round until the run reaches the $2/k$ target. Under either rule, the run therefore reaches $\max_i\gap_i<2/k$ within the $4k$ rounds of
Corollary~\ref{cor:anchored-escape}. This provides a termination bound for the target rule at
target $2/k$. For a smaller target, the schedule condition of Proposition~\ref{prop:target} suffices.
\end{remark}

\begin{corollary}[The two pathologies coincide on $G_k$]
\label{cor:coincide}
Under the hypotheses of Theorem~\ref{thm:deadlock}, on $G_k$ from $\Pi_1^0 = \{1^k\}$, $\Pi_2^0 = \{0^k\}$ (singleton
supports, so the trajectory is frozen), the
frozen profile has $\gap_1 = 2/k$, $\gap_2 = 0$ for all $t$ (by
\eqref{eq:gap1} and \eqref{eq:gap2} with $p = (1,\dots,1)$,
$q = (0,\dots,0)$), the same persistent gap the adversarial schedule of
Proposition~\ref{prop:lb} in Appendix~\ref{app:escape} sustains for
$2^{k-1}-1$ rounds.
\end{corollary}

\begin{corollary}[The repaired anchor escapes the lower bound too]
\label{cor:anchored-escape}
On $G_k$ from $\Pi_1^0 = \{1^k\}$, $\Pi_2^0 = \{0^k\}$,
Algorithm~\ref{alg:ppsro} with exact meta-games,
$\eps \in (0,1]$, target threshold at most $2/k$, and the temperature
cap
$\tau_t \le \big[k \log(e\, n_1 n_2 / \eps)\big]^{-1}$ checked each round
with $n_i = |\Pi_i^t|$ satisfies the conditions of
Theorem~\ref{thm:escape} (the $\eps$-mixed anchor is interior, and the
run does not stop while $\max_i \gap_i \ge 2/k$), hence reaches
$\max_i \gap_i < 2/k$ within $4k$
rounds under arbitrary adversarial tie-breaking.
\end{corollary}

\paragraph{Proof of Corollary~\ref{cor:anchored-escape}.}

Corollary~\ref{cor:coincide} follows directly from \eqref{eq:gap1} and \eqref{eq:gap2}. For Corollary~\ref{cor:anchored-escape}, we verify the hypotheses of Theorem~\ref{thm:escape}. With $\eps$-mixing, every strategy in the current population carries anchor mass $\rho_{i,s} \ge \eps/\max(n_1,n_2) > 0$, so the anchors are interior (Definition~\ref{def:interior}). Because $\log(1/\rho^t_{\min}) \le \log(\max(n_1,n_2)/\eps) \le \log(e\, n_1 n_2 / \eps)$, the stated temperature bound implies condition \eqref{eq:tempcond}.
\hfill$\qed$

\begin{remark}[Role of $\eps$ as an exploration knob]
\label{rem:epsknob}
Lemma~\ref{lem:floor} proves that the mass floor is monotone in $\eps$, whereas final exploitability is not monotone in the reported sweep. Final exploitability in the small-$\eps$ arm decreases across the three reported values ($1.64 / 1.11 / 0.67$ as $\eps$ rises from $10^{-3}$ to $10^{-1}$). Across the full sweep, however, final exploitability reaches its minimum at an interior value $\eps \approx 0.5$ and worsens toward $\eps = 1$ (Table~\ref{tab:epsgrid}). The parameter $\eps$ thus trades anchoring strength against exploration, attaining an interior minimum in a trade-off that is neither monotone nor a binary switch.
\end{remark}

\section{Proofs for Section~\ref{sec:stability}}
\label{app:stability}

\begin{corollary}[Finite-sample meta-solutions]
\label{cor:finite}
Let every entry of $\hat A$ be the average of $m$ independent simulations
with range $[-B, B]$ and mean $A$, and let both QREs use the same fixed
temperature $\tau > 0$ and the same interior anchors. With probability
at least $1 - \delta$, \eqref{eq:hoeff} holds. The
exploitability of the computed profile degrades additively: for
$\hat z = z^\star(\hat A)$,
$\NC_{A}(\hat z) \le \NC_{A}(z^\star(A)) + 3B \cdot \tfrac{2\kappa_m}{\tau}$.
\end{corollary}

\paragraph{Proof of Theorem~\ref{thm:lipschitz}.}

For interior anchors, the solutions $z^\star(A) = (\mu^\star,\nu^\star)$
and $\hat z = z^\star(\hat A)$ are interior by \eqref{eq:logitfp}, so the
Kullback-Leibler (KL) gradients below are finite. On the relative interior of the domain
$\Omega := \simplex(S_1) \times \simplex(S_2)$, we define the operator
\[
F_A(\mu,\nu) := \big({-}A\nu + \tau \nabla_\mu \KL(\mu\|\rho_1),\;\;
A^\top \mu + \tau \nabla_\nu \KL(\nu\|\rho_2)\big).
\]
Saddle-point optimality of $z^\star(A)$ for \eqref{eq:qre} is equivalent
to the variational inequality
$\langle F_A(z^\star), z - z^\star\rangle \ge 0$ for all $z \in \Omega$.

We next establish strong monotonicity. For interior points $z = (\mu,\nu)$ and $z' = (\mu',\nu')$, we have
\[
\langle F_A(z) - F_A(z'),\, z - z'\rangle
= \underbrace{\delta^\top A \eta - \delta^\top A \eta}_{=\,0}
+ \tau \sum_{i=1,2} \big(\KL(w_i\|w_i') + \KL(w_i'\|w_i)\big),
\]
where $\delta := \mu - \mu'$ and $\eta := \nu - \nu'$. The two cross terms
cancel. For $(w_1, w_2) = (\mu,\nu)$, we obtain
$\langle \nabla\KL(w\|\rho) - \nabla\KL(w'\|\rho),\, w - w'\rangle
= \sum_s (\log w_s - \log w'_s)(w_s - w'_s)
= \KL(w\|w') + \KL(w'\|w)$.
Applying Pinsker's inequality in both directions gives
$\KL(w\|w') + \KL(w'\|w) \ge \|w - w'\|_1^2$, which yields
\[
\langle F_A(z) - F_A(z'),\, z - z'\rangle
\;\ge\; \tau\big(\|\mu-\mu'\|_1^2 + \|\nu-\nu'\|_1^2\big)
\;\ge\; \tfrac{\tau}{2}\, s^2,
\qquad s := \|\mu-\mu'\|_1 + \|\nu-\nu'\|_1 .
\]

\emph{Perturbation.} We apply the two variational inequalities at each
other's solutions,
$\langle F_A(z^\star), \hat z - z^\star\rangle \ge 0$ and
$\langle F_{\hat A}(\hat z), z^\star - \hat z\rangle \ge 0$, and add them to obtain
\[
\langle F_A(\hat z) - F_A(z^\star),\, \hat z - z^\star\rangle
\;\le\; \langle F_A(\hat z) - F_{\hat A}(\hat z),\, \hat z -
z^\star\rangle .
\]
Because $\hat\mu$ and $\hat\nu$ are probability vectors, the right-hand side satisfies
$\langle({-}(A - \hat A)\hat\nu,\, (A-\hat A)^\top \hat\mu),\,
\hat z - z^\star\rangle
\le \|(A-\hat A)\hat\nu\|_\infty \|\hat\mu - \mu^\star\|_1
+ \|(A-\hat A)^\top\hat\mu\|_\infty \|\hat\nu - \nu^\star\|_1
\le \|A - \hat A\|_\infty\, s$.
Combining this bound with strong
monotonicity gives $\tfrac{\tau}{2} s^2 \le \|A - \hat A\|_\infty s$. If
$s > 0$, dividing by $s$ yields
$s \le \tfrac{2}{\tau}\|A - \hat A\|_\infty$ (the case $s = 0$ is
trivial). \hfill$\qed$

\begin{remark}[Discontinuity of the Nash correspondence]
\label{rem:nashjump}
For contrast, consider the $1 \times 2$ meta-game $A = [0, \gamma]$.
Player~2's exact Nash support jumps from column~2 to column~1 as $\gamma$
crosses $0$, so arbitrarily close games can have Nash equilibria at
$\ell_1$-distance $2$. Consequently, the Nash solution correspondence has no continuous
single-valued selection. Consider meta-game noise of scale
$\sigma$. If two Nash selections separated by $\Omega(1)$ occur on
opposite sides of a restricted-game tie, and the noise law crosses that
tie with probability bounded below, a Nash meta-solver resamples an
$\Omega(1)$-different meta-solution with nonvanishing probability. For a
common fixed anchor and $\|\hat A - A\|_\infty \le \sigma$, the anchored
QRE differs from the noiseless QRE by at most $2\sigma/\tau$. The
$1/\tau$ rate of Theorem~\ref{thm:lipschitz} is order-optimal. In this
$1\times 2$ example with symmetric anchors and temperature $\tau$, we have
$\nu_2(\gamma) = 1/(1 + e^{\gamma/\tau})$. The profile slides at
$\ell_1$-speed $2\nu_1\nu_2/\tau \le 1/(2\tau)$, which is attained at
$\gamma = 0$. No Lipschitz bound with an $o(1/\tau)$ rate can hold,
whereas the Nash support here jumps by the full diameter $2$.
\end{remark}

\begin{proof}[Proof of Proposition~\ref{prop:mixedjump}]
For $\gamma > 0$, the unique Nash strategy of player~2 in $A_\gamma$ is
the first column, and in $A_{-\gamma}$ it is the second. Mixing with the
uniform distribution gives $\nu(A_\gamma) = (1-\eps/2,\ \eps/2)$ and
$\nu(A_{-\gamma}) = (\eps/2,\ 1-\eps/2)$, which have an $\ell_1$ distance of
$2(1-\eps)$.
\end{proof}

\begin{remark}[Temperature and the two bounds]
\label{rem:biasvar}
The temperature enters the two statements with opposite signs. The
terminal bias of \eqref{eq:endtoend} grows with $\tau$, while the
per-round sensitivity of Theorem~\ref{thm:lipschitz} degrades as
$2\kappa_m/\tau$. These two sensitivities appear in different bounds, scaling in $\tau$
and in $1/\tau$. We can drive the terminal bound \eqref{eq:endtoend} to
any target $\varepsilon' > 0$ directly. Setting $L = \log(n_1/\eps) + \log(n_2/\eps)$,
the schedule $\tau_t \le \varepsilon'/(2L)$ together with
$m \ge 128 B^2 \varepsilon'^{-2} \log(2R^3/\delta)$ brings both terms of
\eqref{eq:endtoend} to at most $\varepsilon'/2$
(Corollary~\ref{cor:anneal-noise}). Alternatively, balancing $\tau L$ against the payoff-scale sensitivity $B\kappa_m/\tau$ of Corollary~\ref{cor:finite}
suggests the direction-only heuristic $\tau^\star \asymp \sqrt{B\kappa_m/L}$ for $L > 0$, while at
$L = 0$ the bias term vanishes.
In Appendix~\ref{app:extra}, we test the predicted exponent $1/2$. The prediction is
rejected on the synthetic class, while on the two real games the test is
inconclusive.
\end{remark}
\paragraph{Proof of Corollary~\ref{cor:finite}.}

Each entry of $\hat A$ is an average of $m$ independent variables in
$[-B, B]$ with mean $A_{xy}$. Hoeffding's inequality gives
$\Pr[|\hat A_{xy} - A_{xy}| \ge t] \le 2 e^{-m t^2 / (2B^2)}$, and a
union bound over the $n_1 n_2$ entries yields
$\|\hat A - A\|_\infty \le \kappa_m$ with probability $\ge 1 - \delta$.
The $\ell_1$ bound follows from Theorem~\ref{thm:lipschitz}. For the
exploitability transfer, any profiles $z = (\mu,\nu)$ and
$\hat z = (\hat\mu,\hat\nu)$ satisfy
\[
\big|u(\hat\mu,\hat\nu) - u(\mu,\nu)\big|
\le B\big(\|\hat\mu - \mu\|_1 + \|\hat\nu - \nu\|_1\big),
\qquad
\Big|\max_x u(x,\hat\nu) - \max_x u(x,\nu)\Big| \le B \|\hat\nu -
\nu\|_1.
\]
Thus $\gap_1(\hat z) \le \gap_1(z) + B(\|\Delta\mu\|_1 +
2\|\Delta\nu\|_1)$, and the symmetric bound holds for $\gap_2$. Summing gives
$\NC(\hat z) \le \NC(z) + 3Bs$. Taking $z = z^\star$ (so
$\NC(z) = \NC(z^\star)$) and bounding $s \le 2\kappa_m/\tau$ via
Theorem~\ref{thm:lipschitz} yields
$\NC(\hat z) \le \NC(z^\star) + 3B \cdot \tfrac{2\kappa_m}{\tau}$.
\hfill$\qed$

\paragraph{Proof of Corollary~\ref{cor:endtoend}.}

\emph{The probability event.} Let $\mathcal H_{t-1}$ denote everything
known when the round-$t$ populations, anchors, and temperature are set
but before the round-$t$ simulations are drawn. By the corollary's
independence hypothesis, the round-$t$ simulations are fresh conditional
on $\mathcal H_{t-1}$. Applying Corollary~\ref{cor:finite}
conditionally with confidence $\delta/R$ and the fixed round-$t$
sizes gives
$\Pr[\|\hat A^t - A^t\|_\infty \le \kappa_m \mid \mathcal H_{t-1}]
\ge 1 - \delta/R$. The counting argument in the proof of
Proposition~\ref{prop:progress} applies to any meta-solver and caps the run at $R$ rounds. Write
$\mathcal E_t := \{\|\hat A^t - A^t\|_\infty \le \kappa_m\}$, taken to
hold trivially at rounds the run never reaches. Conditioning on
$\mathcal H_{R-1}$, then on $\mathcal H_{R-2}$, and so on gives
$\Pr[\mathcal E_1 \cap \dots \cap \mathcal E_R]
= \E\big[\ind[\mathcal E_1 \cap \dots \cap \mathcal E_{R-1}]\,
\Pr[\mathcal E_R \mid \mathcal H_{R-1}]\big]
\ge (1-\delta/R)\Pr[\mathcal E_1 \cap \dots \cap \mathcal E_{R-1}]
\ge \dots \ge (1-\delta/R)^R \ge 1 - \delta$.
This yields the probability-$(1-\delta)$ event of the corollary, with
$\kappa_m$ evaluated at $\delta/R$ and the round-$t$ sizes. The two
parts below hold on this event.

(i) The appended strategy $x^t$ maximizes $u(\cdot, \nu^t)$, so it is a best response in
the true game to the current meta-solution $\nu^t = \nu^\star(\hat A^t)$.
For the true target $\nu^\star = \nu^\star(A^t)$, applying
$\|\nu^t - \nu^\star\|_1 \le 2\kappa_m/\tau$
(Theorem~\ref{thm:lipschitz}) twice gives
\[
u(x^t, \nu^\star)
\ge u(x^t, \nu^t) - B\|\nu^t - \nu^\star\|_1
\ge \max_x u(x, \nu^t) - B\tfrac{2\kappa_m}{\tau}
\ge \max_x u(x, \nu^\star) - \tfrac{4B\kappa_m}{\tau}.
\]
Thus $x^t$ is a $4B\kappa_m/\tau_t$-approximate best response to the true
target $\nu^\star$. Symmetrically, $y^t$ is a
$4B\kappa_m/\tau_t$-approximate best response to
$\mu^\star = \mu^\star(A^t)$.

(ii) At a stopping round $t$, the no-new rule places an exact best response
against $\nu^t$ in $\Pi_1^t$ (and symmetrically), so
$\max_{x \in S_1} u(x,\nu^t) = \max_{x \in \Pi_1^t} u(x,\nu^t) =
\max_{x \in \Pi_1^t} e_x^{\top}A^t\nu^t$. Thus the full best-response value
against $\nu^t$ under the true matrix $A^t$ is attained within
$\Pi_1^t$. Fix the profile $(\mu^t,\nu^t)$. Since $\mu^t$ is QRE-optimal for
$\hat A^t$, comparing it with the vertex at any restricted maximizer
$x' \in \Pi_1^t$ of $x \mapsto e_x^{\top}\hat A^t \nu^t$ gives
$\max_{x \in \Pi_1^t} e_x^{\top}\hat A^t \nu^t - \mu^{t\top}\hat A^t
\nu^t \le \tau_t \log(n_1/\eps)$, using the anchor floor
$\rho_{1,s}^t \ge \eps/n_1$. The two fixed-profile matrix-change bounds
$|e_x^{\top}(A^t - \hat A^t)\nu^t| \le \kappa_m$ for every $x$ and
$|\mu^{t\top}(A^t - \hat A^t)\nu^t| \le \kappa_m$ (with $\kappa_m$ from
\eqref{eq:hoeff}) then give
\[
\gap_1^{A^t}(\mu^t,\nu^t)
= \max_{x \in S_1} u(x,\nu^t) - \mu^{t\top}A^t\nu^t
= \max_{x \in \Pi_1^t} e_x^{\top}A^t\nu^t - \mu^{t\top}A^t\nu^t
\;\le\; \tau_t \log\tfrac{n_1}{\eps} + 2\kappa_m ,
\]
where the first equality uses the no-new coincidence (the full maximum
is attained within $\Pi_1^t$).
Adding the symmetric player-2 bound gives \eqref{eq:endtoend}.
\hfill$\qed$

\begin{lemma}[Terminal transfer for any meta-solver]
\label{lem:transfer}
Let $(\mu,\nu)$ be supported on populations $\Pi_1,\Pi_2$ that contain an exact full-game best
response to $\nu$ and to $\mu$ respectively, and let $\|\hat A-A\|_\infty\le\kappa$ on
$\Pi_1\times\Pi_2$. Then $\NC_A(\mu,\nu)\le \NC^{\mathrm{res}}_{\hat A}(\mu,\nu)+2\kappa$, where
$\NC^{\mathrm{res}}_{\hat A}$ is the sum of the two restricted gaps under $\hat A$.
\end{lemma}

\begin{proof}
By hypothesis, $\max_{x\in S_1}u(x,\nu)$ is attained in $\Pi_1$ and $\min_{y\in S_2}u(\mu,y)$
is attained in $\Pi_2$. The profile payoff cancels, giving $\NC_A(\mu,\nu)=\max_{x\in\Pi_1}e_x^\top A\nu-\min_{y\in\Pi_2}\mu^\top A e_y$.
Replacing $A$ by $\hat A$ changes each of the two terms by at most
$\kappa$, leaving the sum of the two restricted gaps under $\hat A$.
\hfill$\qed$
\end{proof}

\begin{remark}[The terminal bound is not specific to Lipschitz solvers]
\label{rem:transfer}
Under the assumptions of Corollary~\ref{cor:endtoend}, for the anchored QRE the restricted gaps under $\hat A$ are at most
$\tau_t(\log(n_1/\eps)+\log(n_2/\eps))$, so Lemma~\ref{lem:transfer} gives the bound
\eqref{eq:endtoend} with $2\kappa_m$ in place of $4\kappa_m$. Exact Nash on $\hat A$ gives
$2\kappa_m$, and $\eps$-mixed Nash gives $4\eps B+2\kappa_m$ by the proof of
Corollary~\ref{cor:mixed-escape}. What the Lipschitz property adds is the per-round statement
of Corollary~\ref{cor:endtoend}(i): the meta-solution stays within $\ell_1$-distance
$2\kappa_m/\tau_t$ of the noiseless one, and appended strategies are
$4B\kappa_m/\tau_t$-approximate best responses to the noiseless target. Nash-based solvers
have no such per-round control (Proposition~\ref{prop:mixedjump}).
\end{remark}

\begin{corollary}[Estimation noise does not reintroduce the worst case]
\label{cor:noisy-escape}
Run DO on $G_k$ from $\Pi_1^0 = \{1^k\}$, $\Pi_2^0 = \{0^k\}$ exactly
as in Theorem~\ref{thm:escape}: interior anchors $\rho^t$, temperatures
satisfying \eqref{eq:tempcond}, an exact best-response oracle under
arbitrary adversarial tie-breaking, terminating at the first round at
which $\max_i \gap_i(\mu^t,\nu^t) < 2/k$ strictly. Suppose only that the
restricted game the meta-solver solves at round $t$ is the
\emph{estimate} $\hat A^t$: every entry is the average of $m$ fresh
independent simulations with range $[-B,B]$ and mean the true entry (for
the simulator that draws a state and returns its $\pm1$ reward, $B = 1$). Let $R = 4k$.
If the sample size obeys
\begin{equation}
\label{eq:noisyn}
m \;\ge\; 32\,B^2 k^2\, \log \frac{2 R^3}{\delta},
\end{equation}
then with probability at least $1-\delta$ the run reaches
$\max_i \gap_i(\mu^t,\nu^t) < 2/k$ within at most $R = 4k$ rounds.
\end{corollary}

\begin{proof}
We first define the probability event. Write $\kappa_R := B\sqrt{\tfrac{2}{m}\,
\log \tfrac{2 R^3}{\delta}}$, so the sample-size condition \eqref{eq:noisyn} implies
$2\kappa_R \le \tfrac{1}{2k}$. Each population starts as a singleton and
grows by at most one strategy per round. Consequently, at each of the first $R$
rounds ($t = 0,\dots,R-1$), the population size satisfies $|\Pi_i^t| \le t+1 \le R$ and the round-$t$
estimate has at most $R^2$ entries. Conditional on the round-$t$ history, the draws are fresh, as in the proof
of Corollary~\ref{cor:endtoend}. Applying Hoeffding's inequality \eqref{eq:hoeff} to every entry
and taking a union bound gives
$\Pr[\|\hat A^t - A^t\|_\infty \le \kappa_R] \ge 1 - \delta/R$ at each
of the at most $R$ rounds. Iterated conditioning over the rounds, as in
that proof, bounds the probability of the joint event by
$(1 - \delta/R)^R \ge 1 - \delta$. The rest of the proof holds on the
event $\{\forall\, t < R,\ \|\hat A^t - A^t\|_\infty \le \kappa_R\}$
and requires no further probabilistic bounds.
\textbf{Step 1 under noise.} We say $x \in \Pi_1^t$ is a \emph{$1$-achiever} at
round $t$ if $u(x,\nu^t) = \max_{x' \in \{0,1\}^k} u(x',\nu^t)$. We
define \emph{$2$-achievers} symmetrically as best responses to the
returned profile in the true game, matching the proof of
Theorem~\ref{thm:escape}. Suppose a $1$-achiever $x^\star$ lies in $\Pi_1^t$. By the KL bound of the exact proof, the suboptimality of $\mu^t$ against $x^\star$ in the solved matrix $\hat A^t$ is at most $\tau_t \log(1/\rho^t_{\min})$. Setting $E^t := \hat A^t - A^t$ and decomposing the true payoff around the estimate gives
\begin{equation}
\label{eq:noisygap}
\begin{aligned}
\gap_1(\mu^t,\nu^t)
&= u(x^\star,\nu^t) - \mu^{t\top}A^t\nu^t \\
&= \big(e_{x^\star}^{\top}\hat A^t\nu^t - \mu^{t\top}\hat A^t\nu^t\big)
   + \mu^{t\top}E^t\nu^t - e_{x^\star}^{\top}E^t\nu^t \\
&\le \tau_t \log \tfrac{1}{\rho^t_{\min}}
   + \big|\mu^{t\top}E^t\nu^t\big| + \big|e_{x^\star}^{\top}E^t\nu^t\big| \\
&\le \tau_t \log \tfrac{1}{\rho^t_{\min}} + 2\kappa_R
\;\le\; \tfrac1k + \tfrac{1}{2k} = \tfrac{3}{2k} \;<\; \tfrac2k ,
\end{aligned}
\end{equation}
where the last line uses \eqref{eq:tempcond}, the event bound
$\|E^t\|_\infty \le \kappa_R$, and $\|\mu^t\|_1 = \|e_{x^\star}\|_1 = 1$, with $e_{x^\star}$ the vertex of $\simplex(\Pi_1^t)$ at $x^\star$.
Symmetrically, a $2$-achiever caps $\gap_2 \le 3/(2k) <
2/k$. A round is \emph{blocked} if $\max_i \gap_i \ge 2/k$. Hence at a blocked round, at least
one of the two achiever sets is empty, matching the exact
proof.

\textbf{Steps 2 to 4 (charging) are unchanged.} The remaining argument
bounds the number of $1$-blocked and $2$-blocked rounds using only three properties. First, by \eqref{eq:logitfp}, the meta-solver is interior because the anchored QRE of $\hat A^t$ is
interior for every matrix when the anchors are interior and
$\tau_t > 0$. Second, the best responses
in the true game are exact. Third, dirty and attacked bits obey the forcing structure of Lemma~\ref{lem:forcing}. None of these properties refers to the matrix solved by the meta-solver, and the charging uses the restricted-gap bound only through Step~1. Thus at most $(2k-1) + 2k = 4k - 1 = R - 1$ blocked
rounds can precede termination. On the event above, the run reaches
$\max_i \gap_i(\mu^t,\nu^t) < 2/k$ within at most $R = 4k$ rounds.
\qed
\end{proof}

\begin{corollary}[Annealing reaches any precision under meta-game noise]
\label{cor:anneal-noise}
Run Algorithm~\ref{alg:ppsro} under the hypotheses of
Corollary~\ref{cor:endtoend} ($\eps \in (0,1]$, $m$ fresh simulations
per entry per round, an exact best-response oracle, full-game payoffs in
$[-B,B]$, the no-new rule, hence at most $R = |S_1|+|S_2|$
rounds). Fix a target $\varepsilon' > 0$. If the temperatures satisfy
\begin{equation}
\label{eq:annealnoisytau}
\tau_t \;\le\; \frac{\varepsilon'}{2\big(\log(n_1^t/\eps) +
\log(n_2^t/\eps)\big)}
\qquad (n_i^t = |\Pi_i^t|,\ \text{whenever the denominator is positive})
\end{equation}
and the sample size satisfies
\begin{equation}
\label{eq:annealnoisyn}
m \;\ge\; \frac{128\,B^2}{\varepsilon'^2}\,\log \frac{2 R^3}{\delta},
\end{equation}
then with probability at least $1-\delta$ the stopping round $t$ has
$\NC(\mu^t,\nu^t) \le \varepsilon'$. The perturbation bias and the
estimation term of \eqref{eq:endtoend} are thus at most
$\varepsilon'/2$ each by one schedule and one sample size. For fixed $R$, $B$ and $\delta$ the estimation term vanishes as $m \to \infty$.
\end{corollary}

\begin{proof}
On the probability-$(1-\delta)$ event of Corollary~\ref{cor:endtoend}
(with confidence $\delta/R$ per round), the bound \eqref{eq:endtoend} holds at the
stopping round. This bound gives $\NC(\mu^t,\nu^t) \le \tau_t L_t + 4\kappa_m$ with
$L_t = \log(n_1^t/\eps) + \log(n_2^t/\eps)$. Since $n_1^t n_2^t \le R^2$, we also have
$\kappa_m \le B\sqrt{\tfrac{2}{m}\log\tfrac{2R^3}{\delta}}$. The temperature schedule yields $\tau_t L_t \le \varepsilon'/2$
(when $L_t = 0$, the bias term is already $0$). The sample-size bound gives
$4\kappa_m \le 4B\sqrt{\tfrac{2}{m}\log\tfrac{2R^3}{\delta}}
\le 4B \cdot \tfrac{\varepsilon'}{8B} = \varepsilon'/2$. The conditions of
Corollary~\ref{cor:endtoend} carry over, so the guarantee is conditional on
exact best responses and exact QRE computation. \qed
\end{proof}

\section{Supplemental experiments}
\label{app:supp}

\paragraph{Deadlock three-branch verification.}
\label{app:e1}

The deadlock study of Section~\ref{sec:exp-deadlock} exercises all three
branches of Theorem~\ref{thm:deadlock} on the $60\times 60$ Gaussian
matrix. We set the anchor to the previous round's meta-solution with
$\eps = 0$, $\tau = 0.5$, $40$ rounds, and two initial configurations.
The \emph{singleton} configuration ($10$ seeds) checks the freezing
branch, requiring an identical meta-solution at every round and
constant exploitability. The \emph{two-strategy} configuration ($10$
seeds) checks both the in-support bound and support trapping. For the in-support bound, the exploitability $\NC_t$ must never fall below the
minimum $\NC$ achievable on the initial supports. We compute this minimum exactly using
two linear programs whose variables range over the initial supports
and whose deviation constraints range over all $60$ full-game
strategies. A restricted $2\times2$ Nash solve would give the trivial
bound $0$. For support trapping, the maximum weight on newly added
strategies must remain below $10^{-6}$. We fixed all criteria before the runs. Every seed passes all criteria, including a stricter $10^{-290}$ threshold on the new-strategy weight (Table~\ref{tab:e1branches}).

\begin{table}[!htb]
\centering
\caption{Three-branch verification of Theorem~\ref{thm:deadlock} at
$\eps = 0$ (10 seeds per branch).}
\label{tab:e1branches}

\begin{tabular}{llcc}
\toprule
branch & initial supports & criterion & outcome \\
\midrule
freezing & singleton & meta-solution identical, $\NC$ constant & $10/10$ \\
in-support bound & two strategies & $\NC_t \ge \min$ NC on initial supports & $10/10$ \\
support trapping & two strategies & max new-strategy weight $< 10^{-6}$ & $10/10$ \\
\bottomrule
\end{tabular}
\end{table}

In the two-strategy runs, the in-support $\NC$ bound holds with a margin from $0.04$ to $1.44$ across all rounds and seeds. The trapped meta-solution drifts within the initial supports via the multiplicative-weights motion identified in the proof of Theorem~\ref{thm:deadlock}, yielding a per-seed $\NC$ range from $0.13$ to $1.47$. On every seed, the maximum weight placed on a new strategy stays below $10^{-296}$.

\paragraph{Anchor-value ablation under meta-game noise.}
\label{app:e2}

Section~\ref{sec:exp-deadlock} reports the exact-meta-game half of the anchor-value sweep. For the noisy half, we re-sample every meta-game entry at each round without reuse across rounds. We run $m \in \{50, 200\}$ simulations across $10$ seeds on the $60\times60$ matrix and Kuhn poker, and $5$ seeds on Leduc. Table~\ref{tab:e2noise} reports the mean final exploitability over the $\eps$ grid. At $m = 50$, the interior optimum $\eps = 0.5$ is best on the matrix and Kuhn, with paired differences against $\eps = 1.0$ of $-0.11\pm 0.13$ and $-0.02\pm 0.05$. At $m = 200$, $\eps = 1.0$ is best, holding an advantage of $+0.14\pm 0.15$ on the matrix and staying within $0.003$ on Kuhn. On Leduc, the best $\eps$ varies with $m$ ($0.3$ at $m = 50$ and $0.01$ at $m = 200$), and the ranking changes with $m$. The noisy runs are inconclusive for the interior optimum because none of the matrix or Kuhn intervals excludes zero. The advantage of the anchor concentrates on the exact meta-game ($-0.154 \pm 0.037$).

\begin{table}[!htb]
\centering
\caption{Mean final exploitability under fresh noise, by
$(\text{domain}, m, \eps)$; lower is better. $\dagger$: Leduc runs use
$5$ seeds.}
\label{tab:e2noise}

\begin{tabular}{llcccccc}
\toprule
domain & $m$ & $\eps{=}10^{-3}$ & $10^{-2}$ & $10^{-1}$ & $0.3$ & $0.5$ & $1.0$ \\
\midrule
matrix & $50$ & $0.849$ & $0.878$ & $0.802$ & $0.819$ & $0.749$ & $0.863$ \\
matrix & $200$ & $0.829$ & $0.805$ & $0.801$ & $0.767$ & $0.830$ & $0.688$ \\
Kuhn & $50$ & $0.205$ & $0.188$ & $0.155$ & $0.167$ & $0.125$ & $0.148$ \\
Kuhn & $200$ & $0.122$ & $0.079$ & $0.091$ & $0.076$ & $0.079$ & $0.076$ \\
Leduc$^\dagger$ & $50$ & $2.799$ & $2.721$ & $2.579$ & $2.288$ & $2.677$ & $2.773$ \\
Leduc$^\dagger$ & $200$ & $2.767$ & $2.580$ & $2.786$ & $2.770$ & $2.898$ & $2.633$ \\
\bottomrule
\end{tabular}
\end{table}

\paragraph{Terminal finite-sample bound.}
\label{app:e3}

We evaluate a $30\times 30$ matrix with entries uniform on $[-0.9,0.9]$. Each simulation is a $\{\pm1\}$ Bernoulli draw of the entry (range $B=1$, Appendix~\ref{app:impl}). We set $\tau = 0.05$, $\eps = 0.1$, confidence $\delta = 0.1$, $10$ seeds, and $m$ fresh simulations per entry each round. We run Algorithm~\ref{alg:ppsro} under two stopping rules: the target rule from the main text and the no-new-strategy rule of Proposition~\ref{prop:progress}. Table~\ref{tab:e3endtoend} compares the terminal $\NC$ against the bound \eqref{eq:endtoend}. The joint event of Corollary~\ref{cor:endtoend} (per-round concentration plus its union bound over rounds) holds on all $80$ runs, and no run's terminal $\NC$ violates this bound. This bound is loose by a factor of $6$ to $33$ because the union bound dominates its derivation.

Corollary~\ref{cor:endtoend} applies to the no-new rule. Under the target rule (threshold $\theta = 0.05$), we apply the same bound as an empirical upper envelope, and no run violates it. The applicable guarantee from Proposition~\ref{prop:target}(i) also holds on all $40$ runs (terminal $\NC \le 0.094 < 2\theta$). The termination condition of Proposition~\ref{prop:target}(ii) fails here because $\tau\log(n_i/\eps) \ge 0.149 > \theta$ already holds at $n_i = 2$. Consequently, the uncovered regime occurs in $33$ of the $40$ runs across a total of $60$ rounds where both best responses are present yet a gap exceeds $\theta$. In these rounds, the anchor iteration closes the gap without appending, and every run stops. At every budget, the target rule achieves a terminal $\NC$ that is $44$ to $59\%$ below that of the no-new-strategy rule. Thus, stopping on a target improvement stays inside the envelope and is empirically better than the parameter-free rule of Proposition~\ref{prop:progress}, which serves as the conservative arm.

\begin{table}[!htb]
\centering
\caption{Terminal bound exercise (10 seeds per cell). ``Event'':
the joint event of Corollary~\ref{cor:endtoend} holds; ``violations'':
terminal $\NC$ above its bound.}
\label{tab:e3endtoend}
\begin{tabular}{llcccccc}
\toprule
$m$ & rule & stopped & event & violations & $\overline{\NC}_{\mathrm{term}}$ & bound/$\NC$ & stop round \\
\midrule
$100$ & improvement & $10$ & $10$ & $0$ & $0.079$ & $33.4$ & $24.9$ \\
$100$ & no-new & $10$ & $10$ & $0$ & $0.141$ & $21.4$ & $20.8$ \\
$400$ & improvement & $10$ & $10$ & $0$ & $0.063$ & $25.5$ & $22.5$ \\
$400$ & no-new & $10$ & $10$ & $0$ & $0.134$ & $13.4$ & $19.7$ \\
$1600$ & improvement & $10$ & $10$ & $0$ & $0.066$ & $16.8$ & $21.5$ \\
$1600$ & no-new & $10$ & $10$ & $0$ & $0.125$ & $12.1$ & $19.7$ \\
$6400$ & improvement & $10$ & $10$ & $0$ & $0.057$ & $14.7$ & $21.6$ \\
$6400$ & no-new & $10$ & $10$ & $0$ & $0.140$ & $6.5$ & $18.4$ \\
\bottomrule
\end{tabular}
\end{table}
\paragraph{Lipschitz micro-study.}
\label{app:e4}

\begin{figure}[htp]
\centering
\includegraphics[width=0.85\linewidth]{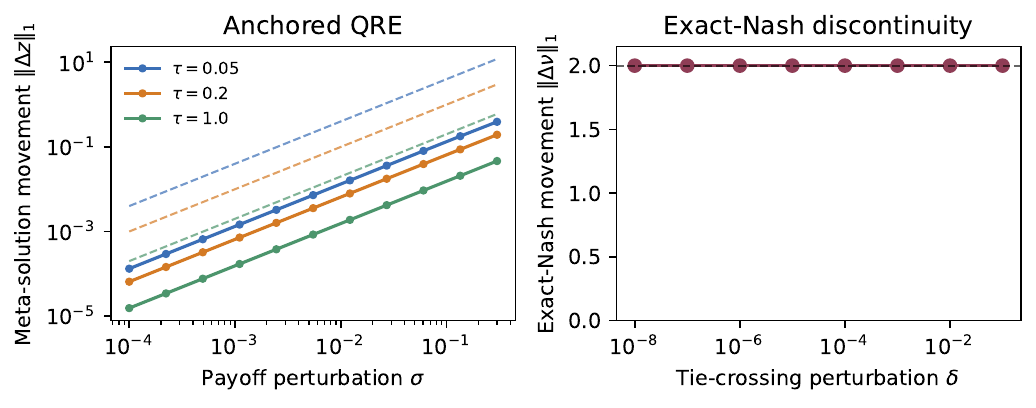}
\caption{(a) Anchored-QRE meta-solution $\ell_1$-movement against payoff
perturbation $\sigma$ for $\tau \in \{0.05, 0.2, 1.0\}$ (solid: measured;
dashed: the bound $2\sigma/\tau$ of \eqref{eq:lip}): the movement grows
linearly in $\sigma$ and shrinks with $1/\tau$, staying below the bound
throughout. (b) The exact-Nash solution correspondence is
discontinuous: crossing a tie by $\delta$ flips the support and the
solution jumps by $\ell_1$-diameter $2$ however small $\delta$ is.}
\label{fig:lipschitz}
\end{figure}

We compare the $\ell_1$-movement of the anchored-QRE meta-solution
against the Lipschitz bound $2\sigma/\tau$ of
Theorem~\ref{thm:lipschitz}. The grid spans three temperatures
$\tau \in \{0.05, 0.2, 1.0\}$, an $11$-point geometric scale of payoff
perturbations $\sigma \in [10^{-4}, 0.3]$, and $10$ noise seeds. All
$330$ configurations satisfy the bound with $0$ violations, and the
tightest configuration uses $\approx 10\%$ of the bound (median $6\%$).
In contrast, the exact-Nash solution correspondence jumps by the full
$\ell_1$-diameter $2$ when a restricted-equilibrium tie is crossed
(Figure~\ref{fig:lipschitz}).

\paragraph{Approximate best-response oracle.}
\label{app:e5}

On Leduc poker, we replace the exact best-response oracle with a deep Q-network \citep{mnih2015human} trained against the current opponent mixture. This network uses a single hidden layer of $128$ units and fixed random seeds. Each oracle call uses a training budget of $3$k, $20$k, $60$k, or $200$k environment steps. We run four meta-solvers (anchored QRE with $\eps = 0.3$, uniform-anchor QRE, RRD, and $\eps$-mixed Nash) for $8$ rounds, using $100$ simulations per meta-game entry and $20$ seeds each. Table~\ref{tab:e5dqn} reports the final $\NC$, evaluated on the full population after the last addition, alongside the mean oracle gap. We define the oracle gap as the shortfall of the trained policy against the exact best response to the same opponent mixture.

\begin{table}[!htb]
\centering
\caption{Deep Q-network oracle on Leduc poker at four training budgets
($20$ seeds per meta-solver). Final $\NC$ is the mean $\pm$ standard
error over seeds. The last two columns are paired differences of the
anchored QRE against RRD and against the uniform-anchor QRE, with the
half-width of the $95\%$ $t$-interval over seeds.}
\label{tab:e5dqn}
\begin{tabular}{rccccccc}
\toprule
steps & oracle gap & \textsc{aqre} & \textsc{qre-u} & \textsc{rrd} & \textsc{ne+u} & \textsc{aqre}$-$\textsc{rrd} & \textsc{aqre}$-$\textsc{qre-u} \\
\midrule
$3$k & $1.92$ & $3.74 \pm 0.13$ & $3.68 \pm 0.11$ & $3.78 \pm 0.10$ & $3.66 \pm 0.14$ & $-0.04 \pm 0.31$ & $+0.06 \pm 0.29$ \\
$20$k & $0.88$ & $2.13 \pm 0.07$ & $2.24 \pm 0.08$ & $2.27 \pm 0.10$ & $2.34 \pm 0.08$ & $-0.14 \pm 0.23$ & $-0.11 \pm 0.19$ \\
$60$k & $0.64$ & $2.34 \pm 0.11$ & $2.15 \pm 0.09$ & $2.31 \pm 0.08$ & $2.19 \pm 0.10$ & $+0.03 \pm 0.33$ & $+0.18 \pm 0.27$ \\
$200$k & $0.45$ & $2.39 \pm 0.07$ & $2.48 \pm 0.08$ & $2.42 \pm 0.07$ & $2.50 \pm 0.07$ & $-0.03 \pm 0.19$ & $-0.09 \pm 0.20$ \\
\bottomrule
\end{tabular}
\end{table}

The oracle gap falls from $1.92$ to $0.45$ as the budget grows. Up to $20$k steps, the final $\NC$ of every meta-solver falls with this gap. At every budget, both paired differences have an interval that contains zero, and the differences between meta-solvers stay below the oracle gap. Under a learned oracle of this accuracy, the experiment does not separate the meta-solvers.

\paragraph{Approximate best responses with error $\eta$ on $G_k$.}
\label{app:eta}\label{sec:exp-eta}
Theorem~\ref{thm:escape-eta} bounds the escape under $\eta$-approximate best responses by the smallest meta-solution mass in \eqref{eq:etabound}. Under an oracle within this bound, the run stays below it as in the exact case. For the QRE, the admissible budget shrinks with $k$ through the $e^{-2/\tau}$ factor of \eqref{eq:qremass} (Table~\ref{tab:etagrid}). A far larger budget collapses the mechanism on small $k$ and stretches the run on larger ones. Under unrestricted selection, the same oracle stalls immediately and freezes at $2/k$ for any $\eta \ge 1$ (Table~\ref{tab:etagridrepeat}). With unrestricted selection at $\eta\ge 2/k$, the oracle can return incumbents forever (Remark~\ref{rem:novelty}). At the probe's capped temperatures, the bound \eqref{eq:etabound} falls below $10^{-21}$ from round two. The first delay of one extra round appears at $\eta = 0.03$ for $k = 10$ and $12$ (Table~\ref{tab:etafine}).

\paragraph{Constructive adversaries.}
\label{app:constructive}
We realize the adversaries of Propositions~\ref{prop:classlb}, \ref{prop:aqrelb2}, and~\ref{prop:alphado-lb} as actual runs on the bit-vector representation of $G_k$. Strategies are bit vectors and the restricted payoff $\tilde u$ is evaluated directly, so $k$ is not limited by $2^k$ enumeration. For Proposition~\ref{prop:classlb}, we run the $\eps$-mixed Nash with the adversarial restricted-Nash selection of its proof. For Proposition~\ref{prop:aqrelb2}, we run the anchored QRE at the threshold schedule $k\tau_j=\eps/(j\log(j/\eps))$, using the anchor recursion of Algorithm~\ref{alg:ppsro} and the same pair construction. For Proposition~\ref{prop:alphado-lb}, tie-breaking selects the lowest-value legal best response at every round. For the first two adversaries, every tested case has blocked rounds equal to the prediction and minimum $k\gap_1$ equal to $2$; Table~\ref{tab:constructive}(c) reports the corresponding diagnostics for the third. With player~1's attack-bit ties broken toward $1$ from round~$3$ onward, the same $\alpha$-DO run reaches an exact equilibrium at round~$4$. The run reaches an exact equilibrium at round~$3$ if this rule is used from round~$1$ as well (Proposition~\ref{prop:alphado-clean}). Table~\ref{tab:constructive} reports the diagnostics.

\begin{table}[!htb]
\centering
\caption{Constructive adversaries of Propositions~\ref{prop:classlb}, \ref{prop:aqrelb2} and~\ref{prop:alphado-lb} realized as actual runs on the bit-vector representation of $G_k$ (deterministic; no seeds). (a) Pair-block adversary of Proposition~\ref{prop:classlb} with $\eps=1/(4k)$: all $r$ rounds blocked, minimum $k\gap_1$ over blocked rounds, restricted-gap slack $2\eps-\max_i\gap_i^{\rm res}$, and maximum best-response loss. (b) Low-temperature anchored-QRE adversary of Proposition~\ref{prop:aqrelb2} at $k\tau_j=\eps/(j\log(j/\eps))$: blocked rounds of $r$, smallest $\nu_{y^{(j-1)}}$, smallest $\mu_e-(1-\eps/j)$, smallest $k\gap_1$, and largest logit residual; $^{\ast}$ the solver did not converge at round $15$, the last round of that row (the first $14$ pass); the column blocked/$r$ reports blocked rounds out of $r$. (c) $\alpha$-DO adversary of Proposition~\ref{prop:alphado-lb} with $\alpha\le2/(3k)$: blocked rounds, minimum $k\max_i\gap_i$ over them, and $\max_i\gap_i$ at round $2k$.}
\label{tab:constructive}
\setlength{\tabcolsep}{2.5pt}
\begin{tabular}{@{}lcccc@{}}
\toprule
\multicolumn{5}{@{}l}{\emph{(a) pair-block adversary, Proposition~\ref{prop:classlb} ($\eps=1/(4k)$)}}\\
$k$ & $r$ & blocked & $\min k\gap_1$ & max BR loss \\
\midrule
4 & 1 & 1 & 2.000 & 0\\
6 & 2 & 2 & 2.000 & 0\\
10 & 4 & 4 & 2.000 & 1.8e-15\\
14 & 6 & 6 & 2.000 & 2.7e-15\\
20 & 9 & 9 & 2.000 & 8.9e-16\\
30 & 14 & 14 & 2.000 & 0\\
40 & 19 & 19 & 2.000 & 3.6e-15\\
\midrule
\multicolumn{5}{@{}l}{\emph{(b) low-temperature anchored-QRE adversary, Proposition~\ref{prop:aqrelb2}}}\\
$\eps$ & $k$ & blocked/$r$ & $\min\nu_{y^{(j-1)}}$ & $\min(\mu_e-(1-\eps/j))$ \\
\midrule
1 & 5 & 2/2 & 0.7510 & 3.01e-1 \\
1 & 11 & 5/5 & 0.5895 & 1.45e-1 \\
1 & 21 & 10/10 & 0.5396 & 7.44e-2 \\
1 & 31 & 15/15 & 0.5250 & 4.98e-2 \\
0.3 & 5 & 2/2 & 0.5303 & 1.13e-1 \\
0.3 & 11 & 5/5 & 0.5089 & 4.51e-2 \\
0.3 & 21 & 10/10 & 0.5036 & 2.25e-2 \\
0.3 & 31 & 15/15 & 0.5022 & 1.50e-2 \\
0.1 & 5 & 2/2 & 0.5060 & 3.76e-2 \\
0.1 & 11 & 5/5 & 0.5019 & 1.50e-2 \\
0.1 & 21 & 10/10 & 0.5008 & 7.50e-3 \\
0.1 & 31 & 14/15$^{\ast}$ & 0.5005 & 5.36e-3 \\
\midrule
\multicolumn{5}{@{}l}{\emph{(b, cont.)} $\min k\gap_1$ and max logit residual for the same rows}\\
$\eps$ & $k$ & $\min k\gap_1$ & max residual & \multicolumn{1}{@{}l}{} \\
\midrule
1 & 5 & 2.199909 & 4.40e-16 & \\
1 & 11 & 2.020392 & 1.10e-14 & \\
1 & 21 & 2.004100 & 1.20e-13 & \\
1 & 31 & 2.001698 & 2.10e-13 & \\
0.3 & 5 & 2.004448 & 2.40e-15 & \\
0.3 & 11 & 2.000530 & 8.50e-14 & \\
0.3 & 21 & 2.000109 & 3.10e-13 & \\
0.3 & 31 & 2.000044 & 1.20e-12 & \\
0.1 & 5 & 2.000297 & 1.50e-14 & \\
0.1 & 11 & 2.000038 & 1.70e-13 & \\
0.1 & 21 & 2.000008 & 1.90e-12 & \\
0.1 & 31 & 2.000004 & 4.00e-12 & \\
\midrule
\multicolumn{5}{@{}l}{\emph{(c) $\alpha$-DO adversary, Proposition~\ref{prop:alphado-lb}}}\\
$k$ & blocked & $\min k\max_i\gap_i$ & $\max_i\gap_i$ at round $2k$ & \\
\midrule
3 & 5 & $2/3$ & $0$ & \\
4 & 7 & $2/3$ & $0$ & \\
5 & 9 & $2/3$ & $0$ & \\
6 & 11 & $2/3$ & $0$ & \\
7 & 13 & $2/3$ & $0$ & \\
8 & 15 & $2/3$ & $0$ & \\
\bottomrule
\end{tabular}
\end{table}

\section{Supporting tables}
\label{app:extra}

This appendix collects the supporting tables referenced from the main text.

\begin{table}[!htb]
\centering
\caption{On $G_k$: groups B to E report rounds to gap ${}<2/k$ (median
$\pm$ half-range over seeds; deterministic groups 3 seeds, stochastic 10); group~A
reports the rounds the adversarial schedule of \citet{zhang2024exponential} pins the gap at exactly
$2/k$, namely $2^{k-1}-1$, a lower bound on its stopping round.}
\label{tab:escape}

\begin{tabular}{llccc}
\toprule
group & meta-solver / tie-breaking & $k{=}8$ & $k{=}11$ & $k{=}14$ \\
\midrule
A & adversarial NE / adversarial & $127$ & $1023$ & $8191$ \\
B & QRE-U / adversarial & $4 \pm 0$ & $4 \pm 0$ & $5 \pm 0$ \\
C & adversarial NE / uniquified & $4 \pm 0$ & $4 \pm 0.5$ & $4 \pm 0.5$ \\
D & QRE-U / random & $3 \pm 1$ & $4 \pm 1$ & $4 \pm 1.5$ \\
E & LP-NE / random & $3.5 \pm 1$ & $4 \pm 1$ & $4 \pm 3$ \\
\bottomrule
\end{tabular}
\end{table}

\textbf{Per-round diagnostics.}
Table~\ref{tab:diag} reports round-by-round diagnostics for the escape runs over the $368$ pre-termination rounds of groups F, G, H, and I. Across the $170$ rounds with a forced bit, the forcing gain of Lemma~\ref{lem:forcing} is positive, with a minimum of $7.2\times10^{-4}$ against a largest QRE fixed-point residual of $1.0\times10^{-8}$. In the first round of every run, no bit is forced. The per-strategy mass stays above $1.5\times10^{-3}$ against a sufficient floor of $1.5\times10^{-72}$. The capped temperature meets \eqref{eq:tempcond} with ratio $1.000$, and the restricted gap stays within $0.592$ of the $1/k$ budget. All $566$ QRE solves converge, and the per-round counts reproduce the runs reported above.

In panel (b), we vary the QRE fixed-point residual tolerance over $\{10^{-6}, 10^{-10}, 10^{-12}\}$ (default $10^{-8}$) and the best-response tie tolerance over $\{10^{-6}, 10^{-9}, 10^{-3}\}$ (default $10^{-9}$). Neither sweep changes any round count or criterion. The tie tolerance $10^{-3}$ is a relaxation. A tie is declared when per-state values differ by at most this tolerance. Because a per-state value is $k$ times the payoff, at $k = 14$ this tolerance equals $7.1\times10^{-5}$ in payoff units, about ten times below the smallest forcing gain of $7.2\times10^{-4}$. Since the rounds and criteria remain unchanged, the escape does not rest on solver accuracy.

\begin{table}[!htb]
\centering
\caption{Per-round numerical diagnostics of the escape runs of
Figure~\ref{fig:poison} (groups F, G, H and I, $k = 4,\dots,14$, $18$ runs per
$k$; pre-termination rounds only, since the terminating round adds no best
response). The runs are seeds $0$ to $4$ of groups F, G and I and seeds $0$ to
$2$ of group H; their round counts equal those of the same runs in the
full $363$-run study. There are $198$ runs and $368$ pre-termination
rounds; all $566$ QRE solves converged. All arithmetic is in double
precision; the QRE solver stops when the
max-norm logit fixed-point residual is below $10^{-8}$, and best-response
ties are resolved at tolerance $10^{-9}$. ``mass floor'' is the sufficient
bound of \eqref{eq:qremass}, ``min gain'' the smallest forcing payoff gap
of Lemma~\ref{lem:forcing}, ``temp.\ ratio'' the largest ratio of the
capped temperature to the condition of \eqref{eq:tempcond}, and
``gap$\cdot k$'' the largest restricted gap over both players divided by
the $1/k$ budget. Panel (b) reruns
group~H at other QRE residual tolerances and best-response tie
tolerances; the rounds at $k = 4,\dots,14$ and every criterion are
unchanged.}
\label{tab:diag}
\setlength{\tabcolsep}{3pt}
\begin{tabular}{@{}rcccccccccc@{}}
\toprule
$k$ & runs & pre-rounds & median & min mass & mass floor & min gain
& max resid. & temp.\ ratio & gap$\cdot k$ & sign check \\
\midrule
4 & 18 & 31 & 3 & $0.499$ & $1.95{\times}10^{-21}$ & $0.250$ & $9.55{\times}10^{-9}$ & $1.000$ & $0.500$ & 31/31 \\
5 & 18 & 34 & 3 & $4.95{\times}10^{-3}$ & $4.88{\times}10^{-26}$ & $2.00{\times}10^{-3}$ & $8.53{\times}10^{-9}$ & $1.000$ & $0.500$ & 34/34 \\
6 & 18 & 34 & 3 & $1.58{\times}10^{-3}$ & $6.27{\times}10^{-33}$ & $1.67{\times}10^{-3}$ & $9.38{\times}10^{-9}$ & $1.000$ & $0.500$ & 34/34 \\
7 & 18 & 32 & 3 & $0.499$ & $3.05{\times}10^{-35}$ & $0.143$ & $9.43{\times}10^{-9}$ & $1.000$ & $0.500$ & 32/32 \\
8 & 18 & 34 & 3 & $1.57{\times}10^{-3}$ & $7.74{\times}10^{-43}$ & $1.25{\times}10^{-3}$ & $9.17{\times}10^{-9}$ & $1.000$ & $0.500$ & 34/34 \\
9 & 18 & 34 & 3 & $4.95{\times}10^{-3}$ & $1.91{\times}10^{-44}$ & $1.11{\times}10^{-3}$ & $9.96{\times}10^{-9}$ & $1.000$ & $0.500$ & 34/34 \\
10 & 18 & 31 & 3 & $0.499$ & $4.77{\times}10^{-49}$ & $0.100$ & $9.17{\times}10^{-9}$ & $1.000$ & $0.500$ & 31/31 \\
11 & 18 & 33 & 3 & $0.499$ & $1.19{\times}10^{-53}$ & $0.091$ & $8.45{\times}10^{-9}$ & $1.000$ & $0.500$ & 33/33 \\
12 & 18 & 32 & 3 & $0.499$ & $2.98{\times}10^{-58}$ & $0.083$ & $9.61{\times}10^{-9}$ & $1.000$ & $0.500$ & 32/32 \\
13 & 18 & 39 & 3 & $5.42{\times}10^{-3}$ & $1.31{\times}10^{-67}$ & $8.33{\times}10^{-4}$ & $9.86{\times}10^{-9}$ & $1.000$ & $0.592$ & 39/39 \\
14 & 18 & 34 & 3 & $5.02{\times}10^{-3}$ & $1.46{\times}10^{-72}$ & $7.17{\times}10^{-4}$ & $9.94{\times}10^{-9}$ & $1.000$ & $0.592$ & 34/34 \\
\bottomrule
\end{tabular}
\vspace{2pt}

\begin{tabular}{@{}lccccc@{}}
\toprule
setting & sign check & min gain & max resid. & gap$\cdot k$ & rounds at $k{=}4,\dots,14$ \\
\midrule
QRE tol $10^{-6}$ & 72/72 & $7.17{\times}10^{-4}$ & $9.71{\times}10^{-7}$ & $0.528$ & 3,3,3,3,3,3,3,3,3,4,4 \\
QRE tol $10^{-10}$ & 72/72 & $7.17{\times}10^{-4}$ & $9.99{\times}10^{-11}$ & $0.528$ & 3,3,3,3,3,3,3,3,3,4,4 \\
QRE tol $10^{-12}$ & 72/72 & $7.17{\times}10^{-4}$ & $9.91{\times}10^{-13}$ & $0.528$ & 3,3,3,3,3,3,3,3,3,4,4 \\
tie tol $10^{-6}$ & 72/72 & $7.17{\times}10^{-4}$ & $9.96{\times}10^{-9}$ & $0.528$ & 3,3,3,3,3,3,3,3,3,4,4 \\
tie tol $10^{-3}$ & 72/72 & $7.17{\times}10^{-4}$ & $9.96{\times}10^{-9}$ & $0.528$ & 3,3,3,3,3,3,3,3,3,4,4 \\
\bottomrule
\end{tabular}
\end{table}
\textbf{Escape probes: mixed-Nash-uniform, $\alpha$-DO, and $\eta$-approximate BRs.}
Table~\ref{tab:gkprobes} reports the rounds to gap ${}<2/k$ for two
probes at three values of $k$. Probe~P1 mixes exact Nash with an
$\eps$-uniform term under adversarial ties. It escapes on every $k$ in $3$
rounds, so QRE regularization is unnecessary for the escape. Its parameter $\eps = 10^{-2}$ satisfies the condition
$\eps \le 1/(4k)$ of Corollary~\ref{cor:mixed-escape} at every tested
$k$, making the probe an instance of that corollary. Probe~P2 runs $\alpha$-double oracle \citep{zhang2024exponential}, which keeps the exact-Nash meta-solver and adds a
best response only when its value improvement is at least
$\alpha$. It escapes for $\alpha \in \{0.01, 0.1\}$ at every $k$, and at
$k = 4$ for $\alpha = 0.5$ where $2/k = \alpha$ exactly. For $\alpha = 0.5$ on every $k \ge 5$, where $\alpha >
2/k$, Probe~P2 stalls immediately. Proposition~\ref{prop:alphado} implies the behavior at $k=4$ and $k\ge 5$. Table~\ref{tab:gkprobes} reports $k=6,10,14$.

Table~\ref{tab:etagrid} gives the $\eta$-approximate oracle sweep
behind Appendix~\ref{app:eta}. It reports the rounds until gap ${}<2/k$ with
adversarial tie-breaking toward the worst legal action, alongside the peak
gap$_2$ in parentheses. The oracle is novelty-constrained. Among
the $\eta$-approximate best responses outside the population (per-state value
loss at most $\eta/k$), it selects and appends the lowest-value legal action.
Theorem~\ref{thm:escape-eta} does not need this constraint
(Remark~\ref{rem:novelty}). If every candidate is already in the population, the oracle returns the
lowest-value candidate, so nothing is appended. The admissible budget shrinks with $k$. On the finer grid of
Table~\ref{tab:etafine}, the first delay, one extra round, appears at
$\eta = 0.03$ for $k = 10$ and $12$. On $k \le 5$, a budget far above the bound
($\eta = 10$) collapses player~2's revealing best responses
(gap$_2$ near $0$), while stretching the run to $10$ to $18$ rounds on
larger $k$.

Table~\ref{tab:etagridrepeat} keeps the same append-if-new population update
but makes the oracle unrestricted. The oracle may return a strategy already in the
population, and does so whenever an incumbent lies within the total-loss
budget $\eta$. Under this selection, any $\eta \ge 1$ freezes the run at the
initial gap $2/k$ on every $k$ (marked ``stall'', meaning none of the 3 seeds
converged within $200$ rounds). The comparison therefore isolates the oracle's
admissibility from the population update. With unrestricted selection at
$\eta \ge 2/k$, the oracle can return incumbents forever
(Remark~\ref{rem:novelty}). At $k=10$ and $\eta=0$, the two tables give 3 and
4 rounds because restricting the choice among tied exact best responses
changes the trajectory. To put the error scale in context, consider the sufficient budget of
\eqref{eq:etabound} along the probe's schedule ($\eps = 10^{-2}$,
$\tau_t = \min\{2/(t+1), [k\log(1/\rho^t_{\min})]^{-1}\}$). This budget equals
$2e^{-2}/k \approx 0.019$ to $0.068$ in the first round, where the anchor is
the singleton point mass. From the second round on,
$\rho^t_{\min} = \eps/|\Pi_i^t|$ caps $\tau_t$ at about $0.02$ to $0.05$, and the budget drops below $10^{-21}$. The
observed delays at $\eta = 0.03$ therefore sit far above the
theorem's guarantee.

\begin{table}[!htb]
\centering
\caption{$\eta$-approximate best responses on $G_k$ under the anchored
QRE with adversarial tie-breaking toward the worst legal action and a
novelty-constrained oracle that returns a response outside the population.
Entries: median rounds until gap ${}<2/k$, and the peak gap$_2$ in parentheses.
$\eta$ above the bound \eqref{eq:etabound} delays the escape; a budget far
above it collapses player~2's revealing best responses on small $k$.}
\label{tab:etagrid}

\begin{tabular}{lcccccc}
\toprule
$k$ & $\eta{=}0$ & $10^{-3}$ & $10^{-2}$ & $10^{-1}$ & $1$ & $10$ \\
\midrule
4 & 3 (0.62) & 3 (0.62) & 3 (0.62) & 3 (0.62) & 3 (0.62) & 2 (0.01) \\
5 & 3 (0.70) & 3 (0.70) & 3 (0.70) & 3 (0.70) & 3 (0.70) & 2 (0.01) \\
6 & 3 (0.75) & 3 (0.75) & 3 (0.75) & 3 (0.75) & 3 (0.75) & 18 (1.12) \\
7 & 3 (0.79) & 3 (0.79) & 3 (0.79) & 3 (0.79) & 3 (0.79) & 10 (1.17) \\
8 & 3 (0.81) & 3 (0.81) & 3 (0.81) & 3 (0.81) & 3 (0.81) & 18 (1.20) \\
9 & 3 (0.83) & 3 (0.83) & 3 (0.83) & 3 (0.83) & 3 (0.83) & 11 (1.23) \\
10 & 3 (0.85) & 3 (0.85) & 3 (0.85) & 4 (0.85) & 4 (0.85) & 18 (1.26) \\
\bottomrule
\end{tabular}
\end{table}

We extend the sweep in Table~\ref{tab:etafine} to $k = 12,14$, where the sufficient budget is smaller than $10^{-58}$. All $216$ runs still escape within four rounds. The forcing sign check of Lemma~\ref{lem:forcing} fails only at $(\eta,k) = (1,10)$ and $(1,12)$, yet those runs escape as well. Thus, the condition of the theorem is only sufficient, and the experiment does not rely on it.

\begin{table}[!htb]
\centering
\caption{The $\eta$-approximate best-response sweep of
Theorem~\ref{thm:escape-eta} extended to $k = 12,14$ and to a
$12$-point budget grid up to $\eta = 1$ ($3$ seeds per cell, $216$ runs;
every run converges and escapes). Entries: median rounds to gap
${}< 2/k$; $^\dagger$ marks a cell where the sign check of
Lemma~\ref{lem:forcing} fails. The sufficient budget
\eqref{eq:etabound} of the theorem is no larger than the row ``bound''
(the largest over the twelve budgets; within a column the bound
varies by at most three orders of magnitude), yet the escape
survives budgets up to $5\times10^{72}$ times larger at $k = 14$, i.e.\ the
condition is sufficient, not necessary. ``min gain'' is the smallest
forcing payoff gap over the column.}
\label{tab:etafine}
\setlength{\tabcolsep}{4pt}
\begin{tabular}{@{}lcccccc@{}}
\toprule
$\eta$ & $k{=}4$ & $k{=}6$ & $k{=}8$ & $k{=}10$ & $k{=}12$ & $k{=}14$ \\
\midrule
$0$ & 3 & 3 & 3 & 3 & 3 & 4 \\
$10^{-8}$ & 3 & 3 & 3 & 3 & 3 & 4 \\
$10^{-7}$ & 3 & 3 & 3 & 3 & 3 & 4 \\
$10^{-6}$ & 3 & 3 & 3 & 3 & 3 & 4 \\
$10^{-5}$ & 3 & 3 & 3 & 3 & 3 & 4 \\
$10^{-4}$ & 3 & 3 & 3 & 3 & 3 & 4 \\
$10^{-3}$ & 3 & 3 & 3 & 3 & 3 & 4 \\
$10^{-2}$ & 3 & 3 & 3 & 3 & 3 & 4 \\
$0.03$ & 3 & 3 & 3 & 4 & 4 & 4 \\
$0.1$ & 3 & 3 & 3 & 4 & 4 & 4 \\
$0.3$ & 3 & 3 & 3 & 4 & 4 & 4 \\
$1$ & 3 & 3 & 3 & 4$^\dagger$ & 4$^\dagger$ & 4 \\
\midrule
bound & $9.8{\times}10^{-22}$ & $4.1{\times}10^{-31}$ & $1.9{\times}10^{-40}$ & $9.5{\times}10^{-50}$ & $5.0{\times}10^{-59}$ & $2.1{\times}10^{-73}$ \\
min gain & $0.250$ & $0.167$ & $0.125$ & $3.89{\times}10^{-3}$ & $2.93{\times}10^{-3}$ & $7.17{\times}10^{-4}$ \\
sign check at $\eta{=}1$ & 3/3 & 3/3 & 3/3 & 0/3$^\dagger$ & 0/3$^\dagger$ & 3/3 \\
\bottomrule
\end{tabular}
\end{table}

\begin{table}[!htb]
\centering
\caption{The same $\eta$-approximate oracle under unrestricted selection: it may
return a strategy already in the population (same append-if-new update). Any
$\eta \ge 1$ freezes the run at the initial gap $2/k$ (``stall'': none of
the 3 seeds converged within $200$ rounds); among the tested values, only
exact best responses ($\eta = 0$) still escape. This isolates the oracle's
admissibility, not the population update.}
\label{tab:etagridrepeat}

\begin{tabular}{lccc}
\toprule
$k$ & $\eta{=}0$ & $\eta{=}1$ & $\eta{=}10$ \\
\midrule
4 & 3 (3/3) & stall (0/3) & stall (0/3) \\
6 & 3 (3/3) & stall (0/3) & stall (0/3) \\
8 & 3 (3/3) & stall (0/3) & stall (0/3) \\
10 & 4 (3/3) & stall (0/3) & stall (0/3) \\
\bottomrule
\end{tabular}
\end{table}

\textbf{Exact-to-noisy degradation and output variance.}
Table~\ref{tab:degrad} runs all eight meta-solvers on a near-exact meta-game and compares them with the $m = 100$ runs of Table~\ref{tab:multigame}. On the random matrix, the near-exact meta-game is the true payoff matrix. On the OpenSpiel domains \citep{lanctot2019openspiel}, it is a $10{,}000$-episode estimate per entry. Across these domains, the per-entry standard deviation ranges from $0.009$ to $0.045$, a factor $\sqrt{10}$ smaller than the $m = 1000$ noise level everywhere. In the tables below, ``exact'' refers to this high-sample estimate. Table~\ref{tab:matrixround} puts the exact and noisy matrix runs on one axis. Because an exact run consumes no simulations, we take its AUC over the $25$ rounds as the mean exact exploitability per round. We score the noisy runs the same way on the same ten seeds.

Table~\ref{tab:variance} reports the fixed-population probe on ten seeds. The population has about $17$ to $21$ strategies on the matrix (25 rounds of the anchored QRE with $\eps=0.3$ on the exact meta-game) and about $6$ to $7$ on Kuhn (15 rounds with $10{,}000$ episodes per entry). With the population fixed, we re-estimate the meta-game entries $50$ times per seed at $m$ episodes per entry. Table~\ref{tab:variance} reports the standard deviation of each solver's output exploitability across these re-estimates. Table~\ref{tab:variancefull} adds the mean $\ell_1$ displacement of each meta-solution from the noiseless reference (the exact submatrix on the matrix domain, or the $10{,}000$-episode estimate on Kuhn). Besides exact Nash, the $\eps$-mixed Nash (whose spread agrees with exact Nash within $0.002$ in every cell), RRD, and $\alpha$-Rank, the table lists two QRE probes: \textsc{aqre-frozen}, which uses the last meta-solution as a frozen anchor (the setting of Theorem~\ref{thm:lipschitz}), and the uniform-anchor QRE. Both are evaluated at the realized temperature $\tau_T=\max\{0.02, 0.5\cdot 0.8^{T+1}\}$ with $T=25$ (matrix) or $15$ (Kuhn), so $\tau_T=0.02$. The column \textsc{qre-u}@$0.4$ is the uniform-anchor QRE at the first-round temperature, matching the earlier probe.

At $\tau_T$, \textsc{aqre-frozen} lowers the spread of exact Nash by a factor of $1.07$ to $2.48$ in every cell (paired bootstrap intervals over the ten seeds exclude $1$), and its displacement ratio is $1.14$ to $1.97$. The uniform-anchor QRE at $\tau_T$ is close to \textsc{aqre-frozen}, and at $\tau=0.4$ the factor is $2.6$ to $3.8$. On the matrix, $\alpha$-Rank is less variable than any QRE column. Maximum-entropy Nash shares the spread of exact Nash and is omitted. Table~\ref{tab:variancefull} gives the full results: all seven solvers, the displacement, and per-seed ratios with paired bootstrap intervals. Because the probe fixes the population and the anchor, it is not an end-to-end causal statement. The near-exact meta-game preserves the mixed-domain wins.

\begin{table}[!htb]
\centering
\caption{Companion to Table~\ref{tab:variance}: all seven solvers on the same ten seeds. Top: mean output-exploitability standard deviation; middle: mean $\ell_1$ displacement from the noiseless solution (the Kuhn reference is the $10{,}000$-episode estimate). Bottom: mean of per-seed ratios with paired bootstrap 95\% intervals ($2{,}000$ resamples of the ten seeds). Lower is better.}
\label{tab:variancefull}
\setlength{\tabcolsep}{0.5pt}
\begin{tabular}{@{}lcccccccc@{}}
\toprule
\multicolumn{9}{@{}l}{\emph{(a) output-exploitability standard deviation}}\\
domain & $m$ & \textsc{ne} & \textsc{ne+u} & \textsc{rrd} & $\alpha$-Rank & \textsc{aqre-frozen} & \textsc{qre-u}$\tau_T$ & \textsc{qre-u}@0.4 \\
\midrule
matrix ($30{\times}30$) & 10 & 0.110 & 0.108 & 0.089 & 0.026 & 0.089 & 0.091 & 0.045 \\
matrix ($30{\times}30$) & 100 & 0.043 & 0.043 & 0.037 & 0.009 & 0.027 & 0.028 & 0.015 \\
matrix ($30{\times}30$) & 1000 & 0.019 & 0.018 & 0.017 & 0.003 & 0.008 & 0.009 & 0.005 \\
Kuhn poker & 10 & 0.116 & 0.115 & 0.103 & 0.060 & 0.109 & 0.110 & 0.045 \\
Kuhn poker & 100 & 0.060 & 0.059 & 0.051 & 0.034 & 0.050 & 0.050 & 0.016 \\
\midrule
\multicolumn{9}{@{}l}{\emph{(b) mean $\ell_1$ displacement from the noiseless solution}}\\
domain & $m$ & \textsc{ne} & \textsc{ne+u} & \textsc{rrd} & $\alpha$-Rank & \textsc{aqre-frozen} & \textsc{qre-u}$\tau_T$ & \textsc{qre-u}@0.4 \\
\midrule
matrix ($30{\times}30$) & 10 & 1.369 & 1.356 & 1.044 & 0.131 & 1.126 & 1.130 & 0.253 \\
matrix ($30{\times}30$) & 100 & 0.672 & 0.665 & 0.471 & 0.047 & 0.430 & 0.448 & 0.081 \\
matrix ($30{\times}30$) & 1000 & 0.274 & 0.271 & 0.238 & 0.016 & 0.137 & 0.147 & 0.026 \\
Kuhn poker & 10 & 2.242 & 2.220 & 1.910 & 0.928 & 1.968 & 1.953 & 0.600 \\
Kuhn poker & 100 & 1.829 & 1.811 & 1.237 & 0.522 & 1.351 & 1.351 & 0.207 \\
\midrule
\multicolumn{9}{@{}l}{\emph{(c) mean of per-seed ratios, with paired bootstrap 95\% interval}}\\
domain & $m$ & \textsc{ne}/\textsc{aqre} sd & \textsc{ne}/\textsc{qre-u}$\tau_T$ sd & \textsc{ne}/\textsc{qre-u}@0.4 sd & \textsc{ne}/\textsc{aqre} disp & \textsc{ne}/\textsc{qre-u}@0.4 disp & \multicolumn{2}{@{}l}{} \\
\midrule
matrix ($30{\times}30$) & 10 & 1.23 [1.19, 1.29] & 1.21 [1.15, 1.27] & 2.57 [2.08, 3.16] & 1.22 [1.20, 1.23] & 5.42 [5.18, 5.68] & \multicolumn{2}{@{}l}{} \\
matrix ($30{\times}30$) & 100 & 1.61 [1.46, 1.74] & 1.57 [1.34, 1.83] & 2.99 [2.45, 3.50] & 1.56 [1.53, 1.60] & 8.29 [7.70, 8.93] & \multicolumn{2}{@{}l}{} \\
matrix ($30{\times}30$) & 1000 & 2.48 [1.86, 3.18] & 2.13 [1.54, 2.74] & 3.84 [2.63, 5.31] & 1.97 [1.77, 2.17] & 10.73 [9.05, 12.45] & \multicolumn{2}{@{}l}{} \\
Kuhn poker & 10 & 1.07 [1.03, 1.10] & 1.06 [1.03, 1.09] & 2.58 [2.40, 2.77] & 1.14 [1.11, 1.17] & 3.75 [3.57, 3.92] & \multicolumn{2}{@{}l}{} \\
Kuhn poker & 100 & 1.21 [1.16, 1.25] & 1.20 [1.15, 1.25] & 3.74 [3.39, 4.12] & 1.35 [1.29, 1.41] & 8.84 [8.28, 9.31] & \multicolumn{2}{@{}l}{} \\
\bottomrule
\end{tabular}
\end{table}

\begin{table}[!htb]
\centering
\caption{Difference between reported terminal means,
$\Delta =$ final-expl\@($m{=}100$) $-$ final-expl\@(exact), mean over
the same ten seeds in every row. Positive $\Delta$: the noisy run ends worse. The largest
differences are on Leduc (\textsc{maxent}, $+0.471$; \textsc{ne+u},
$+0.354$) and Goofspiel-5 (\textsc{prd}, $+0.225$). Several entries are negative, so noise does not
uniformly raise terminal exploitability; the near-exact AUC of every
solver is in Table~\ref{tab:exactauc}.}
\label{tab:degrad}
\begin{tabular}{lcccccccc}
\toprule
domain & \textsc{ne} & \textsc{ne+u} & \textsc{maxent} & \textsc{prd} & \textsc{rrd} & $\alpha$-Rank & \textsc{qre-u} & \textsc{aqre} \\
\midrule
matrix ($30{\times}30$) & $+0.133$ & $+0.126$ & $+0.133$ & $-0.031$ & $+0.055$ & $+0.072$ & $+0.081$ & $+0.107$ \\
Kuhn poker & $+0.132$ & $+0.126$ & $+0.125$ & $+0.129$ & $+0.038$ & $+0.032$ & $+0.113$ & $+0.128$ \\
Leduc poker & $+0.004$ & $+0.354$ & $+0.471$ & $+0.178$ & $-0.128$ & $+0.026$ & $-0.181$ & $+0.002$ \\
Goofspiel-4 & $-0.083$ & $-0.000$ & $-0.181$ & $+0.068$ & $-0.002$ & $+0.028$ & $-0.000$ & $+0.000$ \\
Goofspiel-5 & $+0.016$ & $-0.132$ & $-0.030$ & $+0.225$ & $+0.085$ & $-0.003$ & $-0.167$ & $+0.127$ \\
dark hex ($2{\times}2$) & $+0.000$ & $+0.000$ & $+0.000$ & $+0.000$ & $+0.006$ & $+0.000$ & $+0.000$ & $+0.000$ \\
liar's dice (1d4) & $+0.026$ & $+0.127$ & $+0.106$ & $-0.026$ & $-0.106$ & $-0.054$ & $-0.041$ & $+0.056$ \\
\bottomrule
\end{tabular}
\end{table}

\begin{table}[!htb]
\centering
\caption{Near-exact meta-game AUC ($10{,}000$ episodes per entry) by
solver on the OpenSpiel domains (lower better; AUC is undefined on the
matrix, whose exact exploitability is a point value). Best entry per
domain in bold: the anchored QRE on Kuhn and Goofspiel-4/5, the
uniform-anchor QRE on Leduc and dark hex, and $\alpha$-Rank on liar's
dice.}
\label{tab:exactauc}

\begin{tabular}{lcccccccc}
\toprule
domain & \textsc{ne} & \textsc{ne+u} & \textsc{maxent} & \textsc{prd} & \textsc{rrd} & $\alpha$-Rank & \textsc{qre-u} & \textsc{aqre} \\
\midrule
Kuhn poker & $0.530$ & $0.529$ & $0.530$ & $0.600$ & $0.500$ & $0.562$ & $0.490$ & $\mathbf{0.469}$ \\
Leduc poker & $5.336$ & $5.058$ & $5.065$ & $5.089$ & $4.987$ & $5.114$ & $\mathbf{4.982}$ & $5.010$ \\
Goofspiel-4 & $1.257$ & $1.416$ & $1.124$ & $1.401$ & $1.159$ & $1.373$ & $1.158$ & $\mathbf{0.818}$ \\
Goofspiel-5 & $1.839$ & $1.894$ & $1.864$ & $1.881$ & $1.849$ & $1.841$ & $1.812$ & $\mathbf{1.767}$ \\
dark hex ($2{\times}2$) & $0.394$ & $0.628$ & $0.611$ & $0.579$ & $0.374$ & $0.450$ & $\mathbf{0.301}$ & $0.394$ \\
liar's dice (1d4) & $1.406$ & $1.517$ & $1.450$ & $1.428$ & $1.420$ & $\mathbf{1.292}$ & $1.370$ & $1.300$ \\
\bottomrule
\end{tabular}
\end{table}

\begin{table}[!htb]
\centering
\caption{Matrix ($30{\times}30$), exact versus noisy meta-game on one
axis: mean exact exploitability over the $25$ rounds (round-axis AUC),
mean over the same ten seeds in every row. In parentheses: the paired
difference to exact Nash and how many seeds the solver leads on. The
anchored QRE is ahead of exact Nash in every regime and has the lowest
mean of the eight at $m = 10$ and $100$; the uniform-anchor QRE has
the lowest mean on the exact meta-game and at $m = 1000$, so the two
axes weight the two solvers' budgets differently.}
\label{tab:matrixround}
\begin{tabular}{lcccc}
\toprule
solver & exact & $m = 10$ & $m = 100$ & $m = 1000$ \\
\midrule
\textsc{ne} & $1.282$ & $1.369$ & $1.373$ & $1.289$ \\
\textsc{ne+u} & $1.279$ ($-0.003$, 9) & $1.365$ ($-0.004$, 9) & $1.371$ ($-0.002$, 9) & $1.286$ ($-0.003$, 8) \\
\textsc{maxent} & $1.282$ ($0.000$, 5) & $1.369$ ($0.000$, 5) & $1.373$ ($0.000$, 7) & $1.289$ ($0.000$, 3) \\
\textsc{prd} & $1.495$ ($+0.213$, 0) & $1.541$ ($+0.172$, 0) & $1.419$ ($+0.046$, 2) & $1.497$ ($+0.208$, 0) \\
\textsc{rrd} & $1.252$ ($-0.030$, 7) & $1.286$ ($-0.084$, 9) & $1.253$ ($-0.120$, 10) & $1.249$ ($-0.040$, 7) \\
$\alpha$-Rank & $1.348$ ($+0.066$, 6) & $1.396$ ($+0.027$, 7) & $1.403$ ($+0.030$, 6) & $1.286$ ($-0.003$, 5) \\
\textsc{qre-u} & $\mathbf{1.187}$ ($-0.095$, 8) & $1.277$ ($-0.092$, 9) & $1.211$ ($-0.162$, 9) & $\mathbf{1.178}$ ($-0.111$, 8) \\
\textsc{aqre} & $1.197$ ($-0.085$, 8) & $\mathbf{1.246}$ ($-0.123$, 9) & $\mathbf{1.174}$ ($-0.199$, 10) & $1.198$ ($-0.090$, 9) \\
\bottomrule
\end{tabular}
\end{table}
\textbf{Absolute results and fixed comparators.}
\label{app:absauc}
The multi-game comparison evaluates the anchored QRE against the strongest baseline in each cell, chosen on the same data. This post-hoc choice introduces a selection bias favoring the baseline. Despite this bias, the raw interval excludes zero on the loss side only for dark hex against \textsc{qre-u} at every $m$, and for Leduc at $m = 10$ against $\alpha$-Rank. A five-seed pilot had already shown the Leduc loss at $m = 10$ ($+0.19$), and adding seeds narrowed its interval around $+0.22$.

To eliminate this selection bias, Table~\ref{tab:absauc} gives the absolute AUC of all eight solvers in every cell, and Table~\ref{tab:fixedcomp} gives the paired differences against two comparators fixed in advance: RRD, the strongest replicator baseline, and the $\eps$-mixed Nash \textsc{ne+u}, the rule of Corollary~\ref{cor:mixed-escape}. The bootstrap intervals are cellwise. For family-level evidence, each cell also carries a paired $t$-test whose $p$-value is Holm-corrected over the $21$ cells of its column.

Against these fixed comparators, the anchored QRE outperforms RRD in $13$ of $21$ cells (matrix at $m \ge 100$, Goofspiel-4/5 and liar's dice at every $m$, Leduc at $m \le 100$) and underperforms in $1$ (dark hex at $m = 100$). Of the gains, $8$ (Goofspiel-4/5 and liar's dice at $m \ge 100$) survive Holm correction, while the single loss does not. Against \textsc{ne+u}, the anchored QRE is better in $19$ cells, worse in none, and not significantly different in $2$ (Kuhn at $m = 10$, Leduc at $m = 1000$). All $15$ Holm-significant gains survive.

The tables also isolate the losses. On dark hex, the uniform-anchor QRE \textsc{qre-u}, run with the same temperature schedule, achieves the lowest mean AUC of the eight solvers at every $m$. Meanwhile, the final exploitability (Table~\ref{tab:finalexpl}) of the anchored QRE on dark hex is zero, matching every solver except RRD and \textsc{ne+u}. On Kuhn, the anchored QRE trails the best solver's final exploitability by at most $0.06$. Its paired terminal deficits against that best solver are $+0.058$ [$-0.054,+0.176$] at $m = 10$, $+0.022$ [$-0.013,+0.062$] at $m = 100$, and $+0.007$ [$-0.003,+0.018$] at $m = 1000$. None of these intervals excludes zero ($95\%$ paired bootstrap over the ten seeds). The dark-hex AUC deficit is therefore one of speed, and the ablation identifies the last-iterate anchor as its source.

Table~\ref{tab:adoption} shows that slow adoption is the mechanism behind this slowdown. When we re-run the two QRE solvers while tracing the meta-solution weights, the mass placed on the best responses appended in the previous round averages $0.25$ to $0.31$ on Kuhn and $0.23$ to $0.24$ on dark hex under the anchored QRE, with a median anchored mass of $0.11$ on dark hex. Under the same schedule, \textsc{qre-u} places $0.44$ to $0.53$ mass on these responses, creating a pooled $1.7$ to $2.0\times$ gap in the same direction on every seed. Because a new entry receives mass $\eps/n_i$ while weight $\tau$ pulls toward the previous meta-solution, the anchor slows the uptake of newly added strategies. This lower uptake aligns with the AUC deficit. It reflects anchor propagation, which Corollary~\ref{cor:endtoend} holds fixed per round, and forms a mild version of the deadlock in Theorem~\ref{thm:deadlock}.

\begin{table}[!htb]
\centering
\caption{Absolute normalized AUC of exact exploitability (mean over
seeds; lower is better) for all eight meta-solvers in every cell of the
controlled-noise study; the best entry per row is in bold.
\textsc{ne+u} is exact Nash mixed with $\eps = 10^{-2}$ uniform,
\textsc{maxent} the maximum-entropy Nash, \textsc{qre-u} the QRE with a
fixed uniform anchor and the default schedule; $10$ seeds per cell.}
\label{tab:absauc}
\begin{tabular}{llcccccccc}
\toprule
domain & $m$ & \textsc{ne} & \textsc{ne+u} & \textsc{maxent} & \textsc{prd} & \textsc{rrd} & $\alpha$-Rank & \textsc{qre-u} & \textsc{aqre} \\
\midrule
matrix ($30{\times}30$) & 10 & $2.631$ & $2.633$ & $2.631$ & $2.769$ & $2.489$ & $2.733$ & $2.548$ & $\mathbf{2.416}$ \\
 & 100 & $2.575$ & $2.555$ & $2.575$ & $2.663$ & $2.463$ & $2.830$ & $2.417$ & $\mathbf{2.327}$ \\
 & 1000 & $2.494$ & $2.484$ & $2.494$ & $2.647$ & $2.425$ & $2.704$ & $2.392$ & $\mathbf{2.351}$ \\
\addlinespace[2pt]
Kuhn poker & 10 & $0.703$ & $0.696$ & $0.698$ & $0.682$ & $0.665$ & $0.680$ & $0.663$ & $\mathbf{0.633}$ \\
 & 100 & $0.592$ & $0.592$ & $0.592$ & $0.617$ & $0.533$ & $0.607$ & $0.525$ & $\mathbf{0.524}$ \\
 & 1000 & $0.542$ & $0.541$ & $0.542$ & $0.587$ & $0.501$ & $0.589$ & $0.497$ & $\mathbf{0.482}$ \\
\addlinespace[2pt]
Leduc poker & 10 & $4.928$ & $4.899$ & $4.876$ & $4.909$ & $4.952$ & $\mathbf{4.513}$ & $4.791$ & $4.731$ \\
 & 100 & $5.305$ & $5.125$ & $5.219$ & $5.215$ & $5.110$ & $5.047$ & $5.050$ & $\mathbf{5.016}$ \\
 & 1000 & $5.298$ & $5.061$ & $5.100$ & $5.073$ & $5.028$ & $5.109$ & $5.019$ & $\mathbf{4.996}$ \\
\addlinespace[2pt]
Goofspiel-4 & 10 & $1.295$ & $1.395$ & $1.112$ & $1.280$ & $1.176$ & $1.406$ & $1.151$ & $\mathbf{0.863}$ \\
 & 100 & $1.261$ & $1.404$ & $1.136$ & $1.334$ & $1.157$ & $1.409$ & $1.159$ & $\mathbf{0.829}$ \\
 & 1000 & $1.258$ & $1.392$ & $1.131$ & $1.401$ & $1.162$ & $1.340$ & $1.135$ & $\mathbf{0.827}$ \\
\addlinespace[2pt]
Goofspiel-5 & 10 & $1.853$ & $1.895$ & $1.853$ & $1.889$ & $1.853$ & $1.842$ & $1.812$ & $\mathbf{1.778}$ \\
 & 100 & $1.849$ & $1.895$ & $1.869$ & $1.892$ & $1.857$ & $1.871$ & $1.805$ & $\mathbf{1.763}$ \\
 & 1000 & $1.843$ & $1.902$ & $1.868$ & $1.881$ & $1.845$ & $1.865$ & $1.808$ & $\mathbf{1.766}$ \\
\addlinespace[2pt]
dark hex ($2{\times}2$) & 10 & $0.403$ & $0.628$ & $0.540$ & $0.533$ & $0.379$ & $0.458$ & $\mathbf{0.353}$ & $0.412$ \\
 & 100 & $0.394$ & $0.628$ & $0.625$ & $0.579$ & $0.348$ & $0.452$ & $\mathbf{0.336}$ & $0.411$ \\
 & 1000 & $0.385$ & $0.628$ & $0.568$ & $0.556$ & $0.402$ & $0.399$ & $\mathbf{0.336}$ & $0.395$ \\
\addlinespace[2pt]
liar's dice (1d4) & 10 & $1.406$ & $1.431$ & $1.414$ & $1.434$ & $1.381$ & $\mathbf{1.326}$ & $1.364$ & $1.327$ \\
 & 100 & $1.398$ & $1.482$ & $1.456$ & $1.447$ & $1.423$ & $\mathbf{1.296}$ & $1.368$ & $1.306$ \\
 & 1000 & $1.410$ & $1.497$ & $1.467$ & $1.448$ & $1.437$ & $\mathbf{1.297}$ & $1.377$ & $1.310$ \\
\addlinespace[2pt]
\bottomrule
\end{tabular}
\end{table}

\begin{table}[!htb]
\centering
\caption{Paired AUC difference of the anchored QRE against two
comparators fixed in advance (mean and
paired-bootstrap interval; negative = anchored QRE better): RRD, the
strongest replicator baseline, and \textsc{ne+u}, the $\eps$-mixed Nash
of Corollary~\ref{cor:mixed-escape}. Bold intervals exclude zero
(cellwise, uncorrected); $^{\mathrm{H}}$ marks cells whose paired
$t$-test survives Holm correction at level $0.05$ over the $21$ cells of
the column.}
\label{tab:fixedcomp}
\begin{tabular}{llcc}
\toprule
domain & $m$ & vs.\ \textsc{rrd} & vs.\ \textsc{ne+u} \\
\midrule
matrix ($30{\times}30$) & 10 & $-0.072\;[-0.199,+0.035]$ & $\mathbf{-0.217\;[-0.418,-0.057]}$ \\
 & 100 & $\mathbf{-0.136\;[-0.219,-0.055]}$ & $\mathbf{-0.229\;[-0.312,-0.139]}^{\mathrm{H}}$ \\
 & 1000 & $\mathbf{-0.074\;[-0.175,-0.002]}$ & $\mathbf{-0.133\;[-0.269,-0.018]}$ \\
\addlinespace[2pt]
Kuhn poker & 10 & $-0.031\;[-0.092,+0.033]$ & $-0.063\;[-0.123,+0.001]$ \\
 & 100 & $-0.008\;[-0.035,+0.020]$ & $\mathbf{-0.068\;[-0.094,-0.043]}^{\mathrm{H}}$ \\
 & 1000 & $-0.019\;[-0.043,+0.007]$ & $\mathbf{-0.059\;[-0.082,-0.034]}^{\mathrm{H}}$ \\
\addlinespace[2pt]
Leduc poker & 10 & $\mathbf{-0.221\;[-0.329,-0.124]}$ & $\mathbf{-0.168\;[-0.267,-0.058]}$ \\
 & 100 & $\mathbf{-0.095\;[-0.181,-0.009]}$ & $\mathbf{-0.109\;[-0.213,-0.015]}$ \\
 & 1000 & $-0.032\;[-0.120,+0.068]$ & $-0.065\;[-0.179,+0.041]$ \\
\addlinespace[2pt]
Goofspiel-4 & 10 & $\mathbf{-0.314\;[-0.347,-0.284]}^{\mathrm{H}}$ & $\mathbf{-0.532\;[-0.577,-0.485]}^{\mathrm{H}}$ \\
 & 100 & $\mathbf{-0.328\;[-0.350,-0.305]}^{\mathrm{H}}$ & $\mathbf{-0.575\;[-0.603,-0.549]}^{\mathrm{H}}$ \\
 & 1000 & $\mathbf{-0.335\;[-0.358,-0.313]}^{\mathrm{H}}$ & $\mathbf{-0.566\;[-0.595,-0.536]}^{\mathrm{H}}$ \\
\addlinespace[2pt]
Goofspiel-5 & 10 & $\mathbf{-0.076\;[-0.090,-0.060]}^{\mathrm{H}}$ & $\mathbf{-0.117\;[-0.131,-0.103]}^{\mathrm{H}}$ \\
 & 100 & $\mathbf{-0.094\;[-0.114,-0.075]}^{\mathrm{H}}$ & $\mathbf{-0.132\;[-0.144,-0.120]}^{\mathrm{H}}$ \\
 & 1000 & $\mathbf{-0.079\;[-0.097,-0.060]}^{\mathrm{H}}$ & $\mathbf{-0.136\;[-0.146,-0.126]}^{\mathrm{H}}$ \\
\addlinespace[2pt]
dark hex ($2{\times}2$) & 10 & $+0.033\;[-0.030,+0.095]$ & $\mathbf{-0.216\;[-0.247,-0.183]}^{\mathrm{H}}$ \\
 & 100 & $\mathbf{+0.062\;[+0.029,+0.104]}$ & $\mathbf{-0.217\;[-0.254,-0.177]}^{\mathrm{H}}$ \\
 & 1000 & $-0.008\;[-0.043,+0.027]$ & $\mathbf{-0.233\;[-0.260,-0.203]}^{\mathrm{H}}$ \\
\addlinespace[2pt]
liar's dice (1d4) & 10 & $\mathbf{-0.053\;[-0.085,-0.023]}$ & $\mathbf{-0.103\;[-0.132,-0.073]}^{\mathrm{H}}$ \\
 & 100 & $\mathbf{-0.117\;[-0.136,-0.098]}^{\mathrm{H}}$ & $\mathbf{-0.176\;[-0.201,-0.150]}^{\mathrm{H}}$ \\
 & 1000 & $\mathbf{-0.128\;[-0.151,-0.105]}^{\mathrm{H}}$ & $\mathbf{-0.187\;[-0.206,-0.165]}^{\mathrm{H}}$ \\
\addlinespace[2pt]
\bottomrule
\end{tabular}
\end{table}

\begin{table}[!htb]
\centering
\caption{Common-budget robustness check. Every $(\text{domain}, m, \text{seed})$
cell is re-scored with all eight trajectories truncated at the smallest
final cumulative-simulation count among them (log-linear interpolation at
the cut) and normalized by that shared log-range. ``ratio'': mean over
seeds of the largest to the smallest final budget among the eight
solvers. ``best'': solver with the lowest mean AUC on the shared axis;
where it differs from Table~\ref{tab:absauc}, the trajectory-own best is
in parentheses. Last two columns: paired difference of the anchored QRE
against RRD and \textsc{ne+u} on the shared axis, $95\%$ paired bootstrap
interval, $^{\mathrm{H}}$ = Holm-significant over the $21$ cells of the
column. The anchored QRE has the lowest mean in $10$ of $21$ cells
on the shared axis ($14$ on the trajectory-own axis); against RRD it is
Holm-significantly better in $11$ and worse in $3$ cells (trajectory-own:
$8$ and $0$), against \textsc{ne+u} in $12$ and $3$ ($15$ and $0$).}
\label{tab:commonauc}
\begin{tabular}{llccll}
\toprule
domain & $m$ & ratio & best & \textsc{aqre} $-$ \textsc{rrd} & \textsc{aqre} $-$ \textsc{ne+u} \\
\midrule
matrix & 10 & 4.87 & $\alpha$-Rank (\textsc{aqre}) & $-0.116$ [$-0.259, -0.004$] & $-0.197$ [$-0.403, -0.052$] \\
matrix & 100 & 5.95 & \textsc{aqre} & $-0.195$ [$-0.291, -0.100$]$^{\mathrm{H}}$ & $-0.279$ [$-0.380, -0.177$]$^{\mathrm{H}}$ \\
matrix & 1000 & 4.40 & $\alpha$-Rank (\textsc{aqre}) & $-0.141$ [$-0.234, -0.071$] & $-0.208$ [$-0.337, -0.098$] \\
\addlinespace[2pt]
Kuhn & 10 & 2.94 & \textsc{qre-u} (\textsc{aqre}) & $-0.020$ [$-0.045, +0.011$] & $-0.025$ [$-0.050, +0.005$] \\
Kuhn & 100 & 2.05 & \textsc{qre-u} (\textsc{aqre}) & $-0.021$ [$-0.034, -0.006$] & $-0.048$ [$-0.063, -0.031$]$^{\mathrm{H}}$ \\
Kuhn & 1000 & 2.09 & \textsc{aqre} & $-0.027$ [$-0.040, -0.014$]$^{\mathrm{H}}$ & $-0.054$ [$-0.065, -0.043$]$^{\mathrm{H}}$ \\
\addlinespace[2pt]
Leduc & 10 & 1.13 & $\alpha$-Rank & $-0.226$ [$-0.323, -0.131$]$^{\mathrm{H}}$ & $-0.176$ [$-0.270, -0.071$] \\
Leduc & 100 & 1.02 & \textsc{aqre} & $-0.096$ [$-0.182, -0.011$] & $-0.108$ [$-0.213, -0.011$] \\
Leduc & 1000 & 1.05 & \textsc{aqre} & $-0.031$ [$-0.120, +0.069$] & $-0.064$ [$-0.176, +0.041$] \\
\addlinespace[2pt]
Goofspiel-4 & 10 & 2.02 & \textsc{aqre} & $-0.380$ [$-0.425, -0.343$]$^{\mathrm{H}}$ & $-0.555$ [$-0.595, -0.521$]$^{\mathrm{H}}$ \\
Goofspiel-4 & 100 & 2.08 & \textsc{aqre} & $-0.381$ [$-0.404, -0.358$]$^{\mathrm{H}}$ & $-0.571$ [$-0.586, -0.554$]$^{\mathrm{H}}$ \\
Goofspiel-4 & 1000 & 2.00 & \textsc{aqre} & $-0.391$ [$-0.412, -0.373$]$^{\mathrm{H}}$ & $-0.573$ [$-0.576, -0.569$]$^{\mathrm{H}}$ \\
\addlinespace[2pt]
Goofspiel-5 & 10 & 1.01 & \textsc{aqre} & $-0.074$ [$-0.089, -0.059$]$^{\mathrm{H}}$ & $-0.116$ [$-0.130, -0.102$]$^{\mathrm{H}}$ \\
Goofspiel-5 & 100 & 1.00 & \textsc{aqre} & $-0.094$ [$-0.114, -0.075$]$^{\mathrm{H}}$ & $-0.132$ [$-0.144, -0.120$]$^{\mathrm{H}}$ \\
Goofspiel-5 & 1000 & 1.00 & \textsc{aqre} & $-0.079$ [$-0.097, -0.060$]$^{\mathrm{H}}$ & $-0.136$ [$-0.146, -0.126$]$^{\mathrm{H}}$ \\
\addlinespace[2pt]
dark hex & 10 & 4.83 & \textsc{ne} (\textsc{qre-u}) & $+0.112$ [$+0.080, +0.147$]$^{\mathrm{H}}$ & $+0.130$ [$+0.097, +0.167$]$^{\mathrm{H}}$ \\
dark hex & 100 & 4.53 & \textsc{ne} (\textsc{qre-u}) & $+0.082$ [$+0.075, +0.088$]$^{\mathrm{H}}$ & $+0.102$ [$+0.094, +0.110$]$^{\mathrm{H}}$ \\
dark hex & 1000 & 4.47 & \textsc{ne} (\textsc{qre-u}) & $+0.086$ [$+0.082, +0.089$]$^{\mathrm{H}}$ & $+0.107$ [$+0.103, +0.110$]$^{\mathrm{H}}$ \\
\addlinespace[2pt]
liar's dice & 10 & 1.01 & $\alpha$-Rank & $-0.053$ [$-0.085, -0.023$] & $-0.104$ [$-0.133, -0.074$]$^{\mathrm{H}}$ \\
liar's dice & 100 & 1.00 & $\alpha$-Rank & $-0.117$ [$-0.136, -0.098$]$^{\mathrm{H}}$ & $-0.176$ [$-0.201, -0.150$]$^{\mathrm{H}}$ \\
liar's dice & 1000 & 1.00 & $\alpha$-Rank & $-0.128$ [$-0.151, -0.105$]$^{\mathrm{H}}$ & $-0.187$ [$-0.206, -0.165$]$^{\mathrm{H}}$ \\
\addlinespace[2pt]
\bottomrule
\end{tabular}
\end{table}

\begin{table}[!htb]
\centering
\caption{Paired common-budget comparison of the anchored QRE against
the uniform-anchor QRE at $\eps = 0.3$ (the value selected on
independent seeds), ten seeds per cell. The budget is truncated at the
smaller final cumulative simulation count of the pair and AUC is
integrated log-linearly over the shared range; negative = anchored QRE
better. $p$ is a paired $t$-test, Holm corrects over the $21$ cells.
Confidence-interval (CI) counts: better in 10, worse in 3,
not significant in 8; all three
losses are on dark hex and Holm keeps them, together with nine of the
gains. The verdict column uses the CI; the Holm column is the corrected
significance.}
\label{tab:commonqreu}
\begin{tabular}{@{}llccccr@{}}
\toprule
domain & $m$ & $\Delta$AUC & $95\%$ CI & $p$ & Holm $p$ & verdict \\
\midrule
matrix & 10 & $-0.084$ & $[-0.232, +0.037]$ & $0.284$ & $1.000$ & n.s. \\
 & 100 & $-0.097$ & $[-0.168, -0.030]$ & $0.030$ & $0.273$ & better \\
 & 1000 & $-0.032$ & $[-0.092, +0.030]$ & $0.375$ & $1.000$ & n.s. \\
\midrule
Kuhn & 10 & $+0.011$ & $[-0.013, +0.040]$ & $0.494$ & $1.000$ & n.s. \\
 & 100 & $+0.009$ & $[-0.002, +0.022]$ & $0.196$ & $1.000$ & n.s. \\
 & 1000 & $-0.001$ & $[-0.013, +0.011]$ & $0.892$ & $1.000$ & n.s. \\
\midrule
Leduc & 10 & $-0.067$ & $[-0.175, +0.055]$ & $0.304$ & $1.000$ & n.s. \\
 & 100 & $-0.034$ & $[-0.142, +0.084]$ & $0.574$ & $1.000$ & n.s. \\
 & 1000 & $-0.022$ & $[-0.067, +0.017]$ & $0.353$ & $1.000$ & n.s. \\
\midrule
Goofspiel-4 & 10 & $-0.237$ & $[-0.259, -0.220]$ & $0.000$ & $0.000$ & better \\
 & 100 & $-0.261$ & $[-0.272, -0.248]$ & $0.000$ & $0.000$ & better \\
 & 1000 & $-0.260$ & $[-0.265, -0.256]$ & $0.000$ & $0.000$ & better \\
\midrule
Goofspiel-5 & 10 & $-0.034$ & $[-0.050, -0.019]$ & $0.002$ & $0.023$ & better \\
 & 100 & $-0.042$ & $[-0.053, -0.029]$ & $0.000$ & $0.002$ & better \\
 & 1000 & $-0.043$ & $[-0.050, -0.034]$ & $0.000$ & $0.000$ & better \\
\midrule
dark hex & 10 & $+0.072$ & $[+0.055, +0.089]$ & $0.000$ & $0.000$ & worse \\
 & 100 & $+0.061$ & $[+0.051, +0.071]$ & $0.000$ & $0.000$ & worse \\
 & 1000 & $+0.053$ & $[+0.049, +0.059]$ & $0.000$ & $0.000$ & worse \\
\midrule
liar's dice & 10 & $-0.036$ & $[-0.052, -0.020]$ & $0.002$ & $0.023$ & better \\
 & 100 & $-0.062$ & $[-0.082, -0.043]$ & $0.000$ & $0.003$ & better \\
 & 1000 & $-0.068$ & $[-0.080, -0.055]$ & $0.000$ & $0.000$ & better \\
\bottomrule
\end{tabular}
\end{table}

\textbf{Anchor weight.}
We sweep the mixing weight $\eps$ in Table~\ref{tab:epsdose} to determine when carrying the previous meta-solution helps. On dark hex, the damage from the temporal anchor shrinks monotonically with $\eps$, dropping at $m = 1000$ from $+0.41$ at $\eps = 0.01$ to $+0.01$ at $\eps = 0.7$. In contrast, the Kuhn row is not monotone ($+0.093$, $+0.095$, $+0.033$, $+0.037$, $-0.001$, $-0.024$, $-0.006$). On Goofspiel-4/5 and liar's dice, the benefit peaks at intermediate weights ($-0.26$ on Goofspiel-4 at $\eps = 0.1$ to $0.3$) and is never monotone. The matrix and Leduc games peak at the smallest tested weight, $\eps = 0.01$ ($-0.145$ and $-0.103$). Panel (c) reveals the mechanism behind this split. At $\eps = 0.01$, a newly appended best response receives $0.024$ of the meta-solution mass on dark hex and $0.083$ on Kuhn, compared to $0.091$ on Goofspiel-4 and $0.27$ on liar's dice. The anchor thus exacts a cost precisely where it blocks adoption of the new best response. Because no single $\eps$ is best on every domain, we set our value on independent seeds using the pre-specified rule in Appendix~\ref{app:impl}.

\begin{table}[!htb]
\centering
\caption{Anchor weight: the previous meta-solution is mixed with
weight $1-\eps$ into a uniform distribution of weight $\eps$
(Remark~\ref{rem:epsknob}); $\eps = 1$ is the uniform-anchor QRE.
Panel (a): paired common-budget AUC difference against the uniform anchor
at $m = 1000$ (negative = anchoring helps), ten seeds per cell. Panel
(b): over all $21$ $(\text{domain}, m)$ cells, the number of cells where
the $\eps$ arm is better / worse / not significant against \textsc{rrd}
and against \textsc{ne+u} by the paired interval, each pair truncated at
its own smaller final budget (Table~\ref{tab:commonauc} truncates all
eight solvers at one shared budget, so its counts differ). Panel (c): mean mass of the newly
appended best response in the meta-solution at $m = 100$, pooled over the
positive entries of the round-by-round trace after round $0$ (both
players), $\eps = 0.01$ versus the uniform anchor.}
\label{tab:epsdose}
\setlength{\tabcolsep}{4pt}
\begin{tabular}{@{}lccccccc@{}}
\toprule
(a) vs uniform anchor, $m{=}1000$ & $0.01$ & $0.03$ & $0.1$ & $0.2$ & $0.3$ & $0.5$ & $0.7$ \\
\midrule
matrix & $-0.145$ & $-0.108$ & $-0.083$ & $-0.042$ & $-0.032$ & $+0.001$ & $-0.022$ \\
Kuhn & $+0.093$ & $+0.095$ & $+0.033$ & $+0.037$ & $-0.001$ & $-0.024$ & $-0.006$ \\
Leduc & $-0.103$ & $-0.068$ & $-0.025$ & $-0.031$ & $-0.022$ & $+0.013$ & $-0.005$ \\
Goofspiel-4 & $-0.043$ & $-0.053$ & $-0.267$ & $-0.187$ & $-0.260$ & $-0.074$ & $-0.022$ \\
Goofspiel-5 & $-0.093$ & $-0.170$ & $-0.105$ & $-0.053$ & $-0.043$ & $-0.033$ & $-0.014$ \\
dark hex & $+0.413$ & $+0.306$ & $+0.157$ & $+0.089$ & $+0.053$ & $+0.027$ & $+0.012$ \\
liar's dice & $-0.070$ & $-0.075$ & $-0.122$ & $-0.093$ & $-0.068$ & $-0.048$ & $-0.037$ \\
\midrule
(b) better/worse/n.s.\ cells & $0.01$ & $0.03$ & $0.1$ & $0.2$ & $0.3$ & $0.5$ & $0.7$ \\
\midrule
\textsc{rrd} & 15/6/0 & 14/5/2 & 14/4/3 & 13/4/4 & 14/3/4 & 15/2/4 & 16/0/5 \\
\textsc{ne+u} & 15/6/0 & 15/5/1 & 15/3/3 & 15/3/3 & 16/3/2 & 15/3/3 & 15/3/3 \\
\bottomrule
\end{tabular}
\vspace{2pt}

\begin{tabular}{@{}lccc@{}}
\toprule
(c) newest-strategy mass, $m{=}100$ & $\eps{=}0.01$ & $\eps{=}1$ & difference \\
\midrule
Kuhn & $0.0829$ & $0.4469$ & $-0.3640$ \\
Leduc & $0.5305$ & $0.5909$ & $-0.0604$ \\
Goofspiel-4 & $0.0906$ & $0.3741$ & $-0.2835$ \\
Goofspiel-5 & $0.3121$ & $0.5434$ & $-0.2312$ \\
dark hex & $0.0239$ & $0.4565$ & $-0.4326$ \\
liar's dice & $0.2737$ & $0.5722$ & $-0.2985$ \\
\bottomrule
\end{tabular}
\end{table}

\begin{table}[!htb]
\centering
\caption{Final exact exploitability (mean over seeds) after the fixed
round budget on dark hex and Kuhn, all eight solvers. Every
solver reaches zero on dark hex except RRD and \textsc{ne+u}; on Kuhn
the anchored QRE trails the best solver by at most $0.06$, so
the dark-hex AUC
deficit of Table~\ref{tab:absauc} is one of speed.}
\label{tab:finalexpl}
\begin{tabular}{llcccccccc}
\toprule
domain & $m$ & \textsc{ne} & \textsc{ne+u} & \textsc{maxent} & \textsc{prd} & \textsc{rrd} & $\alpha$-Rank & \textsc{qre-u} & \textsc{aqre} \\
\midrule
Kuhn poker & 10 & $0.428$ & $0.412$ & $0.428$ & $0.410$ & $\mathbf{0.333}$ & $0.334$ & $0.366$ & $0.391$ \\
 & 100 & $0.144$ & $0.140$ & $0.138$ & $0.261$ & $\mathbf{0.115}$ & $0.133$ & $0.122$ & $0.137$ \\
 & 1000 & $0.051$ & $0.051$ & $0.051$ & $0.131$ & $0.078$ & $0.096$ & $\mathbf{0.037}$ & $0.045$ \\
\addlinespace[2pt]
dark hex ($2{\times}2$) & 10 & $\mathbf{0.000}$ & $0.006$ & $0.000$ & $0.000$ & $0.044$ & $0.000$ & $0.000$ & $0.000$ \\
 & 100 & $\mathbf{0.000}$ & $0.006$ & $0.000$ & $0.000$ & $0.039$ & $0.000$ & $0.000$ & $0.000$ \\
 & 1000 & $\mathbf{0.000}$ & $0.006$ & $0.000$ & $0.000$ & $0.044$ & $0.000$ & $0.000$ & $0.000$ \\
\addlinespace[2pt]
\bottomrule
\end{tabular}
\end{table}

\begin{table}[!htb]
\centering
\caption{Adoption of new strategies on dark hex and Kuhn: the
meta-solution mass placed on the best responses appended in the previous
round, pooled over the rounds at which the player did append one
(mean, median in parentheses; $10$ seeds, same runs as
Table~\ref{tab:absauc} re-executed with weight tracing). The final column
gives the number of seeds on which the anchored QRE's per-run mean is
lower than \textsc{qre-u}'s.}
\label{tab:adoption}
\begin{tabular}{llcccc}
\toprule
domain & $m$ & \textsc{aqre} & \textsc{qre-u} & ratio & seeds \\
\midrule
Kuhn poker & 10 & $0.309\;(0.290)$ & $0.525\;(0.518)$ & $1.7$ & $10/10$ \\
Kuhn poker & 100 & $0.257\;(0.243)$ & $0.447\;(0.415)$ & $1.7$ & $10/10$ \\
Kuhn poker & 1000 & $0.251\;(0.256)$ & $0.442\;(0.396)$ & $1.8$ & $10/10$ \\
\addlinespace[2pt]
dark hex ($2{\times}2$) & 10 & $0.237\;(0.111)$ & $0.473\;(0.411)$ & $2.0$ & $10/10$ \\
dark hex ($2{\times}2$) & 100 & $0.236\;(0.106)$ & $0.456\;(0.334)$ & $1.9$ & $10/10$ \\
dark hex ($2{\times}2$) & 1000 & $0.228\;(0.106)$ & $0.448\;(0.333)$ & $2.0$ & $10/10$ \\
\addlinespace[2pt]
\bottomrule
\end{tabular}
\end{table}

\begin{figure}[htp]
\centering
\begin{subfigure}[t]{0.85\linewidth}
\centering
\includegraphics[width=\linewidth]{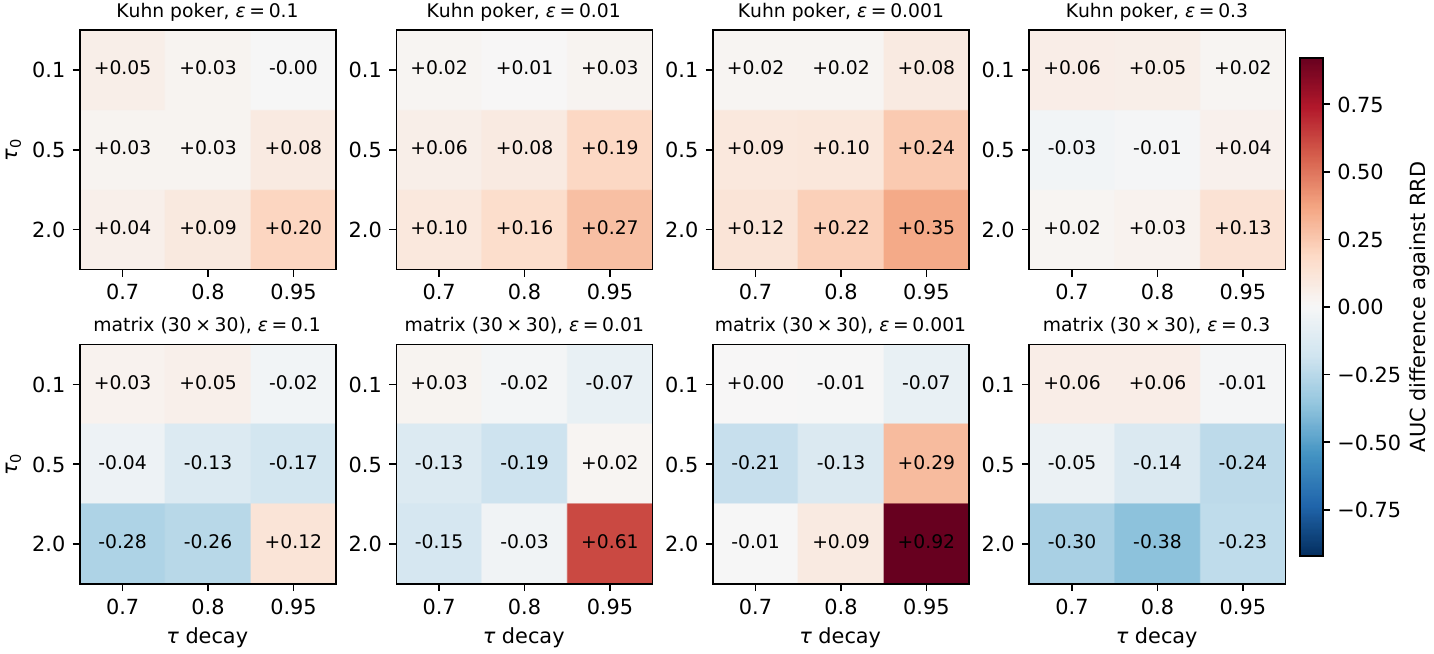}
\caption{Hyperparameter ablation.}
\label{fig:ablation}
\end{subfigure}

\begin{subfigure}[t]{0.85\linewidth}
\centering
\includegraphics[width=\linewidth]{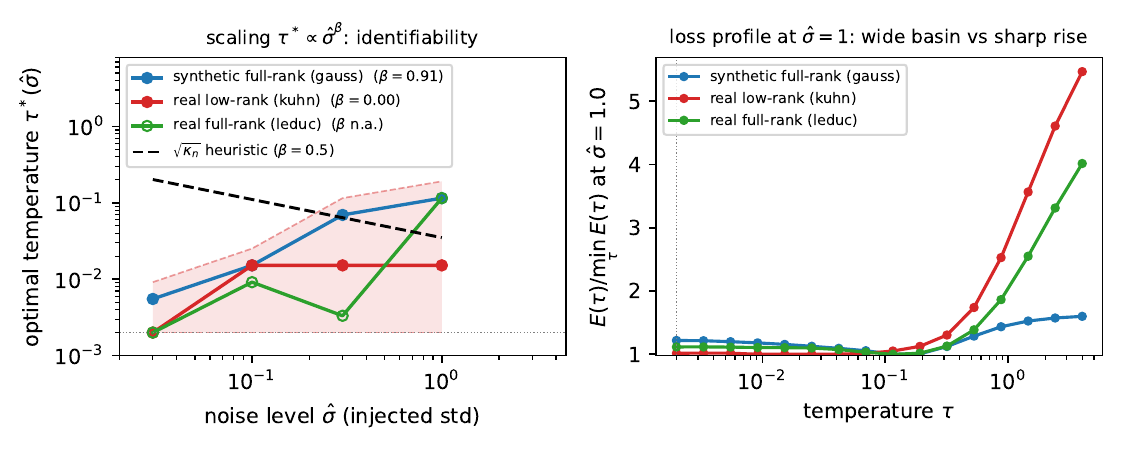}
\caption{Temperature scaling.}
\label{fig:scaling}
\end{subfigure}
\caption{Paired AUC difference against RRD at $m = 100$ (negative is
better): on Kuhn the schedule staying hot degrades performance, the bias
term in action; on the matrix wins persist outside the bias-dominated
corner. Left panel: $\tau^\star$ against noise $\hat\sigma$
(log-log); the plotted synthetic matrix (gauss$_0$) moves with
$\beta = 0.91$ (class mean $0.98$, Table~\ref{tab:scaling}), far
steeper than the $\sqrt{\kappa_m}$ heuristic's $0.5$, while real games
are flat or pinned at the grid edge. Right panel: the loss
$E(\tau)$ relative to its minimum at $\hat\sigma = 1$; the synthetic
matrix has a wide basin, the real games a sharp rise once $\tau$ passes
$\approx 0.3$.}
\label{fig:ablation-scaling}
\end{figure}

\textbf{Temperature scaling.}
Figure~\ref{fig:scaling} and Table~\ref{tab:scaling} present the full measurements behind Section~\ref{sec:exp-scaling}. In the left panel of the figure, the shaded band on the Kuhn curve shows the per-seed range of $\tau^\star$. This range spans two decades even at the highest noise level. Open markers represent Leduc because its $\tau^\star$ stays pinned at the grid edge. In the online setting at $n_s = 100$, $\tau = 0.02$ yields an exploitability of $0.11$, compared to $1.23$ at $\tau = 0.5$. At $n_s = 1$, every $\tau$ yields between $1.2$ and $1.5$. A small temperature therefore pays off only when the budget suffices to estimate the meta-game.

\begin{table}[!htb]
\centering
\caption{Scaling exponent $\beta = d\log\tau^\star/d\log\hat\sigma$ by
matrix. The $\sqrt{\kappa_m}$ heuristic of
Remark~\ref{rem:biasvar} predicts $\beta = 0.5$; five of the six
synthetic intervals exclude $0.5$ (skill$_2$ contains it). Intervals
are $95\%$ paired bootstrap over the ten noise seeds ($B = 200$
resamples, each re-estimating $\tau^\star$ and $\beta$ and discarded
unless $\ge 3$ internal levels survive; the retained count is in
parentheses); $\pm$ on \textsc{kuhn-mix} is the half-width, its asymmetric
interval symmetrized to the larger side.}
\label{tab:scaling}
\begin{tabular}{lcccc}
\toprule
matrix & $\beta$ & interval (retained) & excludes $0.5$? \\
\midrule
\multicolumn{4}{l}{\emph{Synthetic full-rank ($20\times20$)}} \\
gauss$_0$ & $0.91$ & $[0.74,\,1.06]$ (198) & yes \\
gauss$_1$ & $1.18$ & $[1.04,\,1.32]$ (194) & yes \\
gauss$_2$ & $1.04$ & $[0.78,\,1.32]$ (200) & yes \\
skill$_0$ & $1.14$ & $[0.70,\,1.75]$ (194) & yes \\
skill$_1$ & $0.87$ & $[0.83,\,1.18]$ (200) & yes \\
skill$_2$ & $0.74$ & $[0.30,\,1.32]$ (200) & no \\
\midrule
\multicolumn{4}{l}{\emph{Real counterfactual-regret-minimization (CFR) meta-games}} \\
\textsc{kuhn-mix} (rank $5$) & $0.00 \pm 0.90$ & flat basin ($117$) & no \\
\textsc{leduc-mix} (rank $12$) & n.a.\ (truncated) & pooled only ($48$) & no \\
\bottomrule
\end{tabular}
\end{table}

\section{Implementation notes}
\label{app:impl}

\paragraph{Computing the anchored QRE.}
We compute $\QRE_{\tau,\rho}$ via magnetic mirror descent \citep{sokotaunified} with the optimistic gradient $2 g_t - g_{t-1}$ \citep{rakhlin2013optimization}, checking termination against the logit fixed point \eqref{eq:logitfp} at residual threshold $10^{-8}$ (reached down to $\tau = 5 \cdot 10^{-3}$).
\textbf{Zero anchor mass.} Flooring $\log \rho$ at $\log(10^{-300})$ caps zero-anchor strategies below $10^{-296}$ mass (Section~\ref{app:e1}), instantiating Theorem~\ref{thm:deadlock} in finite precision for $\eps = 0$.

\paragraph{Baseline meta-solvers.}
All solvers act on $\hat A^t$ without per-domain tuning: \textsc{ne} solves a maximin linear program (LP); \textsc{prd} runs OpenSpiel's projected replicator dynamics \citep{lanctot2019openspiel,LanctotZGLTPSG17} ($50{,}000$ steps, step $10^{-3}$, floor $10^{-8}$, averaging the last $10\%$ of iterates); \textsc{rrd} runs time-averaged replicator dynamics (step $0.05$, stopping at restricted regret at most $\lambda = 0.05$ or $200{,}000$ steps); $\alpha$-Rank uses OpenSpiel ($\alpha = 10$) marginalized per player; \textsc{ne+u} mixes \textsc{ne} with $\eps = 10^{-2}$ uniform exploration (Corollary~\ref{cor:mixed-escape}); \textsc{maxent} computes the maximum-entropy Nash equilibrium \citep{balduzzi2018re}; \textsc{qre-u} uses a uniform anchor under \textsc{aqre}'s schedule; and \textsc{aqre} runs Algorithm~\ref{alg:ppsro} ($\tau_0 = 0.5$, decay $0.8$ per round, $\tau_{\min} = 0.02$). We did not test alternating updates \citep{li2026alternation} or regret-matching iterations with last-iterate guarantees \citep{li2026last,li2026linear} as meta-game solvers.

\paragraph{Reproducibility details.}
\label{app:repro}
\emph{Linear programs and maximum entropy.} We compute exact Nash equilibria via two maximin LPs solved with \texttt{scipy.optimize.linprog} (HiGHS), taking the returned vertex without random tie-breaking. Maximum-entropy Nash equilibria use \texttt{scipy.optimize.minimize} (SLSQP, at most $500$ iterations, \texttt{ftol} $10^{-12}$) initialized at the LP solution, with LP fallback. QRE starts at $\mathrm{softmax}(\log\rho)$ with step size $\zeta/\max(1,\|A\|_\infty)$ ($\zeta=0.1$) and iteration cap $2\cdot 10^{5}$ ($5\cdot 10^{4}$ in bigger-number, $5\cdot 10^{5}$ in Lipschitz; hitting the cap returns the final iterate and flags non-convergence), stopping once $\|\mu-\mathrm{softmax}(A\nu/\tau+\log\rho_1)\|_\infty+\|\nu-\mathrm{softmax}(-A^\top\mu/\tau+\log\rho_2)\|_\infty < 10^{-8}$.

\emph{Initial populations and ties.} Controlled-noise matrix games draw i.i.d.\ $\mathcal N(0,1)$ payoffs (seed $2000+s$) and one uniformly random initial pure strategy per player (seed $3000+s$), appending exact best responses with ties broken toward the smallest index. OpenSpiel domains start from uniform tabular policies and append OpenSpiel exact best responses, skipping duplicates. Bigger-number games test $k\in\{3,\dots,7\}$ ($n=2^k$, $10$ seeds) from one uniformly random initial number per player (\texttt{default\_rng(seed)}), the same pair for both variants and all four meta-solvers, breaking ties toward the smallest maximizer with gap target $0.5$ and pooling original and weak variants across \textsc{ne}, \textsc{ne+u} ($\eps=10^{-2}$), \textsc{qre-u} ($\tau=0.1$), and \textsc{aqre} ($\tau=0.1$, $\eps=0.3$; QRE cap $50{,}000$, tolerance $10^{-8}$).

\emph{Delaying adversaries.} Tie-breaking acts only on player~2; player~1 copies the opponent when the copy is a new best response and otherwise picks the largest legal best response. Over legal best responses outside $\Pi_2$ (enumerating all assignments for $\le 8$ free bits and sampling $256$ uniformly otherwise), poison-Hamming minimizes $\min_{y\in\Pi_2}\mathrm{popcount}(y\oplus y^t)$ and poison-virgin minimizes $\mathrm{popcount}(y^t\land\neg\bigvee_{y\in\Pi_2} y)$, breaking remaining ties toward the smaller integer.

\emph{Lipschitz micro-study.} We draw $12\times 12$ i.i.d.\ $\mathcal N(0,1)$ matrices (seed $7000+s$, $s=0,\dots,9$) perturbed by $\sigma D$ ($D_{ij}\sim\mathcal N(0,1)$ normalized to $\max_{ij}|D_{ij}|=1$) over an $11$-point geometric grid $\sigma \in [10^{-4},0.3]$, with $\tau\in\{0.05,0.2,1.0\}$, uniform anchors, and QRE cap $500{,}000$.

\emph{DQN oracle.} Each call trains a fresh OpenSpiel PyTorch DQN (one hidden layer of width $128$, Adam at learning rate $10^{-3}$, Huber loss, batch size $32$, replay capacity $\max(1000,\text{steps})$, target update every $200$ steps, one learning step per $4$ environment steps, $\epsilon$ decaying from $0.5$ to $0.05$ over half of the steps) on OpenSpiel information-state tensors and legal actions.

\emph{Anchor weight and AUC.} Before examining reported seeds, we fixed $\eps = 0.3$ for the controlled-noise, near-exact, and DQN studies by minimizing mean normalized area under the curve (AUC) across the $21$ (domain, $m$) cells on independent seeds $10$ to $19$ over $\eps \in \{0.01, 0.03, 0.1, 0.2, 0.3, 0.5, 0.7, 1\}$; we set $\eps = 10^{-2}$ on $G_k$ and remaining probes, $\eps = 0.1$ in the terminal-bound study, and sweep $\eps$ in the deadlock and ablation studies. Controlled-noise runs use fixed round counts without early stopping, defining AUC as the trapezoidal integral of exact exploitability \citep{li2026agents,li2026av} against $\log_{10}$ cumulative simulations divided by each trajectory's log-range (skipping duplicate best responses varies final budgets across solvers; Table~\ref{tab:commonauc} recomputes AUC on a shared simulation-budget axis).

\paragraph{Observation model for matrix domains.}
In Section~\ref{sec:exp}, each matrix ``episode'' draws a noisy payoff observation under one of two models.
In the \emph{additive} model (controlled-noise Pareto, Appendix~\ref{app:e2} fresh-noise anchor, and Section~\ref{sec:exp-degradation} variance probe), $A$ has i.i.d.\ $\mathcal N(0,1)$ entries ($30\times 30$, or $60\times 60$ in Appendix~\ref{app:e2}) and each estimate averages $m$ draws of $A_{xy}+\xi$ with i.i.d.\ $\xi\sim\mathcal N(0,1)$; estimates are drawn once upon population entry and reused in the Pareto study, and re-sampled each round in the fresh-noise studies.
In the \emph{bounded} model (Appendix~\ref{app:e3} terminal-bound study, matching \eqref{eq:hoeff} and Corollary~\ref{cor:endtoend}), entries are uniform on $[-0.9,0.9]$, each estimate averages $m$ i.i.d.\ $\{\pm 1\}$ draws with $\Pr(+1)=(A_{xy}+1)/2$ ($B=1$), all current-population entries are re-sampled fresh each round, and $\kappa_m = B\sqrt{(2/m)\log(2n_1n_2R/\delta)}$ with $R = 2\cdot 30 = 60$ rounds and $\delta = 0.1$.

\paragraph{Experimental protocol.}
All criteria below were fixed in advance in an internal written protocol (not an independently time-stamped preregistration) and evaluated as written.

\emph{Escape study (Section~\ref{sec:exp-escape}).} We run Groups A to E over $k = 4,\dots,14$ ($3$ seeds for deterministic Groups A, B, C; $10$ for stochastic Groups D, E; round cap $1500$ on simulated Groups B to E, while Group~A analytically replays \citet{zhang2024exponential} in $2^{k-1}-1$ rounds) with convergence threshold $\max_i \gap_i < 2/k - 10^{-9}$. Groups~B and~D run uniform-anchor QRE with $\tau_t = \max(0.25/k, 2/(t+1))$ ($\tau_0 = 2.0$, exceeding \eqref{eq:tempcond} at escape rounds) under adversarial (B) and random (D) ties; Group~C breaks ties deterministically via a seed-fixed $10^{-6}$-scale payoff perturbation. Pre-specified criteria: Group~A has $\log_2$ slope $\ge 0.8$ over $k$ (passed: $1.014$, matching $2^{k-1}-1$ with verified legal best responses); Group~D takes $\le 100k$ rounds at $k = 14$ (passed: $6$); and Group~E's interpretation was fixed in advance: the theorem guarantees escape under adversarial ties, and the escape we claim is the provable one.

\emph{Delaying adversaries (Section~\ref{sec:exp-poison}).} Groups F, G, I ($10$ seeds) and H ($3$ seeds) run anchored QRE capped by \eqref{eq:tempcond} over $k = 4,\dots,14$ (round cap $1500$). Both pre-specified criteria pass: (i) every run obeys the $4k$ bound of Theorem~\ref{thm:escape} (maximum $4$ rounds, zero violations), and (ii) fitting maximum rounds against constant, $c\sqrt{k}$, and $ck$ selects the constant fit to bind the remark wording. Table~\ref{tab:diag} diagnostics use seeds $0$ to $4$ of Groups F, G, I and $0$ to $2$ of Group H ($198$ runs).

\emph{Controlled-noise Pareto (Section~\ref{sec:exp-pareto}).} We test seven domains across $10$ seeds: Kuhn poker \citep{kuhn1950simplified}, Leduc poker \citep{southey2005bayes}, Goofspiel-4 and Goofspiel-5 \citep{ross1971goofspiel}, dark hex, liar's dice \citep{lanctot2019openspiel}, and the random matrix (Leduc, liar's dice, and Goofspiel-5 were pre-specified at $5$ seeds and extended with seeds $5$ to $9$ after review; at $5$ seeds, $5/7$ domains likewise satisfied never-worse, with losses on Leduc at $m = 10$ and dark hex at $m = 100, 1000$). We fix PSRO rounds ($25$ matrix, $15$ Kuhn, $12$ Leduc and liar's dice, $16$ Goofspiel-4 and dark hex, $10$ Goofspiel-5) and $m \in \{10, 100, 1000\}$, pairing per-seed exploitability AUC against each cell's strongest baseline via an uncorrected $2{,}000$-resample bootstrap. Both criteria pass: \textsc{aqre} is never significantly worse on a majority of domains ($5/7$) and wins significantly at some $m$ on at least three ($3$). Post hoc, the fixed-comparator table applies Holm correction across $21$ cells per column.

\emph{Hyperparameter ablation (Section~\ref{sec:exp-ablation}).}
We test $\tau_0 \in \{0.1, 0.5, 2.0\} \times \text{decay} \in \{0.7, 0.8, 0.95\} \times \eps \in \{10^{-1}, 10^{-2}, 10^{-3}\}$ ($\tau_{\min} = 0.02$, $m = 100$, $10$ seeds) on Kuhn and the random matrix, paired against the main-study \textsc{rrd} runs via 95\% bootstrap AUC-difference intervals. Pre-specified criteria: (i) a Kuhn combination's interval contains $0$ (passed: $8/27$; smallest mean difference $-0.023$, interval $[-0.055,0.007]$ at $\tau_0=0.1$, decay $0.95$, $\eps=0.1$); (ii) seed-mean AUC is monotonic across $\eps$ at fixed $(\tau_0,\text{decay})$ (holds on $8/9$ Kuhn and $7/9$ matrix cells); (iii) matrix intervals lie strictly below $0$ on a majority of combinations (failed: $9/27$). Appending $\eps = 0.3$ from Section~\ref{sec:exp-pareto} adds nine combinations ($5/9$ significant matrix wins, $3/9$ non-significant Kuhn deficits).

\emph{Deadlock and repair (Section~\ref{sec:exp-deadlock}).}
On a $60 \times 60$ Gaussian matrix ($10$ seeds, previous-solution anchor), we test $\eps \in \{0, 10^{-1}, 10^{-2}, 10^{-3}\}$ (plus $\{0.3,0.5,1.0\}$ in Table~\ref{tab:epsgrid}), defining hard deadlock as stalled exploitability with maximum new-strategy weight $< 10^{-6}$ after round $5$. Both pre-specified criteria pass: $\eps = 0$ deadlocks on $10/10$ seeds and every $\eps > 0$ arm on $0/10$.

\emph{Temperature scaling (Section~\ref{sec:exp-scaling}).}
We test eight meta-games: six synthetic full-rank $20\times 20$ Gaussian and skill games, \textsc{kuhn-mix} ($12\times 12$ rank-$5$ CFR pool; $3$ deterministic pool seeds), and \textsc{leduc-mix} ($12\times 12$ pool from $20{,}000$ C++ CFR iterations \citep{li2026real,li2026correlated}), over $\hat\sigma \in \{0.03, 0.1, 0.3, 1.0\}$ ($10$ noise seeds) and a $16$-point log-spaced $\tau$ grid on $[0.002, 4.0]$ solved by uniform-anchor optimistic mirror descent ($50{,}000$ iterations). With $\tau^\star(\hat\sigma) = \arg\min_\tau E(\tau,\hat\sigma)$ and $E(\tau,\hat\sigma) = \frac{1}{10}\sum_s \NC_A(\mathrm{QRE}(\tau, A + \hat\sigma N_s))$, we truncate grid-boundary $\tau^\star$ values and fit log-log slope $\beta$ ($B = 200$ noise-seed bootstrap 95\% intervals) whenever $\ge 3$ internal levels survive. Pre-specified criteria: (G0) truncation/monotonicity audit truncates \textsc{kuhn-mix} at $\hat\sigma = 0.03$ and \textsc{leduc-mix} at $\hat\sigma \in \{0.03, 0.3\}$; (G1) pooled real-game $\beta$ ($m = 165$ retained resamples: $117$ Kuhn, $48$ Leduc) is $0.52 \pm 0.81$ (containing $0.5$), leaving the $\sqrt{\kappa_m}$ heuristic neither validated nor refuted because $E(\tau)$ stays within $2\%$ of its minimum across a $34\times$ $\tau$ range (per-seed $\tau^\star$ spans two decades at $\hat\sigma=1$); (G2) synthetic $\beta$ averages $0.98$ (range $0.74$ to $1.18$) with $5/6$ intervals excluding $0.5$ (Table~\ref{tab:scaling}); (G3) local bias exponent $a$ on $\tau \in [0.02, 0.1]$ is sub-linear on real games ($0.79$ Kuhn, $0.80$ Leduc vs.\ $1.0$ to $1.2$ synthetic) while Kuhn variance near $\tau^\star(1.0)$ has $b \approx -0.08$, producing the flat basin; and (G4) online PSRO on a $30\times 30$ Gaussian matrix ($\tau \in \{0.02, 0.05, 0.1, 0.2, 0.5\}$, $n_s \in \{1, 11, 100\}$, $25$ rounds, $3$ seeds) shifts $\tau^\star$ via $0.5 \to 0.05 \to 0.02$, confirming direction ($<3$ internal levels precludes fitting $\beta$). A $25$-point $\tau$-grid check on \textsc{kuhn-mix} and gauss${}_0$ alters $\beta$ by $\le 0.04$.

\section{Future work}
\label{app:future}

Three assumptions in our analysis suggest extensions. First, Corollary~\ref{cor:endtoend} fixes the simulation count $m$ per entry before the run. An anytime-valid stopping rule for the entry estimates \citep{li2026av} could stop sampling each entry adaptively with a comparable confidence guarantee. Second, Theorem~\ref{thm:escape} assumes exact best responses, and Corollary~\ref{cor:mixed-escape}(ii) extends the escape to pure $\eta$-approximate oracles whenever $\eta<\eps/(2k^2)$, i.e.\ $\eta<1/(8k^3)$ at $\eps=1/(4k)$. In extensive-form games, approximate best responses can be computed by regret-minimization runs \citep{zinkevich2007regret,li2026gpu,li2026real}, so a round bound under approximate CFR oracles is a practically relevant form of the $4k$ guarantee. Finally, interiority and restricted gaps are defined for two-player zero-sum meta-games. We leave the extension to general-sum populations to future work; certifying solutions in general-sum games \citep{li2026we} and safe subgame resolving in multiplayer games \citep{li2026safe} would be first steps.

\section{Additional related work}
\label{app:rel}

\paragraph{Meta-strategy solvers and empirical game-theoretic analysis.}
Empirical game-theoretic analysis \citep{wellman2006methods} admits several alternatives to exact Nash solvers. Examples include $\alpha$-Rank \citep{omidshafiei2019alpha} with its Policy-Space Response Oracles instantiation \citep{muller2020generalized}, and structure-exploiting solvers \citep{konicki2022exploiting}. Other approaches use gradient-based Nash approximation \citep{gemp2022sample} or regularized replicator dynamics \citep{wang2023regularization}, which serves as our strongest replicator-dynamics baseline. Co-learning with estimated world models extends this setting beyond fixed payoffs \citep{smith2023co}. Existing work treats the meta-game as fixed and analyzes behavior under estimation noise piecemeal. In contrast, we derive the finite-sample terminal exploitability bound across the population loop from a restricted-gap comparison and concentration (Lemma~\ref{lem:transfer}). Lipschitz sensitivity of strongly monotone variational inequalities yields the separate fixed-anchor stability.

\paragraph{Concurrent and adjacent work.}
For two-player zero-sum normal-form games, \citet{zhang2026global} prove a lower bound linear in the number of pure strategies for any meta-solver reading only the restricted payoff matrix. They also propose an oracle that looks outside the restricted game. Our orthogonal result fixes the extensive-form family of \citet{zhang2024exponential} while keeping the meta-solver restricted-game-based. Perturbing this meta-solver removes the exponential worst case in that family. The two statements are compatible because their hard instances differ. Similarly, selection perturbation does not apply to the partially observable stochastic game construction of \citet{zhang2024exponential}, because its selections remain unique throughout (Remark~\ref{rem:posg}). We use an adaptive anchor formed by mixing the previous meta-solution with an $\eps$-uniform distribution, and this adaptivity drives the deadlock analysis in Theorem~\ref{thm:deadlock}. On the oracle side, \citet{wright2019iterated} mix the current equilibrium with past equilibria as a training target for the best-response learner to improve stability. We instead perturb the meta-solver and keep the oracle exact. Finally, \citet{kiekintveld2008selecting} observe that logit-equilibrium meta-strategies behave better than exact Nash on noisy empirical games. Theorem~\ref{thm:lipschitz} gives this observation an explicit modulus of $2/\tau$, and Corollary~\ref{cor:endtoend} carries the bound through the population loop.

\paragraph{Other routes to large extensive-form games.}
Growing a population is one way to handle a strategy set too large to enumerate. Action and information abstraction solve a reduced game \citep{gilpin2006texas,ganzfried2014potential,li2024rl,li2025efficient,li2026abstraction,li2026effective}, while belief-state learning with decision-time search \citep{brown2020combining} operates on the full game without a population. These methods change the game or the search procedure; our change keeps both fixed and alters only the meta-solver, so the two directions could be combined. Other lines study decision rules outside the population loop: LLM-based agents play expert-level poker without training or solvers \citep{li2026pokerskill}, and tournament strategies are built from computed continuations and compared with solvers and LLMs \citep{li2026icm}.

\end{document}